\documentclass[aps,prd,twocolumn,superscriptaddress,showpacs=false,floatfix,longbibliography,preprintnumbers,nofootinbib]{revtex4-2}
\usepackage{amsmath,amssymb,mathtools}
\allowdisplaybreaks %
\usepackage{graphicx}
\usepackage{booktabs}
\usepackage{placeins}
\usepackage{algpseudocode}
\usepackage{newfloat}
\DeclareFloatingEnvironment[name=Algorithm,placement=t]{algorithm}
\usepackage{xcolor}
\usepackage[colorlinks=true,linkcolor=blue!50!black,urlcolor=blue!50!black,citecolor=blue!50!black]{hyperref}
\DeclareRobustCommand{\As}[1]{\hyperlink{assm:A#1}{A#1}}%

\newcommand{\gof}{\chi^2_{\rm fit}}
\newcommand{\dgof}{\Delta\chi^2_{\rm fit}}
\newcommand{\Kerr}{{\rm Kerr}}
\newcommand{\tA}{\tilde A}
\newcommand{\Tinf}{\mathcal T_\infty}
\newcommand{\OmL}{\Omega_\infty}
\newcommand{\sh}{\sqrt{-h}}

\newcommand{\zE}{\zeta}

\newcommand{\stk}[2]{
  \begin{tabular}[t]{@{}l@{}}#1\\{}#2
\end{tabular}}

\begin{document}

\preprint{UUITP-31/26}

\title{A rotating black-hole mimicker at all spins:\\ the black shell, its thermodynamics and its electromagnetic observables}

\author{Ulf Danielsson}\thanks{The authors contributed equally and are listed alphabetically.}
\affiliation{Department of Physics and Astronomy, Uppsala University, SE-751 08 Uppsala, Sweden}
\author{Suvendu Giri}\thanks{The authors contributed equally and are listed alphabetically.}
\affiliation{Department of Physics and Astronomy, Uppsala University, SE-751 08 Uppsala, Sweden}

\begin{abstract}
  Testing whether the dark compact objects we observe are Kerr black holes requires concrete alternatives. The black
  shell, motivated by string theory, is one such horizonless black-hole mimicker. It has an anti--de Sitter (AdS)
  interior bounded by a brane, and on the brane lives a hot gas of traceless matter with a large entropy. Many
  black-hole mimickers are small deformations of a black hole, with a surface just outside where the horizon would be.
  The black shell is not: in the static case it sits at the Buchdahl radius $9M/4$, which is $12.5\%$ larger than the
  Schwarzschild radius. We construct the rotating black shell at all spins, with the gas in thermal equilibrium, the
  state of maximal entropy. Equilibrium requires a tidally deformed AdS interior. The shell is then fixed by its mass
  and spin, and its matter is a perfect fluid of radiation at every spin. The shell obeys a first law and a Smarr
  relation, and it is a local maximum of the entropy at fixed mass and angular momentum. The multipole moments of the
  spacetime outside it are larger than those of a Kerr black hole with the same mass and spin, the quadrupole by
  $17\%$ at low spin, and they approach Kerr's in the extremal limit. Despite these differences, the shell is hard to
  tell from a Kerr black hole by electromagnetic observations. Its light ring and innermost stable circular orbit lie
  slightly outside Kerr's, and its surface never shows at the edge of the image. In fits to the X-ray spectra of the
  binaries LMC~X-1 and Cyg~X-1 the black shell does as well as a Kerr black hole, at a spin higher by about $0.01$. The
  photon ring, however, offers a possibility to tell the two apart. For a black shell spinning faster than about $\chi=0.7$ and viewed at an
  inclination above about $55^\circ$, no Kerr black hole matches the shape of its ring within the precision forecast for
  space very-long-baseline interferometry.
\end{abstract}

\maketitle
\tableofcontents

\section{Introduction}
\label{sec:intro}

A black hole is defined by its event horizon, and the tension between gravity and quantum mechanics is sharpest at the horizon. Black holes carry an entropy~\cite{Bekenstein:1973ur} and they radiate~\cite{Hawking:1975vcx}, and
how the information that falls in comes back out is still not understood~\cite{Hawking:1976ra}. This tension has motivated a broad study of horizonless compact objects, as
compact and as dark as black holes, both as theoretical alternatives and as targets for
observation~\cite{Cardoso:2019rvt,Bambi:2025wjx}. Some of these objects are motivated by quantum gravity, for example
fuzzballs~\cite{Lunin:2001jy,Mathur:2005zp}, microstate geometries~\cite{Bena:2013dka}, frozen
stars~\cite{Brustein:2021lnr} and topological stars~\cite{Bah:2020ogh}, but it is difficult to work out their
observational signatures. Others, for example gravastars~\cite{Mazur:2001fv,Mazur:2004fk}, boson and Proca
stars~\cite{Kaup:1968zz,Ruffini:1969qy,Liebling:2012fv,Brito:2015pxa} and anisotropic fluid stars~\cite{Bowers:1974tgi,Raposo:2018rjn}, are
phenomenological models, for which it is difficult to find a motivation from a fundamental theory.

\begin{figure}[t]
  \includegraphics[width=\columnwidth]{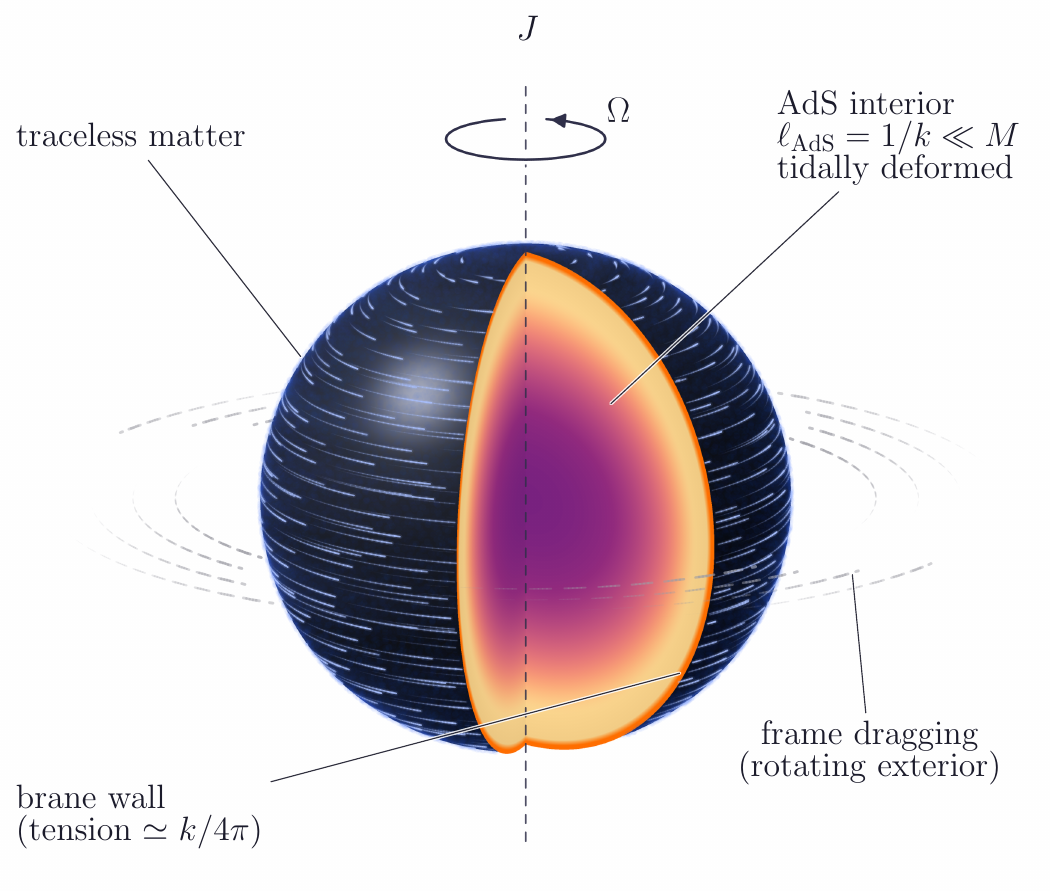}%
  \caption{The rotating black shell at $\chi=0.7$, with a slice cut away from pole to pole to show the AdS interior
    ($\ell_{\rm AdS}\equiv1/k\ll M$) bounded by the brane (orange). The traceless matter (blue) is on the shell and has all of the angular momentum; the length of its streaks follows its speed. The cut faces show the Weyl
    curvature of the AdS interior, as in Fig.~\ref{fig:adsinterior}: lighter where the interior is close to pure AdS,
    darker where the tides curve it most. They are drawn in the compactified radius $2\varrho/\pi$, so the curved core,
    whose size is of order $\ell_{\rm AdS}$, is greatly magnified. Dashed arcs: frame dragging in the vacuum exterior,
    fading with $\omega(r)$. The shape of the shell, the streak lengths, the arcs and the colours of the cut faces come
  from the solution; the thickness of the wall is schematic.}
  \label{fig:art}
\end{figure}

The black shell, which we proposed in 2017~\cite{Danielsson:2017riq}, is motivated by string theory. It is an alternative
end point of gravitational collapse~\cite{Danielsson:2017riq,Danielsson:2026hqp}, in which a bubble of anti--de Sitter
(AdS) space nucleates inside the collapsing matter before a horizon can form, transforming the collapsing matter into a
high-entropy gas on the wall of the bubble. The wall is a brane, and the gas on it is traceless matter akin to radiation.
The shell absorbs whatever falls on it and is as dark as a black hole, even though it has no horizon (Fig.~\ref{fig:art}).
Once its mass and spin are given, its spacetime has no free parameters, so its departures from Kerr are predictions of the
model, and they are tied to each other across observables. This differs from the usual tests of the Kerr hypothesis,
which parametrize possible deviations from Kerr~\cite{Collins:2004ex,Glampedakis:2005cf,Johannsen:2011dh}. A concrete
model also need not satisfy the assumptions on which general arguments rest: the black shell, for instance, does not
satisfy the assumption behind the argument that a surface would reveal itself through its emission
(Sec.~\ref{sec:whatis}). Over the years we and our collaborators have studied its observational
signatures~\cite{Danielsson:2017pvl,Giri:2024cks}, its dynamics~\cite{Danielsson:2021ykm}, its
stability~\cite{Danielsson:2021ruf}, its formation by quantum tunneling~\cite{Danielsson:2026hqp} and its
thermodynamics~\cite{Danielsson:2025vyd}, and in an early attempt we constructed the rotating shell to sixth order in its
spin~\cite{Danielsson:2023onl}. In this paper we construct the rotating black shell at every spin, with its matter in the state of largest entropy.

Without rotation the
exterior of a black shell is Schwarzschild and the shell lies at the Buchdahl radius $9M/4$ (Sec.~\ref{sec:static}). The black holes we observe, however,
rotate, many of them rapidly. A horizon forces the metric of a black hole to be
Kerr~\cite{Carter:1971zc,Robinson:1975bv}, but a rotating horizonless object need not have a Kerr exterior. Its
multipole moments~\cite{Geroch:1970cd,Hansen:1974zz} beyond the mass and the angular momentum depend on its
structure, as the quadrupole of the Earth depends on its shape. Multipoles have been computed for a few concrete
horizonless models, and they show that such objects can depart from Kerr in quite different ways. For thin-shell
gravastars~\cite{Mazur:2004fk} the quadrupole approaches Kerr's as their compactness approaches its
maximum~\cite{Pani:2015tga}. Multipoles are also known for exotic compact objects with soft hair~\cite{Raposo:2018xkf}
and for microstate geometries, whose moments are typically larger in magnitude than Kerr's~\cite{Bianchi:2020bxa}.
Rotating frozen stars, by contrast, are built so that their exterior is, for all practical purposes, the Kerr
geometry~\cite{Brustein:2023wyr}, so their moments are Kerr's.

For a black shell the structure that sets these moments is the shape of the shell, which depends on the matter
on the shell and on the spacetime in its interior. Rotating shells of matter
have been studied since before general relativity was complete~\cite{Pfister:2015}, beginning with Einstein's finding
that the frames inside a slowly rotating shell are dragged along with it~\cite{Einstein:1913,Pfister:2007} and the work
of Thirring and Lense~\cite{Thirring:1918,Lense:1918}. Later work extended this to shells of any
compactness~\cite{Brill:1966vsm} and to rapid rotation~\cite{Pfister:1985,Pfister:1986,Pfister:1989}, and showed that the
shape of a rapidly rotating shell, and with it the field outside, depends on what the shell is made of and on what it
encloses. The matter has been fixed either through a condition on the interior~\cite{Pfister:1985,Pfister:1989} or, more
commonly, by taking it to be a perfect fluid, as in slowly rotating stars~\cite{Hartle:1967he}.

In each of these constructions the matter was fixed by a condition imposed on the shell or on its interior. In this paper
we instead determine the state of the matter from the physics that motivates the black shell. The nucleation of the AdS bubble is a vacuum instability, which is suppressed, but in the presence of collapsing matter it happens nevertheless because of the enormous entropy that the matter gains by becoming part
of the shell (Sec.~\ref{sec:whatis}). The black shell is thus an end state of large entropy,
and we construct it with its matter in thermal equilibrium, the state of largest entropy at fixed
mass and angular momentum. Once formed, the shell settles into this state, because the gas on it is viscous and conducts heat. Shear and the flow of heat
from one latitude to another produce entropy, and the gas settles into its stationary state when both have stopped.

Heat stops flowing when the redshifted temperature of the matter is the same everywhere, which is Tolman's
law~\cite{Tolman:1930ona}, and shear stops when the matter rotates rigidly. A nonrotating shell, being spherically
symmetric, satisfies both conditions automatically, but on a rotating shell they constrain the solution. A shell with a pure-AdS interior, as in
Ref.~\cite{Danielsson:2023onl}, has no freedom left with which to meet them. The freedom is in the AdS interior, which inside a rotating shell can have a tidal field and still be regular, and this field contains two free functions of
latitude, one for each condition of equilibrium. We therefore allow the AdS interior the most general tides that
regularity permits and require the matter to be in equilibrium. In the first half of the paper we show that equilibrium and
tracelessness fix the tides, and with them the shell and the matter on it. We construct the solution perturbatively, as a series through fourteenth order in the dimensionless spin
$\chi\equiv J/M^2$, with $M$ the mass and $J$ the angular momentum, which is accurate up to $\chi\approx0.7$. To reach all
spins we also solve the problem nonperturbatively, with a spectral solver that follows the family to $\chi=0.999$, close
to extremal Kerr (Sec.~\ref{sec:methods}). The solvers we wrote for this work, together with a document that describes their
implementation, are publicly available~\cite{Danielsson:2026code}.

A natural question to ask of any object in thermal equilibrium is what its thermodynamics is. For a black hole the
answer is given by the laws of black-hole mechanics, which rest on the horizon, whose surface gravity is uniform and which
rotates rigidly~\cite{Bardeen:1973gs,Smarr:1972kt}. The black shell has no horizon, but its matter in equilibrium has a
uniform redshifted temperature and rotates rigidly, so the shell may also obey a first law and a Smarr relation, perhaps
with contributions from the brane and the AdS interior. We find in Sec.~\ref{sec:thermo} that it obeys both, and that
the brane and the AdS interior do no work, so that only the matter appears in them. The first law also bears on our
starting point: it makes every shell in equilibrium a stationary point of the entropy at fixed mass and angular momentum,
and we find that this point is a local maximum (Sec.~\ref{sec:maximum}). A classical
description of the matter, however, fixes neither the scale of its temperature nor the size of its entropy, and we
discuss which microphysics could fix them.

The construction of the shell fixes the multipole moments of the spacetime outside it, and these moments shape what an
observer measures.
\emph{Gravitational waves} measure the quadrupole directly, through its imprint on the
inspiral~\cite{Ryan:1995wh,Krishnendu:2017shb,LIGOScientific:2021sio}, and the rapidly spinning primary of GW241011 has
recently constrained it tightly enough to exclude some classes of exotic compact
objects~\cite{LIGOScientific:2025brd,Krishnendu:2025rud}. In a companion paper~\cite{gwcompanion} we study how the
quadrupole of the black shell shows in the gravitational waves from an inspiral and in the timing of a pulsar orbiting
Sgr~A$^*$, and find that next-generation gravitational-wave detectors and the timing of such a pulsar could both tell
the shell from a Kerr black hole. The moments also shape the \emph{photon ring} around the critical curve
on the observer's sky, which the Event Horizon Telescope has imaged by very-long-baseline interferometry
(VLBI)~\cite{EventHorizonTelescope:2019dse} and whose finer structure future space-based arrays could
resolve~\cite{Johnson:2019ljv,Johnson:2024ttr,Lupsasca:2024xhq}. Finally, \emph{X-ray measurements} of black-hole spin rest on the circular orbits that set the inner edge of an
accretion disk~\cite{Zhang:1997dy,McClintock:2013vwa,Reynolds:2020jwt}, and the moments fix these orbits.

In the second half of the paper we study how closely a rotating black shell resembles a Kerr black hole, and whether
its structure can be seen in any of these observables. We treat each observable as an observer would who assumes that
the object is a Kerr black hole. An observer does not know
$M$ and $J$ in advance;
they are inferred by fitting Kerr to the data. The relevant comparison is therefore between the shell and the Kerr
black hole that the observation would select, which we call its \emph{Kerr twin}. The twin depends on the observable: for a
disk spectrum it is the Kerr black hole with the spin that a spectral fit returns, and for the photon ring it is the
one whose mass and spin fit the ring. A difference from Kerr can be observed only if the twin fails to reproduce the observable within the precision of a
measurement, and we apply this criterion to the photon ring and to the disk spectrum. We also fit the X-ray spectra of two
binaries, LMC~X-1 and Cyg~X-1, with a thin disk around the black shell.

The rest of the paper is organized as follows. We begin by summarizing the main results in Sec.~\ref{sec:summary}. We
review the static black shell in Sec.~\ref{sec:static}, lay out the rotating problem in Sec.~\ref{sec:setup}, and
construct the rotating solution in Sec.~\ref{sec:methods}. We then describe the matter
on the shell (Sec.~\ref{sec:matter}), its thermodynamics (Sec.~\ref{sec:thermo}) and the spacetime outside it
(Sec.~\ref{sec:spacetime}). Sections~\ref{sec:images} and~\ref{sec:spectra} turn to observables: light rings and images,
and the spins that a Kerr analysis infers from disk spectra. In Sec.~\ref{sec:data} we fit the X-ray spectra of LMC~X-1
and Cyg~X-1, and we conclude with a discussion and open problems in Sec.~\ref{sec:discussion}.
The appendices give the two solvers and their convergence, the slow-rotation limit in closed form, the thermodynamic
derivations, the X-ray fits and the shell with a pure-AdS interior.

We use $G=c=1$ and the signature $(-,+,+,+)$. The symbol $S$ with indices is a surface stress tensor, and $S$ without indices
is the entropy. We write $T$ for the tidal function of the AdS interior and $\mathcal T$ for temperatures. Our own cosmological
constant corrects the geometry of a black hole only at relative order $\Lambda M^2$, below $10^{-25}$ even for M87$^*$, so we
set it to zero outside the shell, and the exterior is asymptotically flat. ``Kerr'' means the Kerr metric with the same $M$
and $J$, whose spin parameter we also call $\chi$, whereas $a_*$ denotes the spin of a Kerr metric \emph{fitted} to an
observable. Since $\chi^2$ appears in spin expansions, we write the goodness-of-fit statistic of spectral fits as $\gof$, and
$\dgof\equiv\gof(\text{black shell})-\gof(\text{best Kerr})$ for the same data.

\section{Summary of results}
\label{sec:summary}

\begin{table*}[t]
  \caption{The rotating black shell observable by observable: how it differs from Kerr of the same mass and spin, what a
  Kerr analysis infers, and whether the two can be told apart.}
  \label{tab:observables}
  \begin{ruledtabular}
    \renewcommand{\arraystretch}{1.2}
    \begin{tabular}{p{3.5cm}p{4.9cm}p{3.5cm}p{4.3cm}p{0.9cm}}
      \raggedright observable & \raggedright black shell vs.\ Kerr & \raggedright Kerr analysis infers & \raggedright distinguishable? & \raggedright Sec. \tabularnewline
      \hline
      \raggedright multipole moments & \raggedright larger: $M_2$ by $17\%$ at low spin, $1.6\%$ at $\chi=0.9$ & \raggedright --- & \raggedright by gravitational waves~\cite{gwcompanion} & \raggedright \ref{sec:multipoles} \tabularnewline
      \raggedright prograde light ring, ISCO & \raggedright outside Kerr's (ISCO by $1$--$5\%$) and outside the surface at all spins & \raggedright a slightly lower spin & \raggedright not by themselves & \raggedright \ref{sec:lightrings} \tabularnewline
      \raggedright critical curve & \raggedright photon ring; diameter within $0.4\%$ & \raggedright lower spin, mass lower by $0.2$--$0.9\%$ & \raggedright at $i\gtrsim55^\circ$, $\chi\gtrsim0.7$, by future space VLBI & \raggedright \ref{sec:vlbi} \tabularnewline
      \raggedright accretion-disk spectrum (continuum, iron line) & \raggedright a Kerr spectrum to within $0.1\%$ & \raggedright a lower spin, by up to $0.016$ (iron line $0.022$) & \raggedright no & \raggedright \ref{sec:spectra} \tabularnewline
      \raggedright plunging hot spot & \raggedright direct image cut off at the surface; later echoes differ & \raggedright spin from the orbital period & \raggedright in principle, not in practice & \raggedright \ref{sec:plunge} \tabularnewline
      \raggedright X-ray spectra of LMC~X-1, Cyg~X-1 & \raggedright fitted as well as by Kerr, $|\dgof|\le0.4$ & \raggedright $a_*$ lower than $\chi$ by $0.6$--$1.6\%$ & \raggedright no & \raggedright \ref{sec:data} \tabularnewline
    \end{tabular}
  \end{ruledtabular}
\end{table*}

Table~\ref{tab:observables} compares the shell with Kerr, observable by observable. Below we collect the main results of the paper,
each with the section in which it is derived.

\emph{1. Equilibrium fixes the shell.} The tides of the AdS interior add two free functions of latitude, and Tolman's law
and rigid rotation fix both, so that along the branch that grows from the static shell the solution is unique at each spin
(Sec.~\ref{sec:setup}). We construct it as a series through fourteenth order in the spin and, to reach all spins, also
nonperturbatively up to $\chi=0.999$ (Sec.~\ref{sec:methods}).

\emph{2. The matter is a perfect fluid of radiation.} For traceless matter that is conserved and rotates rigidly,
Tolman's law holds exactly when the two pressures are equal, so equilibrium makes the matter isotropic. Our solutions are
isotropic exactly at each order of the series and to the accuracy of the numerics at every spin. The matter obeys the null, weak and dominant energy conditions everywhere, so it sets no maximum spin
(Sec.~\ref{sec:matter}).

\emph{3. A first law.} For every variation between neighbouring
stationary shells,
\begin{equation}
  \delta M=\Tinf\,\delta S+\OmL\,\delta J ,
  \label{eq:laws-summary}
\end{equation}
where $\Tinf$ is the uniform redshifted temperature of the matter, $S$ its entropy and $\OmL$ its angular velocity, while the
brane and the AdS interior do no work (Sec.~\ref{sec:thermo}).

\emph{4. Equilibrium maximizes the entropy.} Among shells of the same mass and angular momentum, the shell whose matter
is in thermal equilibrium is a local maximum of the entropy (Sec.~\ref{sec:thermo}).

\emph{5. A gauge theory on the shell could fix the temperature.} The classical construction leaves the scale of the temperature and the size of
the entropy free. We propose that the matter is a gauge theory with a deconfinement transition, such as Chern--Simons
matter, which, with its coupling chosen to match earlier work, gives $S=A_{\rm irr}/4$, with $A_{\rm irr}$ the area of the static shell reached by a reversible spin-down,
and the Smarr relation of a Kerr black hole
(Sec.~\ref{sec:thermo}).

\emph{6. The multipole moments are larger than Kerr's.} They approach those of Kerr near extremality, and as the lapse on
the shell tends to zero the exterior tends to extremal Kerr. At every spin the shell is oblate, and it has no horizon
and no closed timelike curves (Sec.~\ref{sec:spacetime}).

\emph{7. The surface never shows in the orbits.} The prograde light ring stays outside the shell at every spin, and the inner edge of a thin disk is an ordinary innermost stable circular orbit
(ISCO), just outside Kerr's. No light ray that grazes the shell and leaves it again reaches infinity in both directions, so the edge of the image is
a photon ring, as for a black hole (Sec.~\ref{sec:images}).

\emph{8. Disk spectra are Kerr spectra of slightly lower spin.} Kerr fits the continuum and the iron line of a thin
disk around the shell as well as it fits its own, and a Kerr analysis therefore underestimates the spin of a black shell
by a few per cent at most (Sec.~\ref{sec:spectra}). The shell fits the X-ray spectra of LMC~X-1 and Cyg~X-1 as well as
Kerr does (Sec.~\ref{sec:data}). Disk spectra can therefore measure the spin of a black shell, but they cannot tell it
from a black hole.

\emph{9. The photon ring differs at high inclination.} At inclinations above about $55^\circ$ and spins above about $0.7$,
no Kerr critical curve, of any mass and spin, reproduces the projected diameter of the shell's critical curve to the
precision forecast for a space-VLBI measurement, if the inclination is known. Closer to the axis the two agree far below that precision
(Sec.~\ref{sec:images}).

All these results rest on Assumptions \As{1}--\As{6} of Sec.~\ref{sec:assumptions}.
Section~\ref{sec:discussion} says what is proved, what rests on numerical evidence and what is open.

\section{The static black shell}
\label{sec:static}

The ingredients of the rotating problem already appear in the static shell, where spherical symmetry makes each of them
simple. We therefore recall the static shell first, introduce the ingredients one at a time and note which of them become
real conditions once the shell rotates.

\subsection{What a black shell is}
\label{sec:whatis}

A black shell~\cite{Danielsson:2017riq,Danielsson:2017pvl,Danielsson:2021ykm,Danielsson:2021ruf} is a horizonless compact
object, only slightly larger than a black hole of the same mass: a thin wall carrying a hot gas of matter, which encloses a
bubble of a different vacuum. Outside the shell the spacetime is the ordinary, asymptotically flat $3+1$-dimensional vacuum. The bubble inside is a region of anti--de Sitter space (the vacuum
with a negative cosmological constant), which we call the AdS interior, with a microscopic curvature length $\ell_{\rm AdS}\equiv1/k\ll M$
(Fig.~\ref{fig:art}). The wall of the AdS interior is a brane, a membrane of string theory, whose tension is an
energy per unit area with an equal negative pressure along the wall. The tension is very large, close to the critical value
$k/4\pi$ at which its energy is balanced by the negative vacuum energy inside. The brane carries traceless matter, a hot gas akin to radiation, which holds the entropy of the object and makes it black. We assume that whatever falls onto the
object is thermalized into the matter. Because the matter is at a temperature comparable to the Hawking temperature of a
black hole of the same mass (Sec.~\ref{sec:species}), it radiates almost nothing, and the infalling energy raises the mass of the
shell instead of being reradiated. The steady state of an accreting shell is then one in which it grows, as a black hole
does, and the object is as dark as a black hole. This bears on a well-known
argument for horizons. A surface onto which gas accretes would be expected to radiate the accreted energy, and the absence
of this emission from the dark compact objects we observe has been taken as evidence that they have a
horizon~\cite{Broderick:2009ph}. The argument assumes a steady state in which the surface reradiates what it accretes,
and so it does not apply to the black shell in this form. That argument has also been questioned on other
grounds~\cite{Abramowicz:2002vt}. The dynamical stability of the nonrotating shell and its electromagnetic and gravitational
signatures have been studied in Refs.~\cite{Danielsson:2021ykm,Giri:2024cks}.

Where does such an object come from, and why is its inside AdS? The answer lies in the stability of our vacuum. String
theory suggests that a nonsupersymmetric
vacuum with zero or positive cosmological constant, like ours, is at best metastable and can decay into a vacuum of negative
cosmological constant~\cite{Danielsson:2017riq,Freivogel:2016qwc}, which it does by nucleating a
bubble of the new vacuum~\cite{Coleman:1980aw}. The energy released by the interior of the bubble grows with its volume and the energy of its wall with its area, so for a small bubble the wall dominates and the bubble cannot grow classically from zero size. It must first tunnel through this range of radii, which forms a potential
barrier, and only beyond the barrier can it expand. The wall of the bubble is the brane, and its tension decides how wide the
barrier is. For our vacuum to be as long-lived as it is, the tension must be close to its critical value, so that the energy of the wall almost cancels the energy released by the interior. The barrier then extends to a cosmologically large radius, and
nucleation in empty space plays no role.

Reference~\cite{Danielsson:2017riq} proposed that in gravitational collapse the collapsing matter can turn into a black shell by tunneling through the same kind of barrier, with the radius of a bubble of AdS as the tunneling
coordinate~\cite{Danielsson:2026hqp}. The collapse helps because it shortens the barrier. Once the matter is compact enough,
the barrier no longer reaches cosmological radii but ends at the radius of the matter itself, and a bubble of AdS can then
tunnel into the collapsing matter and turn it into a black shell. The tunneling is still suppressed, though far less than in
empty space, and the remaining suppression is compensated by a gain in entropy. The traceless matter on the shell carries about as much entropy as a black hole of the same mass,
far more than the matter had before it collapsed.

Other mimickers motivated by quantum gravity, among them fuzzballs~\cite{Mathur:2008kg}, microstate
geometries~\cite{Bena:2015dpt} and frozen stars~\cite{Brustein:2025yvf}, are also expected to form by tunneling, with a
small amplitude into any one final state compensated by the enormous number of states. These estimates assume that the
collapsing body can reach all of these states during the collapse. In Ref.~\cite{Danielsson:2026hqp} we and our
collaborators proposed a dynamical reason for this, chaos-dominated tunneling, in which chaotic interactions spread the
collapsing state over the many final states, and applied to a bubble of AdS this mechanism would make a black shell,
rather than a black hole, the end point of collapse. The same role of entropy leads us to assume equilibrium
(Sec.~\ref{sec:equilibrium}).

\subsection{Brane, matter and the reference}
\label{sec:formation}

\begin{figure}[t]
  \centering\includegraphics[width=\columnwidth]{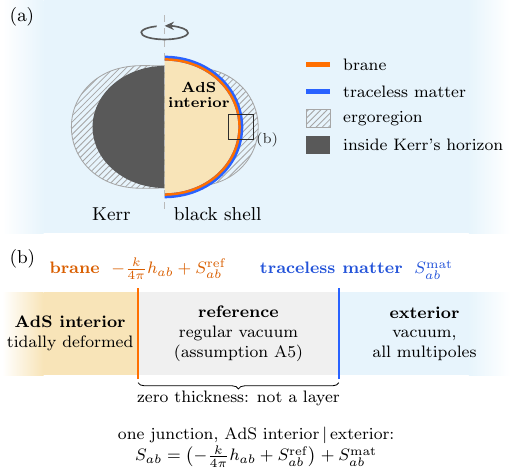}
  \caption{(a) The black shell at $\chi=0.9$ (right) and the Kerr horizon (left) in Kerr's Boyer--Lindquist coordinates (Sec.~\ref{sec:shape}); ergoregions hatched (Sec.~\ref{sec:ergo}). (b) A magnified cut through the wall (box in (a)), showing the decomposition~\eqref{eq:split}: the reference divides the junction into the brane (AdS interior--reference) and the traceless matter (reference--exterior). The reference has zero thickness and is not a layer of the shell; it fixes which part of the stress is the matter (Assumption \As{4}, Sec.~\ref{sec:ref}), and it is drawn wide only to be visible.}
  \label{fig:stack}
\end{figure}

The matter sits on the brane, and together they form the shell. Einstein's equations fix only the total stress of the shell, not how it is shared between the brane and the matter. Across a thin shell the metric is continuous while its normal derivative jumps. Israel's junction
conditions~\cite{Israel:1966rt} require that the exterior and the interior induce the same metric $h_{ab}$ on the shell, and
they equate the jump of the extrinsic curvature $K_{ab}$ to the stress tensor of the shell,
\begin{equation}
  -8\pi S^a{}_b=[K^a{}_b]-[K]\,\delta^a{}_b,\qquad [X]\equiv X_{\rm out}-X_{\rm in}.
  \label{eq:israel}
\end{equation}
This is the total stress of brane and matter together. Tracelessness and equilibrium, however, are properties of the
matter alone, so we need to know which part of the total belongs to the matter, and to find it we look at how the shell
forms. We idealize the collapse as a thin shell of matter that falls inward with nothing inside it. This idealization fixes the
reference defined below, and with it, as we will see, there is a single shell in equilibrium for a given mass and angular
momentum on the branch connected to the static shell (Sec.~\ref{sec:setup}). A different collapse that also ends in a black shell in equilibrium,
with the same mass and angular momentum, must therefore end in this shell, and we expect the end point to be the same
however the matter falls in. We do not try to prove this in general. While the thin shell falls,
the exterior is the vacuum outside and the interior is empty space. There is no brane yet, so the junction
condition~\eqref{eq:israel} gives the stress of the matter alone, as the jump between the exterior and the empty
interior. A bubble of AdS then nucleates in the empty interior and replaces it, and the brane appears on the shell. We call
the empty interior the \emph{reference} geometry, because it is the space that the AdS interior replaced, and we keep
measuring the matter against it. Since the brane is what the nucleation added, we assign to it the junction between the
AdS interior and the reference, and the matter keeps the junction between the reference and the exterior. With
$\Delta^a{}_b\equiv K^a{}_b-K\,\delta^a{}_b$, the total stress then splits as
\begin{align}
  -8\pi S^a{}_b & =\underbrace{\big(\Delta_{\rm out}-\Delta_{\rm ref}\big)^a{}_b}_{-8\pi S^{{\rm mat}\,a}{}_b}
  +\underbrace{\big(\Delta_{\rm ref}-\Delta_{\rm AdS}\big)^a{}_b}_{-8\pi S^{{\rm brane}\,a}{}_b} .
  \label{eq:split}
\end{align}
This way of dividing the stress is a choice, and we check that it behaves as it should. First, the brane stress has the form expected of a brane. Because the AdS length is microscopic, the shell lies far out in AdS, where a
surface has $K^a{}_b\simeq k\,\delta^a{}_b$, so that $\Delta^a_{{\rm AdS}\,b}\simeq-2k\,\delta^a{}_b$. The brane is then a
tension $k/4\pi$ plus a finite correction,
\begin{equation}
  S^{{\rm brane}\,a}{}_b=-\frac{k}{4\pi}\,\delta^a{}_b+S^{\ a}_{{\rm ref}\,b},\qquad
  S^{\ a}_{{\rm ref}\,b}=-\frac{1}{8\pi}\,\Delta^a_{{\rm ref}\,b} ,
  \label{eq:Sref}
\end{equation}
up to terms that vanish as $k\to\infty$, and the correction depends only on the embedding of the shell in the reference. Second, the matter stress depends on neither the brane nor the AdS interior, since it is the junction between the exterior and the reference
(Fig.~\ref{fig:stack}). This is the reference subtraction familiar from the quasilocal stress of
Ref.~\cite{Brown:1992br}, and Sec.~\ref{sec:matter} makes the connection precise.
Third, the Codazzi equation~\cite{Israel:1966rt} sets the divergence of the stress on each junction equal to the flux of
energy and momentum that reaches the shell from the two sides. All three geometries are vacua, and a cosmological constant
gives no flux through the shell, so in our stationary solution brane and matter exchange no energy and are conserved
separately. We use this for the matter in Sec.~\ref{sec:matter}. It is a property of the classical solution, not a
requirement: the radial dynamics of the nonrotating shell needs an exchange between brane and
matter~\cite{Danielsson:2017riq,Danielsson:2021ykm}, to which we return in Sec.~\ref{sec:discussion}.

\subsection{The Buchdahl radius and the temperature}
\label{sec:buchdahl}

We first find the radius of the static shell. For a spherical shell of radius $R$ the reference is flat space, and Eq.~\eqref{eq:split}
gives the energy density and pressure of the matter,
\begin{align}
  \varepsilon & =\frac{1}{4\pi R}\left(1-\sqrt{1-\frac{2M}{R}}\right),\nonumber \\
  p           & =\frac{1}{8\pi R}\left(\frac{1-M/R}{\sqrt{1-2M/R}}-1\right).
  \label{eq:staticstress}
\end{align}
We take the matter to be radiation in two spatial dimensions, which we expect of a thermalized high-entropy gas, so that
$p=\varepsilon/2$. With Eq.~\eqref{eq:staticstress} this condition fixes the radius,
\begin{equation}
  R=\frac94M,
  \label{eq:buchdahl}
\end{equation}
which is the Buchdahl radius~\cite{Buchdahl:1959zz,Andreasson:2007ck}, where clocks run three times slower than at infinity.
In terms of the extrinsic curvatures, tracelessness says that the shell has the same mean curvature in the exterior as in
the reference, $K_{\rm out}=K_{\rm ref}$, and this is the form in which we use it with rotation.

The junction fixes the energy density of the matter, but it fixes the temperature only through the microscopic constant of
the radiation, since radiation in two dimensions at local temperature $\mathcal T$, measured by an observer moving with the matter, has $\varepsilon=a\,\mathcal T^3$ and an entropy density
$s=3\varepsilon/(2\mathcal T)$, with $a$ a constant. The constant belongs to the microscopic description of the matter and
grows with the number of species, but neither the geometry nor any observable depends on it, and we return to what
fixes it in Sec.~\ref{sec:species}. Earlier work took the matter of the static shell to
be at the local Unruh temperature of static observers just outside the shell~\cite{Unruh:1976db,Danielsson:2017riq},
$\mathcal T_U=8/(27\pi M)=2/(3\pi R)$. In that picture the shell is heated through the Unruh effect, slowly compared
with the time on which the gas thermalizes, and it loses energy by Hawking radiation on a timescale far longer than that of
accretion. For equilibrium we need only that the temperature be uniform,
and on a sphere it is uniform by symmetry, so the static shell is in equilibrium whatever its temperature. On a rotating shell uniformity is no longer automatic, and equilibrium becomes a real condition
(Sec.~\ref{sec:equilibrium}).

\section{The rotating black shell in equilibrium: formulation}
\label{sec:setup}

With rotation the ingredients stay the same, but the problem becomes much larger. As for the static shell
(Sec.~\ref{sec:static}), three geometries are glued together along the shell, and the matter on it, identified by
subtracting an empty reference, must be traceless. Now, however, the exterior is no longer Schwarzschild and the shell is no
longer round. The AdS interior can also carry tides, and as long as nothing fixes them, the shell is undetermined. We will find that the equilibrium of the matter fixes them, since it gives exactly one condition for each tide.

\subsection{Assumptions}
\label{sec:assumptions}

We collect our assumptions here so that later sections can refer to them. We motivate each of them where it is used, and
in Sec.~\ref{sec:discussion} we return to the ones on which our results depend most.
\begin{itemize}
  \item[\hypertarget{assm:A1}{\textbf{A1}}] \emph{Symmetry.} Stationary, axisymmetric and symmetric under reflection through the equator.
  \item[\hypertarget{assm:A2}{\textbf{A2}}] \emph{Exterior.} Asymptotically flat vacuum, with multipole moments set by the shell.
  \item[\hypertarget{assm:A3}{\textbf{A3}}] \emph{Tidally deformed AdS.} The interior is the most general regular, horizonless vacuum with a negative
    cosmological constant that Assumption \As{1} allows (Sec.~\ref{sec:ads}), with a microscopic curvature length, $kM\to\infty$. Being
    regular, it carries no angular momentum of its own.
  \item[\hypertarget{assm:A4}{\textbf{A4}}] \emph{Tidally deformed Minkowski.} The reference is the most general regular $\Lambda=0$ vacuum that Assumption \As{1}
    allows (Sec.~\ref{sec:ref}), taken to be what the collapsing matter enclosed before the AdS interior replaced it.
  \item[\hypertarget{assm:A5}{\textbf{A5}}] \emph{Tracelessness.} The matter is traceless everywhere on the shell.
  \item[\hypertarget{assm:A6}{\textbf{A6}}] \emph{Equilibrium.} The local temperature of the matter is that of two-dimensional radiation,
    $\mathcal T=(\varepsilon/a)^{1/3}$, and the matter obeys Tolman's law and rotates rigidly, Eq.~\eqref{eq:thermalconds}.
    Its two pressures are not assumed equal; equilibrium makes them so (Sec.~\ref{sec:matter}).
\end{itemize}
Assumptions \As{1}--\As{3} fix the symmetry, the asymptotics and the kind of AdS interior, and Assumptions \As{4}--\As{6}
decide what the matter is and in which state it is found. With Assumption \As{4} the brane is the junction between the AdS interior and
the reference, and the matter is the junction between the reference and the exterior, Eq.~\eqref{eq:split}. By allowing the AdS interior to have the most general tides that
regularity permits, Assumption \As{3} leaves two functions of latitude free, and Assumption \As{6} fixes them. We assume neither the shape of the shell nor the stress of the matter on it. Together with the exterior and the tides of
the AdS interior, they follow from Assumptions \As{1}--\As{6} for a given mass and angular momentum.

\subsection{Exterior}
\label{sec:exterior}

Because the shell has no horizon, the exterior need not be Kerr. By Assumptions \As{1} and \As{2} it can be written in the
Lewis--Papapetrou form~\cite{Bardeen:1971},
\begin{align}
  ds^2= & -e^{2\nu(\rho,z)}dt^2+\rho^2e^{-2\nu}\big(d\phi-\omega(\rho,z)\,dt\big)^2\nonumber \\
  & +e^{2\mu(\rho,z)}\big(d\rho^2+dz^2\big).
  \label{eq:metric}
\end{align}
Two of its functions have a direct meaning for the zero-angular-momentum observers (ZAMOs)~\cite{Bardeen:1972fi}, who are
carried around the axis with the local inertial frames: the lapse $N(\rho,z)\equiv e^\nu$ is the rate of their clocks
relative to clocks at infinity, and $\omega(\rho,z)$ is the angular velocity with which they are dragged around the axis.
Far away $N^2\simeq1-2M/r$ and $\omega\simeq2J/r^3$, and these leading terms contain only the mass $M$ and the angular momentum $J$. The black shell differs from Kerr in the rest of the far field, which the Geroch--Hansen moments
$M_2,J_3,M_4,\dots$ summarize. For Kerr the horizon fixes these moments in terms of the first two, as $-J^2/M$, $-J^3/M^2$, $J^4/M^3$ and so
on~\cite{Carter:1971zc,Robinson:1975bv}. The shell has no horizon, and its moments depend on the shell itself, just as the
shape and composition of a star fix its quadrupole.

To find the exterior we solve the vacuum equations, a coupled elliptic system for $\nu$ and $\omega$, and obtain $\mu$ from
them by integration (Appendix~\ref{app:solvers}). We solve them outside a surface that is itself unknown, and we describe both in prolate spheroidal coordinates
$(x,y)$,
\begin{equation}
  \rho=\sigma\sqrt{(x^2-1)(1-y^2)},\qquad z=\sigma xy ,
  \label{eq:prolate}
\end{equation}
with $y$ the cosine of a polar angle and $\sigma$ a constant length.\footnote{In the $(\rho,z)$ plane the curves of
constant $x$ are ellipses and those of constant $y$ hyperbolas, all with foci on the axis at $z=\pm\sigma$, so that
$\sigma$ is the focal length [Fig.~\ref{fig:grids}(a)].} In these coordinates the shell is a surface $x=X(y)$,
and we choose $\sigma$ so that the poles of the shell lie at $x=5/4$. For the static shell the poles lie on the
axis at $z=5M/4$, so this choice gives $\sigma=M$. The prolate coordinates then agree with Schwarzschild's, $r=M(1+x)$, and
the shell is the sphere $x=5/4$, at the Buchdahl radius $r=9M/4$. For the rotating shell we do not know where the poles lie
until we solve for the exterior, and we find $\sigma$ together with the shape $X(y)$.

\subsection{An AdS interior with tides}
\label{sec:ads}

We now turn to the inside of the shell. Pure AdS fits inside a round shell, but a shell that is not round can deform the
AdS interior, and a Newtonian example shows how. Inside a hollow Newtonian shell the potential obeys the Laplace
equation, and its solutions that are regular at the center are the growing harmonics $\sum_lc_lr^lP_l(\cos\theta)$. A shell
that is not spherical therefore encloses a tidal field, which the shell around it sets, although the interior itself stays
empty. The AdS interior of a rotating black shell can respond in the same way, and we now look at what this means for the
junction.

The AdS interior is a further spacetime to solve for, but the junction depends on only a small part of it. Because the AdS length is microscopic, the shell lies close to the conformal boundary of the AdS interior.
The junction then depends on the metric induced on the shell only up to a factor that may vary over the shell, and apart
from that factor the induced metric is the metric of the boundary. For pure AdS the boundary is the static
Einstein universe $\mathbb R\times S^2$~\cite{Hawking:1973uf}, but a regular AdS interior can have a more general boundary.
If we label the points of the shell by the exterior coordinates $(t,y,\phi)$, the most general boundary that Assumption \As{1} allows is
\begin{align}
  h=R(y)^2\Big[ & -\tA^2e^{2T(\Theta)}dt^2+d\Theta^2\nonumber \\
  & +\sin^2\!\Theta\,\big(d\phi+[\Omega+W(\Theta)]\,dt\big)^2\Big].
  \label{eq:hads}
\end{align}
The factor $R(y)$ is the radius of the shell in the AdS interior, and $\Theta(y)$ tells us to which point of the round
sphere the point $y$ of the shell is glued, while the constants $\tA$ and $\Omega$ rescale time and rotate the AdS
interior rigidly relative to the exterior. The new ingredients are the two functions $T(\Theta)$ and $W(\Theta)$, which depend on
latitude and have no constant part. We call them the \emph{tides} of the AdS interior because they play the role of the
Newtonian tidal field $\sum_lc_lr^lP_l$. The tide $T$ is of mass type and changes the rate of clocks from pole to equator,
while the tide $W$ is of current type and rotates the frames of the AdS interior differentially. For pure AdS both tides
vanish, $T=W=0$.

In Eq.~\eqref{eq:hads} each point of the shell stays glued to the same point of the AdS interior, since $\Theta$
depends on $y$ but not on $t$. This follows from Assumptions~\As{1} and~\As{3} (Appendix~\ref{app:sol-gluing}). A
gluing that changed with time would make the induced metric time-dependent, unless it moved along a symmetry of the
boundary, and those motions are either the constants $\tA$ and $\Omega$ already in Eq.~\eqref{eq:hads} or excluded by
the two assumptions. A differential rotation of the frames of the AdS interior that is stationary is described
instead by the tide $W$ (Fig.~\ref{fig:winding}).

The exterior must induce the same metric on the shell, and comparing Eq.~\eqref{eq:hads} with Eq.~\eqref{eq:metric}
gives, at each point $y$ of the shell,
\begin{equation}
  \begin{aligned}
    N\big|_{\rm shell}      & =\tA\,R(y)\,e^{T(\Theta(y))},\\
    \omega\big|_{\rm shell} & =-\big[\Omega+W(\Theta(y))\big].
  \end{aligned}
  \label{eq:NRT}
\end{equation}
Equation~\eqref{eq:NRT} shows the role of the tides. Without them the lapse on the shell would be proportional to its radius
in the AdS interior, and all ZAMOs on the shell would go around at the same rate, as they do on a Kerr horizon. The
tides relax these two rigid relations and nothing else, because beyond its conformal boundary the AdS interior adds only
the tension of the brane. (Whether a regular AdS interior with a given boundary exists is a separate question, which we
  answer in Sec.~\ref{sec:bubble}. Whether it is unique does not matter for the shell, since any two AdS interiors with
the same boundary give the same junction.)

\subsection{Reference and tracelessness}
\label{sec:ref}

The reference needs more care because it identifies the matter: a reference with freedom of its own would make the
matter arbitrary, and we now show that it has none. By Assumption \As{4} the reference is the empty interior of the collapsing thin
shell, which the AdS interior later replaces (Sec.~\ref{sec:formation}). For a spherical shell it is flat space, but for a rotating shell it cannot be flat, because clocks on the
shell run slower at the equator than at the poles, whereas a surface at rest in flat space has the same redshift
everywhere. The reference is therefore flat space deformed by the tidal field of the shell around it: a metric of the
form~\eqref{eq:metric}, regular at the center, whose potential $\nu_{\rm ref}$ is a sum of growing harmonics, the
Newtonian tidal field once more. Where $W\neq0$ the reference also carries current-type tides, in the form of a frame
dragging $\omega_{\rm ref}$ that is regular at the center and matches $W$ on the shell. All of this follows from the requirement that the reference be the regular solution of the vacuum equations inside the shell whose induced metric agrees
with that of the shell, up to a constant rescaling $B$ of its time. The reference must reproduce the full induced metric,
whereas the AdS interior matches only its conformal class, the metric up to a factor that may vary over the shell. Of the solutions with these properties we take the one
connected to flat space.

By Assumption \As{5} the matter is traceless, which by Eq.~\eqref{eq:split} reads
\begin{equation}
  K_{\rm out}=K_{\rm ref}\qquad\text{at every point of the shell.}
  \label{eq:trace}
\end{equation}
For the static shell this was one equation for the radius, whereas for the rotating shell it is one equation at each
latitude, which fixes the shape $X(y)$. So far, then, the three geometries and the shape are fixed once the tides are
given, but nothing yet fixes the tides themselves.

\subsection{Equilibrium of the matter}
\label{sec:equilibrium}

The junction conditions can be satisfied for any tides, so they leave the tides undetermined. We expect the equilibrium of the matter to fix the tides. To see how, consider any choice of
the tides. For each choice the junction conditions and tracelessness determine the exterior, the shape of the shell and
the reference, and with them the stress tensor of the matter, Eq.~\eqref{eq:split}, and we can check whether this matter
is in equilibrium. For that we need its temperature and its velocity, and both can be read off from the stress tensor, which by the symmetries splits into the meridional pressure
$p_y=S^y{}_y$ and a block in $(t,\phi)$. The timelike eigenvector of this block defines the rest frame of the matter,
\begin{equation}
  u=\frac{\xi_{\rm m}}{N_{\rm m}(y)},\qquad \xi_{\rm m}=\partial_t+\Omega_{\rm m}(y)\,\partial_\phi,\qquad N_{\rm m}(y)\equiv|\xi_{\rm m}| ,
  \label{eq:restframe}
\end{equation}
and its eigenvalue is $-\varepsilon(y)$, while the other eigenvalue is the azimuthal pressure $p_\phi(y)$. Here
$\Omega_{\rm m}(y)$ is the angular velocity of the matter as seen from infinity, and $N_{\rm m}(y)$ is the redshift factor
of its rest frame. For radiation in two dimensions the energy density gives the local temperature,
$\mathcal T(y)=[\varepsilon(y)/a]^{1/3}$.

For tides chosen at will, the matter is not in equilibrium: its redshifted temperature $\mathcal TN_{\rm m}$ varies
over the shell, its angular velocity varies with latitude, and its two pressures differ. A gas in that state conducts
heat toward the colder latitudes and is sheared by its differential rotation, and since both processes produce entropy,
such a shell would not stay as it is.\footnote{The shell with a pure-AdS interior is an example. It can be stationary
only if its matter neither conducts heat nor has viscosity (Appendix~\ref{sec:pure-why}).} The state toward which the gas relaxes, and the only one in which it can remain,
satisfies~\cite{Tolman:1930ona}
\begin{equation}
  \mathcal T(y)\,N_{\rm m}(y)=\Tinf,\qquad \Omega_{\rm m}(y)=\OmL
  \label{eq:thermalconds}
\end{equation}
at every latitude, with constants $\Tinf$ and $\OmL$. The first condition is Tolman's law: the temperature measured at
infinity is the same everywhere, so the gas is hotter where the redshift is stronger, just as the interior of a star is
hotter where it lies deeper. The second condition is rigid rotation, so that every latitude of the gas goes around at the
same angular velocity $\OmL$, and the values of $\Tinf$ and $\OmL$ are not prescribed but follow from the solution. The
two conditions are our Assumption \As{6}, and from here on we derive their consequences.

Equilibrium thus imposes two conditions on functions of latitude, one of mass type and one of current type, and the tides
are two free functions of the same two types. The AdS interior can therefore carry exactly the tides that the equilibrium
of the matter needs, and we solve the junction conditions and Eq.~\eqref{eq:thermalconds} together, with $T$ and $W$
among the unknowns. The two conditions resemble those that hold on a black-hole horizon: the uniform temperature $\Tinf$
plays the role that the surface gravity plays for a Kerr horizon, and rigid rotation plays the role of the rigidity of the
horizon. On the shell, however, the matter rotates rigidly but the frames do not, since by
Eq.~\eqref{eq:NRT} the ZAMOs on the shell go around at a rate that varies with latitude (Sec.~\ref{sec:ergo}).

\subsection{The complete problem}
\label{sec:problem}

\begin{figure*}[t]
  \includegraphics[width=\textwidth]{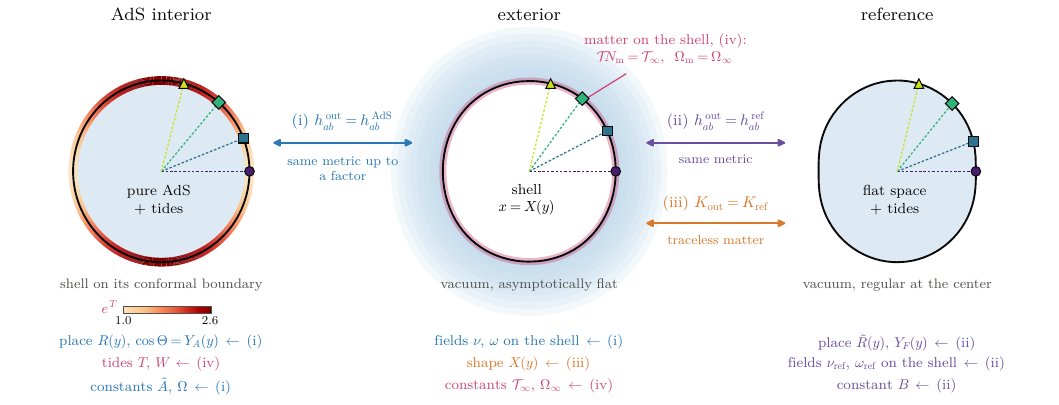}%
  \caption{How conditions \eqref{eq:eqi}--\eqref{eq:eqiv} fix the shell, drawn with the solution at $\chi=0.9$. The
    shell is one surface, located in each of the three geometries: on the conformal boundary of the AdS interior, at
    $\cos\Theta=Y_A(y)$, with the boundary coloured by $e^{T}$ (left); at $x=X(y)$ in the exterior, drawn at the radius
    $M+\sigma X(y)$ (center); and at the radius $\tilde R(y)$ and polar cosine $Y_F(y)$ in the reference (right). Each
    panel is drawn to its own scale. The symbols mark the same points of the shell, at exterior latitude $y=0$, $0.45$,
    $0.8$ and $0.97$, as in Fig.~\ref{fig:grids}. Conditions (i) and (ii) glue the exterior to the AdS interior and to
    the reference, (iii) relates the two sides of the matter, and (iv) acts on the matter itself. Below each geometry
    are its unknowns, coloured by the condition that most directly fixes them; the constants are fixed by the uniform
    parts of the conditions (Table~\ref{tab:sol-count}).}
  \label{fig:matching}
\end{figure*}

To see whether the rotating shell is now fixed by its mass and spin, we count the unknowns against the conditions that
they must satisfy. The vacuum equations determine the fields outside the shell and in the reference once their values on
the shell are known, so the count comes down to the shell itself. At every point of the shell four conditions must hold,
\begin{align}
  h^{\rm out}_{ab} & =h^{\rm AdS}_{ab},\tag{i}\label{eq:eqi} \\
  h^{\rm out}_{ab} & =h^{\rm ref}_{ab},\tag{ii}\label{eq:eqii} \\
  K_{\rm out} & =K_{\rm ref},\tag{iii}\label{eq:eqiii} \\
  \mathcal TN_{\rm m} & =\Tinf,\qquad \Omega_{\rm m}(y)=\OmL .\tag{iv}\label{eq:eqiv}
\end{align}
Each condition fixes its own set of unknown functions of latitude (Fig.~\ref{fig:matching}). Gluing to the AdS interior, condition (i), gives four
equations, which fix the two exterior fields $\nu$ and $\omega$ on the shell and the two functions that place the shell
in the AdS interior. Gluing to the reference, condition (ii), gives four more, which fix the two reference fields on the
shell and the two functions that place the shell in the reference. Tracelessness, condition (iii), fixes the shape $X(y)$,
and equilibrium, condition (iv), fixes the two tides $T$ and $W$. That makes eleven equations for eleven unknown functions
at each latitude. The five constants $\tA$, $\Omega$, $B$, $\Tinf$ and $\OmL$ are fixed by the uniform parts of the
conditions (Appendix~\ref{app:sol-count}).

Equal numbers of equations and unknowns are necessary for the shell to be fixed, but not sufficient, since the
equations must also be independent. We show in Sec.~\ref{sec:methods} that they are, order by order in the spin and at
finite spin.

Before we solve the problem at all orders in Sec.~\ref{sec:methods}, we can already see in closed form how this count
works at the lowest order in the spin, where the tide is a single number and Tolman's law is the one equation that fixes
it (Appendix~\ref{app:slow}). At order $\chi^2$ the
exterior is the Hartle--Thorne metric~\cite{Hartle:1967he,Hartle:1968si}, whose quadrupole is free, and the tide of the AdS
interior is $T(\Theta)=\tau P_2(\cos\Theta)$. The junction and tracelessness relate the quadrupole to the tide,
\begin{align}
  \frac{M_2}{M_2^\Kerr} & =1-\frac{22528}{1215\,(573\ln3-548)}\nonumber \\
  & \quad+\frac{256}{5\,(573\ln3-548)}\,\frac{\tau}{\chi^2}\nonumber \\
  & \simeq0.7725+0.628\,\frac{\tau}{\chi^2} .
  \label{eq:M2tau}
\end{align}
Equation~\eqref{eq:M2tau} is exact at this order, and it shows that the quadrupole depends linearly on the tide and that
without a tide it lies below Kerr's, at $0.77$ of Kerr's value. The quadrupole equals Kerr's value only for one particular
tide, $\tau\simeq0.36\,\chi^2$, which nothing in the junction singles out. Without equilibrium the quadrupole of a slowly rotating shell would remain undetermined, because it depends on the tide. Tolman's law gives the missing equation, which at this order is one equation for $\tau$ with the solution
\begin{equation}
  \tau=\frac{32(111\ln3-460)}{729(135\ln3-172)}\,\chi^2\simeq0.6265\,\chi^2,
  \label{eq:tauT}
\end{equation}
for which $M_2/M_2^\Kerr\simeq1.166$. The quadrupole then lies above Kerr's, and in Sec.~\ref{sec:lightrings} we will see that
this excess moves the light ring and the ISCO outward.

At the same order the tide that Tolman's law selects is also the only one for which the matter is isotropic, and for any
other value of $\tau$ the two pressures differ. Section~\ref{sec:matter} shows that this holds at every order: for
traceless, rigidly rotating matter, Tolman's law and isotropy are equivalent.

\section{Constructing the solution}
\label{sec:methods}

We solve the problem of Sec.~\ref{sec:problem} in two ways, which complement each other. The first is an expansion in
the spin about the static shell. It gives the coefficients of every quantity in the spin, some of them in closed form,
and it shows order by order that the conditions fix the solution. We carry it through the fourteenth order, but nothing
in the method stops there, and it could be continued to any order. The second method solves the nonlinear equations
directly and follows the family toward the extremal limit, $\chi\to1$.\footnote{We stop at $\chi=0.999$ for practical
reasons only: closer to the limit the structure at the equator steepens, and resolving it needs all resolutions raised
together (Appendix~\ref{app:convergence}).} Both methods see the AdS interior only through its boundary metric, and in
Sec.~\ref{sec:bubble} we construct a regular interior with that boundary. Appendix~\ref{app:solvers} describes the
solvers and Appendix~\ref{app:convergence} their convergence. The solvers we wrote for this work, together with a
document that describes their implementation, are publicly available in our repository~\cite{Danielsson:2026code}.

\subsection{Solving for the shell}
\label{sec:solvers}

The series follows the slow-rotation expansion of Refs.~\cite{Hartle:1967he,Hartle:1968si}. Every order is a linear
problem on a background that we know exactly, the static shell, whose exterior is Schwarzschild. There the perturbation
equations separate in Legendre polynomials of the latitude, with radial solutions that can be written in closed form, so
the exterior has no numerical error. At each order the eleven unknown functions of Sec.~\ref{sec:problem} become a
finite set of coefficients: the amplitudes of the exterior modes that decay at infinity, which are the multipole
moments; the amplitudes of the modes of the reference that are regular at its center, which are its tides; and the
coefficients of polynomials in the latitude for the shape of the shell, its positions in the AdS interior and in the
reference, and the tides $T$ and $W$ (Appendix~\ref{app:sol-series}).

Expanded to the same order, the junction and equilibrium conditions are linear in these coefficients, because the stress
of the matter, its rest frame and its temperature are expanded as series as well. At every order through the fourteenth
the resulting system has full rank, so the conditions fix every multipole moment and every tide, and each order can be
solved once the lower ones are known. The equations of Sec.~\ref{sec:problem} are therefore independent, and the count
there is not only balanced but determines the shell. Both tides are needed for this, as the count suggests: with
Tolman's law alone, and $W=0$, the matter comes out anisotropic and rotates differentially.

A series about the static shell cannot follow the family to the extremal limit, where the lapse on the shell tends to
zero as $\chi\to1$ (Sec.~\ref{sec:extremal}), so the second method solves the nonlinear equations as they stand. This
is a free-boundary problem of the kind familiar from rotating stars~\cite{Bonazzola:1998qx,Ansorg:2001pe}: the shape of
the shell is itself unknown, so the domain on which the exterior fields live is unknown too. We remove the difficulty
with the radial coordinate $s=X(y)/x$, which puts the shell at $s=1$, whatever its shape, and spatial infinity at $s=0$
[Figs.~\ref{fig:grids}(a) and~\ref{fig:grids}(b)]. The unknown shape then moves from the boundary of the domain into the
coefficients of the equations. The reference gets a grid of its own, which fills the shell from the inside. We represent
all functions by their values at Chebyshev points, impose the field equations at the interior nodes and conditions
\eqref{eq:eqi}--\eqref{eq:eqiv} at the nodes of the shell, and solve the resulting nonlinear system by Newton's method.
A continuation in the spin, starting at the
static shell, gives the whole family (Appendix~\ref{app:sol-np}).

The two methods agree to many digits at low spin. Around $\chi\approx0.7$ the series, summed by Pad\'e approximants,
begins to show its truncation, and above that we use the nonperturbative solution, which converges spectrally up to
$\chi=0.999$ (Fig.~\ref{fig:multipoles}a and Appendix~\ref{app:convergence}). For each spin we therefore find one
solution on the branch that grows from the static shell; branches not connected to it are not excluded. Among the
results, the tides that equilibrium selects for the AdS interior (Fig.~\ref{fig:tides}) are the input for the next step.

\subsection{A regular AdS interior exists}
\label{sec:bubble}

In Sec.~\ref{sec:ads} we left open whether a regular AdS interior with the boundary metric~\eqref{eq:hads} exists.
The shell solvers do not need it, since they use the AdS interior only through this boundary, but the shell makes sense
only if such an interior exists.

\begin{figure}[t]
  \includegraphics[width=\columnwidth]{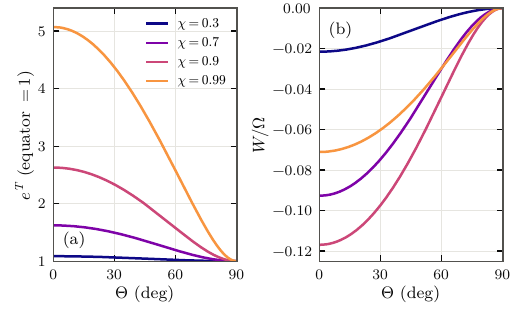}
  \caption{The tides of the AdS interior against the polar angle $\Theta$ on its boundary ($\Theta=0$ at the pole), at four spins. (a) $e^{T}$, normalized to the equator. (b) $W$ in units of the rigid rotation $\Omega$.}
  \label{fig:tides}
\end{figure}

Its existence is not obvious, because the tides are not small (Fig.~\ref{fig:tides}). For small tides the interior is a
small perturbation of pure AdS, but the mass-type tide $T$ must keep the redshifted temperature uniform while the lapse
on the shell varies strongly between equator and pole, and at $\chi=0.99$ the factor $e^T$ at the pole is about five
times its value at the equator. The current-type tide $W$ is smaller, at most about a tenth of $\Omega$. We therefore
construct the interior itself.

We pose this as a boundary-value problem. The boundary is the conformal class~\eqref{eq:hads} with the tides of the
shell, and inside it we look for a solution of the Einstein equations with a negative cosmological constant that is
smooth at the center and on the axis and whose lapse is positive everywhere, so that it has no horizon. We write its
metric as pure AdS with the tides on the boundary, corrected by six unknown functions of the radius and the polar angle
(Appendix~\ref{app:bubble}). The Einstein equations do not fix the coordinates, so as they stand they do not form an
elliptic system that Newton's method can solve. The Einstein--DeTurck method~\cite{Headrick:2009pv} fixes the
coordinates by adding a term built from a vector $\xi$ that measures how far the connection of the metric differs from
that of a fixed background metric, and a solution of the modified equations is a solution of the Einstein equations
where $\xi$ vanishes. We discretize the six functions spectrally, on the grid of Fig.~\ref{fig:grids}(d), and solve by
Newton's method. Pure AdS is far from the solution when the tides are large, so we do not start from it directly:
we impose a growing fraction of the boundary data and raise it in steps from zero, which is pure AdS, to one, in a
continuation in the amplitude.

At every spin from $\chi=0.3$ to $0.999$ the continuation reaches the full boundary data, and the interior it arrives at
is regular and has no horizon: the lapse stays positive everywhere, and no ergoregion forms (Appendix~\ref{app:bubble}).
Each of these shells therefore has a regular, horizonless AdS interior with the required boundary.

\begin{figure*}[t]
  \includegraphics[width=\textwidth]{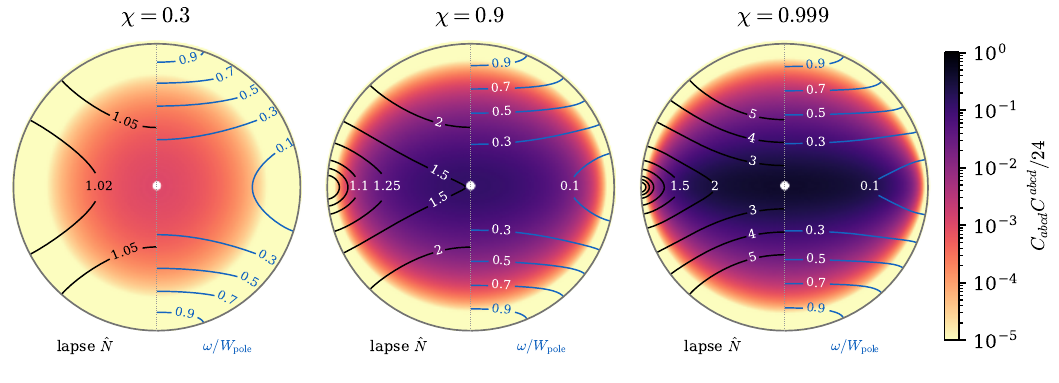}%
  \caption{The AdS interior at three spins, in a section through the axis, drawn in the radius $2\varrho/\pi$. The grey
    circle is the conformal boundary, where the shell sits. This radius magnifies the center: half of each panel lies
    within one AdS length of it, whereas the shell is at $r\approx9M/4\gg\ell_{\rm AdS}$. Colour: the squared Weyl
    curvature $C_{abcd}C^{abcd}$ in units of $24/\ell_{\rm AdS}^4$, the squared curvature of pure AdS. Left halves: the
    lapse $\hat N$ of Eq.~\eqref{eq:bubblemetric} ($1$ in pure AdS, $e^{T}$ on the boundary), with the same levels in every panel. Right halves: the frame
    dragging $\omega=-g_{t\phi}/g_{\phi\phi}$ relative to its value at the boundary pole. The center, $2\varrho/\pi<0.04$,
  is not evaluated.}
  \label{fig:adsinterior}
\end{figure*}

Figure~\ref{fig:adsinterior} shows what the tides do inside, at three spins. The shell fixes only the boundary
values, $e^T$ and $W$ on the rim of each panel, and everything inside follows from the field equations. The tides reach
deep into the interior: the lapse changes throughout it, and at the center it lies between its boundary values at the
equator and at the pole, while the frame dragging grows steadily with height above the equatorial plane. The clearest measure of the deformation is the Weyl curvature, which vanishes in pure AdS. It is
largest near the center, and it grows from about a thousandth of the curvature of pure AdS at $\chi=0.3$ to about $0.37$
of it at $\chi=0.999$. At high spin the AdS interior is therefore far from pure AdS, but it remains regular.

The continuation finds the interior that is connected to pure AdS and says nothing about other interiors with the same
boundary. Such interiors would give the same shell (Sec.~\ref{sec:ads}), so they would not change our results.

\section{The matter on the shell}
\label{sec:matter}

Equilibrium enters the problem as two conditions on the matter, Tolman's law and rigid rotation. In this section we
show what they make of it: an isotropic gas of radiation, concentrated toward the equator and rotating faster than the
frames around it, which satisfies the energy conditions at every spin.

\subsection{Equilibrium makes the matter a perfect fluid}

We did not assume that the matter is isotropic (Sec.~\ref{sec:assumptions}), but the conditions we imposed on it make it
so. This matters for what follows, because the first law of Sec.~\ref{sec:firstlaw} needs a perfect fluid that rotates
rigidly. The matter is conserved on its own (Sec.~\ref{sec:formation}), and by rigid rotation its velocity lies along
the Killing vector $\xi_{\rm m}=\partial_t+\OmL\partial_\phi$, so that its acceleration is $\partial_l\ln N_{\rm m}$, with
$l$ the proper length along a meridian. By tracelessness the pressures are $p_{y,\phi}=\varepsilon/2\pm q$, and the meridional
component of $\nabla_aS^a{}_b=0$ reads
\begin{equation}
  \tfrac12\partial_l\varepsilon+\partial_lq+\big(\tfrac32\varepsilon-q\big)\,\partial_l\ln N_{\rm m}
  +2q\,\partial_l\ln(N_{\rm m}\rho_{\rm m})=0,
  \label{eq:meridional}
\end{equation}
with $\rho_{\rm m}$ the radius of the circle of latitude in the rest frame of the matter. Tolman's law for
radiation gives $\varepsilon=a\Tinf^3/N_{\rm m}^3$, the terms in $\varepsilon$ cancel, and what remains is a homogeneous
equation for $q$, whose solution is $q=C/(N_{\rm m}\rho_{\rm m}^2)$. At each pole the circle of latitude shrinks to a
point, $\rho_{\rm m}\to0$, and $q$ would diverge unless $C=0$, so a regular shell is isotropic. Conversely, $q=0$ in
Eq.~\eqref{eq:meridional} gives back Tolman's law. For traceless, rigidly rotating matter, Tolman's law and isotropy are
therefore equivalent, and the matter in equilibrium is a perfect fluid of radiation,
\begin{equation}
  S^a{}_b=\tfrac32\varepsilon\,u^au_b+\tfrac12\varepsilon\,\delta^a{}_b,\qquad \varepsilon(y)=\frac{a\,\Tinf^3}{N_{\rm m}(y)^3}.
  \label{eq:perfect}
\end{equation}
At second order in the spin the equivalence can be seen in closed form [Eq.~\eqref{eq:thm-aniso}], and our solutions are
isotropic at every order of the series and, at every spin, to the accuracy of the numerical grid
(Appendices~\ref{app:sol-series} and~\ref{app:convergence}).

The matter in equilibrium differs from the surface of a horizon in two visible ways: it is not spread evenly over the
shell, and it does not go around with the local frames. By Tolman's law the gas is hotter where the redshift is
stronger, and its energy density follows its temperature, so the matter collects on the equator, where the lapse is
smallest. At $\chi=0.9$ the energy density on the equator is five times that at the poles, and the local temperature
there is $1.7$ times higher. The matter also rotates faster than the frames around it. For the slowly rotating shell
$\OmL=5\omega/4$ (Appendix~\ref{app:slow}), and at higher spin the ratio depends on latitude, because the frames shear
and the matter does not (Sec.~\ref{sec:ergo}). At $\chi=0.9$ the ratio is $1.06$ on the equator and $1.20$ at the
poles, so that relative to the ZAMOs the matter on the equator moves at about a quarter of the speed of light.

\subsection{Energy conditions and the brane}

\begin{figure}[t]
  \includegraphics[width=\columnwidth]{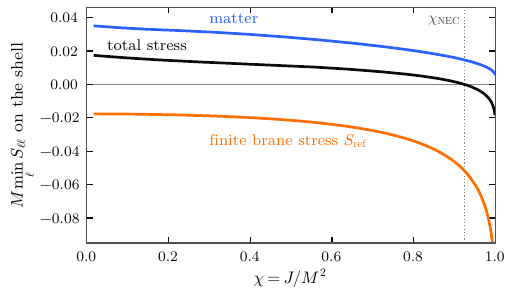}
  \caption{Smallest null energy $S_{ab}\ell^a\ell^b$ over the shell against the spin, for the matter, for the finite brane stress $S_{\rm ref}$ and for their sum, which is the null energy of the total stress, since the tension of the brane does not contribute. The matter stays positive at every spin and $S_{\rm ref}$ negative; the sum turns negative at $\chi=0.924$ (dotted).}
  \label{fig:gasspin}
\end{figure}

Because the matter is radiation with a timelike rest frame, it satisfies the null, weak and dominant energy conditions
everywhere on the shell and at every spin (Fig.~\ref{fig:gasspin}), and it never loses its rest frame. Nothing
in the matter therefore limits how fast the shell can rotate, and the family continues to the extremal limit
(Sec.~\ref{sec:extremal}).

The finite part of the brane stress, $S_{\rm ref}$ of Eq.~\eqref{eq:Sref}, behaves differently. Its energy density is
negative already for the static shell, where it is $-1/(4\pi R)$, and it violates the null energy condition at every
spin. We do not count it as matter, because it is the stress of the geometry that the AdS interior replaced, and the
quasilocal stress of Brown and York makes this precise. Varying the gravitational action with respect to the metric of
a timelike boundary defines the Brown--York stress~\cite{Brown:1992br}, $\tau^{ab}\equiv-(K^{ab}-Kh^{ab})/8\pi$, which
is not the stress of any matter: it records, on the boundary, the gravitational field inside the boundary, and it is
defined only up to a reference term, the same quantity for the boundary embedded in a reference space. The standard
choice subtracts the value in empty space, as we did in Eq.~\eqref{eq:split}. With the empty interior as the reference,
$-(k/4\pi)h^{ab}+S_{\rm ref}^{ab}$ is the stress that follows from the brane action
\begin{equation}
  I_{\rm brane}[h]=-\frac{k}{4\pi}\int\!\sh+I_{\rm vac}[h],
\end{equation}
a tension plus the on-shell gravitational action of the vacuum that would fill the shell. The term $S_{\rm ref}$ is
therefore the Brown--York stress of that vacuum, and its negative energy density is a property of the geometry and not
of any matter. The traceless matter, in turn, is the quasilocal stress of the exterior with the reference subtracted, and
its energy stays within one percent of its static value $3M/2$ up to $\chi=0.95$ (Appendix~\ref{app:sol-emat}).

The tension of the brane drops out of every null projection, since $h_{ab}\ell^a\ell^b=0$, so the null energy of the total
stress on the shell is that of the matter plus $S_{\rm ref}$. The total stress satisfies the null energy condition up to
$\chi=0.924$ and violates it above, first at latitude $48^\circ$ and for null directions along the prograde azimuth
(Fig.~\ref{fig:gasspin}). This violation decides where light can leave the shell tangentially, and we use it in
Sec.~\ref{sec:limb}.

\section{Thermodynamics of the shell}
\label{sec:thermo}

We took the matter to be in equilibrium because that is the state of largest entropy and the only stationary one. If this
is right, each shell we found should be a maximum of the entropy of its matter at fixed mass and angular momentum, and we
would like to check that. For this we need a first law, which ties changes of the entropy to changes of $M$ and $J$. For the black
shell a first law is not obvious, because the brane and the AdS interior could in principle do work when the shell changes.
We show that they do not, so that the first law and the Smarr relation contain the matter alone. With the first law we
then show that every shell in equilibrium is a stationary point of the entropy at fixed $M$ and $J$, and we find
numerically that it is a maximum among tidal shapes. Up to
Sec.~\ref{sec:species} we treat the matter classically, as radiation with a fixed constant $a$ in
$\varepsilon=a\mathcal T^3$. The constant $a$ is proportional to the number $N_{\rm s}$ of species, the independent fields that
make up the radiation. Holding $a$ fixed therefore holds $N_{\rm s}$ fixed. We also take the brane and the AdS interior
to carry no entropy, so that the entropy is that of the matter. The derivations, and a numerical
test of both laws on our solutions, are in Appendix~\ref{app:firstlaw}.

\subsection{An auxiliary spacetime without brane or AdS interior}
\label{sec:aux}

We can see why the brane and the AdS interior should drop out by building a spacetime that contains neither of them. The
matter is the junction between the reference and the exterior [Eq.~\eqref{eq:split}], and the two induce the same metric
on the shell, so we can glue them together there, with the matter on the shell. The result is a complete, regular,
asymptotically flat spacetime whose only source is the matter, and we call it the auxiliary spacetime. It has the exterior
of the black shell, and hence its $M$ and $J$, but no brane and no AdS interior. These two enter only through the condition
that the metric on the shell has the conformal form~\eqref{eq:hads}.

Because the reference is a regular vacuum ball, its Komar mass and angular momentum vanish, and $M$ and $J$ are given
entirely by integrals over the shell. From here on $S^a{}_b$ is the stress of the matter alone, and $\sh$ is the volume
element of the shell. Integrating over the shell at fixed $t$ gives
\begin{align}
  J & =\int_{-1}^{1}\!dy\int_0^{2\pi}\!d\phi\;S^t{}_\phi\,\sh,\nonumber \\
  M & =2E,\qquad E\equiv-\int_{-1}^{1}\!dy\int_0^{2\pi}\!d\phi\;S^t{}_t\,\sh ,
  \label{eq:komar}
\end{align}
where $E$ is the energy of the matter measured at infinity and the factor of two is the Komar weight of traceless matter.
For the static shell $E$ is the local energy $3M/2$ of Sec.~\ref{sec:matter} times the lapse $1/3$ on the shell. Both
relations hold for any tides, in equilibrium or not, which we use in Sec.~\ref{sec:maximum}, where we vary the tides at
fixed $M$ and $J$.

\subsection{The first law and the Smarr relation}
\label{sec:firstlaw}

To find how the mass changes when the shell changes, we compare two neighbouring stationary solutions, which may differ in
spin or in their tides. For a stationary, asymptotically flat spacetime without a horizon, the Hamiltonian method of Iyer
and Wald~\cite{Iyer:1994ys} gives the change of the mass as an integral over the matter~\cite{Sorkin:1981wd,Iyer:1996ky}. In the
auxiliary spacetime the reference contributes nothing, because it is regular, and
\begin{equation}
  \delta M=\delta E+\frac12\int S^{ab}\,\delta h_{ab}\,\sh\,dy\,d\phi .
  \label{eq:firstvar}
\end{equation}
This relation is purely mechanical and contains no temperature. The entropy enters when we write the stress, in its rest
frame~\eqref{eq:restframe}, as a perfect fluid of radiation with $p=\varepsilon/2$ plus an anisotropic remainder
$\Pi^a{}_b$ [Eq.~\eqref{eq:fluid}]. With the thermodynamics of radiation, the integrand of Eq.~\eqref{eq:firstvar} becomes
$\mathcal TN_{\rm m}\,\delta\hat s+\Omega_{\rm m}\,\delta j$ at every point of the shell, where $\hat s$ and $j$ are the
densities of entropy and angular momentum per unit coordinate area. The anisotropy adds a term of work
proportional to $\Pi$ [Eq.~\eqref{eq:local}], which vanishes when the shell we vary about is isotropic. In equilibrium $\mathcal TN_{\rm
m}=\Tinf$ and $\Omega_{\rm m}=\OmL$ are constants, and the matter of our solutions is isotropic (Sec.~\ref{sec:matter}),
so the constants come out of the integral over the shell, which gives
\begin{equation}
  \delta M=\Tinf\,\delta S+\OmL\,\delta J
  \label{eq:firstlaw}
\end{equation}
for every stationary variation at fixed number of species.

The brane and the AdS interior together do no work when the shell changes. We derived Eq.~\eqref{eq:firstvar} in the
auxiliary spacetime, but the same argument applies in the physical spacetime, because the AdS interior is also a regular
vacuum (Sec.~\ref{sec:bubble}). There it gives the same equation with the total stress of the shell in place of the matter,
and subtracting the two versions shows that the brane and the AdS interior do no work in any variation between stationary
solutions, and that the brane carries no angular momentum. The first law therefore contains the matter alone.

The constant $a$ drops out of the first law and of the Smarr relation below. The junction fixes the energy density of the
matter but not its temperature, and with $\varepsilon=a\mathcal T^3$ we have $\Tinf\propto a^{-1/3}$ and $S\propto
a^{1/3}$, so that $\Tinf\,\delta S$ and $\Tinf S$ depend on the geometry alone [Eq.~\eqref{eq:CI}]. The first law therefore
holds at every temperature scale, as long as $a$ is the same on the two shells compared, and the classical construction
fixes neither the temperature nor the size of the entropy. We return to this in Sec.~\ref{sec:species}.

The Smarr relation follows without comparing neighbouring solutions, since Tolman's law and rigid rotation turn the Komar
relations~\eqref{eq:komar} into
\begin{equation}
  M=\tfrac43\,\Tinf S+2\,\OmL J .
  \label{eq:smarr}
\end{equation}
Equations~\eqref{eq:firstlaw} and~\eqref{eq:smarr} have the form of the laws of black-hole
mechanics~\cite{Bardeen:1973gs,Smarr:1972kt}, $\delta M=\mathcal T_{\rm H}\,\delta S_{\rm BH}+\Omega_{\rm H}\delta J$ and
$M=2\mathcal T_{\rm H}S_{\rm BH}+2\Omega_{\rm H}J$. The laws of the shell differ from these: the entropy
is that of the matter rather than an area, the angular velocity $\OmL$ is that of the matter rather than that of the
local frames, and the entropy term has the coefficient $4/3$ in place of $2$. The coefficient $4/3$ is the classical
value at a fixed number of species of the matter. We explain its origin next, and in Sec.~\ref{sec:species} we argue that
the coefficient becomes $2$, as for Kerr, when the number of species is not conserved.

Not every object in equilibrium has a Smarr relation, and the shell has one because, at fixed $a$, its family has no scale
of its own. The Smarr relation is the integrated form of the first law, in the way the Euler relation $U=TS-pV$ is the
integrated form of $dU=T\,dS-p\,dV$, and it needs the same assumption. If rescaling all lengths by $\alpha$ carries every
equilibrium into another, then $M\to\alpha M$, $J\to\alpha^2J$ and $S\to\alpha^kS$ for some power $k$, and Euler's
theorem together with the first law gives $M=k\,\Tinf S+2\,\OmL J$. For Kerr the entropy is an area, so $k=2$, which is
Smarr's argument~\cite{Smarr:1972kt}. For the shell at fixed $a$ the energy density scales as $\alpha^{-1}$, the
temperature as $\alpha^{-1/3}$ and the entropy as $\alpha^{4/3}$, which gives $k=4/3$. A star has no such relation,
because nuclear matter has scales of its own and its Komar mass contains an integral of the pressure that is not a function
of the global variables (Appendix~\ref{app:firstlaw}). The brane and the AdS interior add no scale, because they enter only
through a conformal class, so the family of black shells is scale-free, as the Kerr family is, although here the absence of
a scale comes from the equation of state of the matter.

\subsection{Equilibrium maximizes the entropy}
\label{sec:maximum}

The first law~\eqref{eq:firstlaw} holds for every variation between neighbouring stationary solutions, and these are the
variations of the spin and of the tides. At fixed $M$ and $J$ it gives $\delta S=0$, so every shell in equilibrium is a
stationary point of the entropy of the matter at fixed mass and angular momentum. The argument is analytic and holds for
any shell whose matter is isotropic, obeys Tolman's law and rotates rigidly [Eq.~\eqref{eq:thermalconds}]. The result is the thin-shell counterpart of the theorems that equilibrium configurations of self-gravitating matter
extremize the entropy~\cite{Sorkin:1981wd,Green:2013ica}.

\begin{figure*}[t]
  \includegraphics[width=\textwidth]{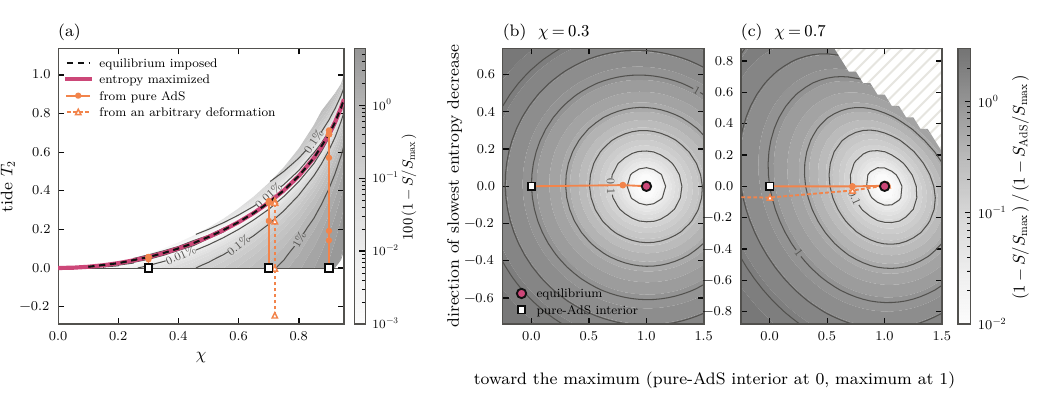}
  \caption{The shell in equilibrium is the maximum of the entropy. (a) Entropy below its maximum at the same spin, $100(1-S/S_{\max})$, against the spin and the quadrupole coefficient $T_2$ of the tide $T$, along the line in tide space from the pure-AdS interior ($T_2=0$, squares) through the maximum. The shells built by imposing equilibrium and those found by maximizing the entropy coincide. Orange: shells out of equilibrium whose entropy we raise at fixed $M$ and $J$, starting from the pure-AdS interior (circles) or, at $\chi=0.7$, from an arbitrarily deformed AdS interior with $T_2=-0.245$ (triangles, drawn slightly to the right). All of them end on the maximum. (b), (c) Entropy on a plane in tide space through the pure-AdS interior (square) and the shell in equilibrium (red circle), at two spins, scaled by its drop at the pure-AdS interior. The vertical direction is the one in which the entropy falls most slowly. The contours close around the shell in equilibrium. Hatched: the matter has no rest frame.}
  \label{fig:ridge}
\end{figure*}

Stationarity alone does not tell us whether the stationary point is a maximum, since it might be a saddle. We test this
in three steps, and Fig.~\ref{fig:ridge} shows them side by side.
\begin{enumerate}
\item \emph{The static shell, in closed form.} For the static shell the second variation of the entropy can be found in
  closed form mode by mode, and it is negative for every tidal mode, of mass type and of current type
  (Appendix~\ref{app:secondvar}).
\item \emph{Finite spin, around the shell in equilibrium.} At fixed spin we treat the tide coefficients as free and solve
  the junction without imposing equilibrium. On the shells built by imposing equilibrium (``equilibrium imposed'' in
  Fig.~\ref{fig:ridge}) the gradient of the entropy then vanishes, and its Hessian is negative definite at every spin up to
  $\chi=0.994$ (Appendix~\ref{app:finitespin}). Its eigenvalues stay away from zero, so no second shell in equilibrium
  lies nearby (Appendix~\ref{app:firstlaw}).
\item \emph{Finite spin, without assuming equilibrium.} Starting from the static shell, we maximize the entropy over the
  same free tides, spin by spin. Up to $\chi=0.95$ the maximum is the shell in equilibrium (``entropy maximized'' in
  Fig.~\ref{fig:ridge}),\footnote{The maximization varies a fixed number of angular modes of the tides. As the spin grows
  the tides need more modes, and at $\chi=0.94$--$0.95$ the truncation begins to show in the highest ones, so we stop
  there. Step~2 covers higher spins.} and Tolman's law, rigid rotation and isotropy come out without being imposed. We also started from
  shells out of equilibrium, at $\chi=0.3$, $0.7$ and $0.9$, and raised their entropy step by step at fixed $M$ and $J$.
  Most of them had a pure-AdS interior, the choice of our earlier work (Appendix~\ref{app:pure}), and one had an
  arbitrarily deformed AdS interior. All of them end on the same shell, and in Fig.~\ref{fig:ridge}(b) and (c) the
  contours close around it.
\end{enumerate}
Among tidal shapes, the maximum of the entropy is therefore the shell in equilibrium of Assumption \As{6}. The maximum is
local, and we have not shown the converse, that every stationary point of the entropy
is a shell in equilibrium, and Appendix~\ref{app:firstlaw} sets out what it would need.

\subsection{The radial direction}
\label{sec:limits}

No tide at fixed $M$ changes the radius of the static shell, so the maximum among tidal shapes says nothing about the
radial direction. If we change the radius directly at fixed $M$, the entropy of the radiation is stationary exactly at
$R=9M/4$, but it is a minimum there (Appendix~\ref{app:firstlaw}). Without an exchange of energy between the brane and
the matter the radiation evolves adiabatically, and the shell is then stable only where its entropy is a maximum at fixed
energy. The radial minimum is therefore the thermodynamic form of the known result that the black shell is radially
unstable unless the brane and the matter exchange energy~\cite{Danielsson:2017riq,Danielsson:2021ykm}. What stabilizes the
radius lies outside our classical description and has to come from a microscopic construction of the shell, to which we
return in Sec.~\ref{sec:discussion}.

\subsection{What could fix the temperature and the entropy}
\label{sec:species}

For a black hole, classical gravity already fixes that the entropy grows as the area, and quantum physics is needed only
for the factor $1/4$. For the black shell classical physics fixes less. The constant $a$ drops out of the first law and
the Smarr relation (Sec.~\ref{sec:firstlaw}), so the classical construction leaves the scale of the temperature free. At a
fixed number of species the entropy of the static shell grows as $M^{4/3}$ rather than as the area.

The shell is also small and cold. If its matter is at the local Unruh temperature, as earlier work
assumed (Sec.~\ref{sec:buchdahl}), then $\mathcal T R=2/(3\pi)\approx0.2$. The thermal wavelength of the matter is then
several times the radius of the shell and its spectrum is discrete, whereas the law $\varepsilon=a\mathcal T^3$ assumes a
continuum of modes. The junction still fixes the energy of the matter, but its temperature and entropy need a quantum
description. The discrete spectrum tells us that such a description is needed, but it does not by itself fix the
temperature. We argue that what fixes it is whether the number of species is conserved. If it is not, the free energy of
the matter must vanish. Free fields cannot achieve this, but a gauge theory with a deconfinement transition can. We
propose one such theory, Chern--Simons matter, for which the static shell has an entropy of a quarter of its area and the
coefficient $4/3$ of the Smarr relation becomes Kerr's $2$.

If the matter follows the Unruh temperature along the static shells, the number of species cannot stay fixed.
Reference~\cite{Danielsson:2017riq} placed the matter of the static shell at its local Unruh temperature,
$\Tinf=\mathcal T_U/3=8/(81\pi M)$. Along the static shells of different mass the energy density of the matter falls as
$1/M$, and $\Tinf=(1/3)(\varepsilon/a)^{1/3}$ falls as $1/M$ only if $a\propto N_{\rm s}\propto M^2$. A changing number of
species adds a term to the first law. The first law of Sec.~\ref{sec:firstlaw} accounts for changes of the geometry, and
at a given geometry the entropy grows as $a^{1/3}$, so that
\begin{equation}
  \delta M=\Tinf\,\delta S+\OmL\,\delta J-\tfrac13\,\Tinf S\,\delta\ln a .
  \label{eq:firstlawN}
\end{equation}
For radiation the Smarr relation~\eqref{eq:smarr} gives the free energy $F\equiv E-\Tinf S-\OmL J=-\Tinf S/3$, so the last
term is $(F/N_{\rm s})\,\delta N_{\rm s}$, the free energy per species times the change in their number. Along the static
shells it equals $-\delta M/2$, and it vanishes only if $F=0$.

For matter of string-theoretic origin we do not expect the number of species to be conserved. In the model of
Ref.~\cite{Danielsson:2017riq}, for instance, the species are open strings between branes, which appear and disappear as
branes are added or removed. A number that is not conserved settles where changing it costs no free energy, as the number
of photons in a cavity does. If the species behave alike, the free energy of the matter is extensive in their number,
$F=N_{\rm s}f_{\rm s}$, and then $\partial F/\partial N_{\rm s}=f_{\rm s}=0$, so that $F=0$ and
\begin{equation}
  \Tinf S=E-\OmL J=\tfrac12\big(M-2\OmL J\big) .
  \label{eq:Fzero}
\end{equation}
Free fields cannot meet this condition. For a free field $F=-\Tinf\ln Z$ with $Z>1$, so each species lowers the free
energy, and their number would grow without limit. In the continuum the Smarr relation gives $F=-(E-\OmL J)/2$, and on a
small sphere the discrete spectrum changes the size of $F$ but not its sign. The matter must therefore have fewer states
than free fields of the same energy. In the continuum picture it has as few as if one third of $E-\OmL J$ carried no
entropy, and the number of species is then stable at $F=0$ (Appendix~\ref{app:firstlaw}).

What is needed is a constraint that acts on the space as a whole and removes states without removing the energy that the
remaining states carry. A gauge theory provides one, because on a compact space Gauss's law admits only gauge-invariant
states. Gauge theories arise naturally for matter of string-theoretic origin, where the strings between $N$ branes are the
adjoint fields of a gauge theory with $N$ colours, so that the number of species is of order $N^2$. On a sphere such a
theory is confined below a transition temperature $\mathcal T_c$ of order $1/R$, set by its discrete spectrum. Below
$\mathcal T_c$ only gauge-invariant states survive, and the free energy is of order $N^0$ rather than $N^2$. At $\mathcal
T_c$ the two phases have the same free energy, and the energy jumps by an amount of order $N^2/R$. A shell whose energy lies
within this jump stays at $\mathcal T_c$ with $F=0$ at order $N^2$, so that $S=E/\mathcal T_c$~\cite{Aharony:2003sx}. A gas
of strings behaves in the same way, with $S=E/\mathcal T_{\rm Hag}$ at the Hagedorn
temperature~\cite{Hagedorn:1965st,Atick:1988si}. The theory sets only the number $\mathcal T_cR$, which fixes the scale of
the temperature and hence the coefficient of the area law, $S=(\mathcal T_U/\mathcal T_c)\,A_{\rm shell}/4$ for the static
shell, with $A_{\rm shell}=81\pi M^2/4$ its area.

We therefore propose that the matter on the shell is a gauge theory of this kind. One candidate that meets the
requirements is Chern--Simons gauge theory coupled to adjoint matter in $2+1$ dimensions, the dimension of the shell. It is
conformal, and therefore traceless as the junction requires, for every 't~Hooft coupling $\lambda=N/k_{\rm CS}$, with
$k_{\rm CS}$ the level. Its Gauss law gives it a deconfinement transition on a sphere, at $\mathcal T_cR\approx0.2$ at weak
coupling for about ten adjoint scalars or fifty adjoint Majorana fermions~\cite{Aharony:2003sx}
(Appendix~\ref{app:hagedorn}). Choosing the content and $\lambda$ so that $\mathcal T_cR=2/(3\pi)$ gives
$S=A_{\rm shell}/4$ at the local Unruh temperature, the value of Ref.~\cite{Danielsson:2017riq}, up to corrections of order
$1/N^2$, and the same choice applies at every mass. With a transition at fixed $\mathcal T_cR$ the growth of the number of
species also follows from the theory rather than from the Unruh effect, since then $N_{\rm s}\propto S\propto ER\propto
M^2$.

The consequences for the thermodynamics of the shell follow from the condition $F=0$ alone. Equation~\eqref{eq:Fzero} is
the Smarr relation in Kerr's form, $M=2\Tinf S+2\OmL J$, with the coefficient $2$ in place of $4/3$. In the scaling
argument of Sec.~\ref{sec:firstlaw} the entropy now scales as the area, $k=2$, because $F=0$ lets the number of species
grow as $M^2$. The coefficient $4/3$ held only while all of the energy was that of free radiation. A change of
$N_{\rm s}$ now costs no free energy, so the last term of the first law~\eqref{eq:firstlawN} vanishes, and the first law
$\delta M=\Tinf\delta S+\OmL\delta J$ holds also between shells with different $N_{\rm s}$. Starting from the static value
$S=A_{\rm shell}/4$, the first law fixes $S(M,J)$ and $\Tinf(M,J)$ at every spin. A reversible spin-down keeps $S$ fixed, and by the first law it lowers the mass by the
rotational energy, $dM=\OmL\,dJ$. It ends on a static shell of mass
\begin{equation}
  M_{\rm irr}(S)=M-\int_0^J\OmL(S,J')\,dJ' ,
  \label{eq:Mirr}
\end{equation}
the irreducible mass, where the integral runs along the rotating shells of the same entropy. This static shell has an
entropy of a quarter of its area. The entropy of the rotating shell is therefore
\begin{equation}
  S=\frac{A_{\rm irr}}{4}=\frac{81\pi}{16}M_{\rm irr}^2 ,
  \label{eq:Sirr}
\end{equation}
where $A_{\rm irr}=4\pi R_{\rm irr}^2$ and $R_{\rm irr}=9M_{\rm irr}/4$ are the area and radius of that static shell. This is the
analogue of Kerr's irreducible mass and area~\cite{Christodoulou:1970wf,Christodoulou:1972kt,Smarr:1972kt}, but we know no geometric meaning of $A_{\rm irr}$ on the rotating shell itself.

The proposal can be tested on the rotating shell, where the local temperature varies. If it holds, the matter on every
rotating shell sits at its transition temperature, which must then equal the temperature $\Tinf(M,J)$ that the first law
gives with $S=A_{\rm irr}/4$. The two are computed independently, one from the spectrum of the gauge theory on the
rotating shell and one from the geometry of the family. A large-$N$ transition depends only on the integrated condition
$F=0$ [Eq.~\eqref{eq:Fzero}]: its thermal wavelength is as large as the shell, so confinement is decided by a single
holonomy, the Polyakov loop of the gauge field around the Euclidean time circle, and the partition function
$\mathrm{Tr}\,e^{-(H-\OmL J)/\Tinf}$ builds in Tolman's law and rigid rotation. We computed the transition temperature of
free adjoint matter on the rotating shell, with the field content chosen so that $\mathcal T_cR=2/(3\pi)$ on the static
shell, and assumed that the coupling shifts $\mathcal T_c$ by the same factor at every spin (Appendix~\ref{app:hagedorn}).
The transition temperature follows the temperature of the first law closely at moderate spin and departs from it by a
few per cent at high spin (Table~\ref{tab:hagedorn}).
The difference can be removed by a coupling $\lambda$ that changes slowly with the spin, which is allowed because $N$ and
$k_{\rm CS}$ need not be the same on shells of different spin. We do not know what would set this change, and we leave it to future work.

\section{The spacetime}
\label{sec:spacetime}

Having constructed the shell and found that its thermodynamics can take the form of a Kerr black hole's, we now turn to
the spacetime it produces and ask how closely it resembles Kerr. Far from the shell its spacetime is close to that of Kerr, and the faster the shell spins, the closer it is. The two
differ mainly close to the shell, where the field is strongest and the lapse is smallest. Around a black hole the lapse falls to zero at the horizon, whereas
around a black shell it stops at a finite value on a material surface,
lower on the equator than at the poles, and reaches zero only in the limit $\chi\to1$ (Fig.~\ref{fig:multipoles}b). We
follow this contrast from the far field inward. At a distance the difference appears in the multipole moments, while closer in the finite lapse determines where the surface lies relative to the Kerr horizon, whether the shell has an
ergoregion and whether its spacetime is free of closed timelike curves. At the end of the family, where the lapse on the
equator of the shell does go to zero, the exterior of the black shell approaches that of extremal Kerr. We always compare with the Kerr metric of the same mass and
angular momentum, and Table~\ref{tab:family} lists the family at selected spins.

\begin{table*}[t]
  \caption{The black shell at selected spins (nonperturbative; at $\chi=0$ the series coefficients). $N$: lapse on the shell; $\OmL$: angular velocity of the matter; $\Tinf S/M$: thermal term of the Smarr relation~\eqref{eq:smarr}, at fixed number of species; $C_{\rm eq}$, $C_{\rm p}$: equatorial and polar circumference; $A$: area. Grids: $(96,72,57)_{18}$ up to $\chi=0.95$, $(80,112,71)_{34}$ above (Appendix~\ref{app:convergence}).}
  \label{tab:family}
  \begin{ruledtabular}
    \begin{tabular}{lcccccccccc}
      $\chi$ & $M_2/M_2^\Kerr$ & $J_3/J_3^\Kerr$ & $M_4/M_4^\Kerr$ & $N_{\rm eq}$ & $N_{\rm pole}$ & $\OmL M$ & $\Tinf S/M$
      & $C_{\rm eq}/2\pi M$ & $C_{\rm p}/2\pi M$ & $A/4\pi M^2$ \\
      \hline
      0       & 1.16600 & 1.2880  & 1.482   & 1/3    & 1/3    & 0      & 0.750 & 2.2500 & 2.2500 & 5.0625 \\
      0.3     & 1.13944 & 1.2427  & 1.400   & 0.3179 & 0.3317 & 0.0673 & 0.720 & 2.2456 & 2.1986 & 4.9017 \\
      0.5     & 1.10094 & 1.1767  & 1.286   & 0.2893 & 0.3262 & 0.1173 & 0.662 & 2.2357 & 2.1058 & 4.6083 \\
      0.7     & 1.05721 & 1.1014  & 1.161   & 0.2409 & 0.3101 & 0.1797 & 0.561 & 2.2176 & 1.9551 & 4.1327 \\
      0.8     & 1.03577 & 1.0641  & 1.101   & 0.2046 & 0.2922 & 0.2219 & 0.484 & 2.2051 & 1.8463 & 3.7945 \\
      0.9     & 1.01576 & 1.0288  & 1.045   & 0.1517 & 0.2554 & 0.2832 & 0.368 & 2.1921 & 1.6925 & 3.3297 \\
      0.95    & 1.00681 & 1.0127  & 1.020   & 0.1109 & 0.2155 & 0.3332 & 0.275 & 2.1888 & 1.5764 & 2.9922 \\
      0.99    & 1.00083 & 1.0016  & 1.0025  & 0.0509 & 0.1280 & 0.4155 & 0.133 & 2.2023 & 1.4082 & 2.5283 \\
      0.999   & 1.00004 & 1.00008 & 1.00012 & 0.0173 & 0.0523 & 0.4693 & 0.047 & 2.2268 & 1.3140 & 2.2833 \\
    \end{tabular}
  \end{ruledtabular}
\end{table*}

\subsection{Multipole moments}
\label{sec:multipoles}

\begin{figure}[t]
  \includegraphics[width=\columnwidth]{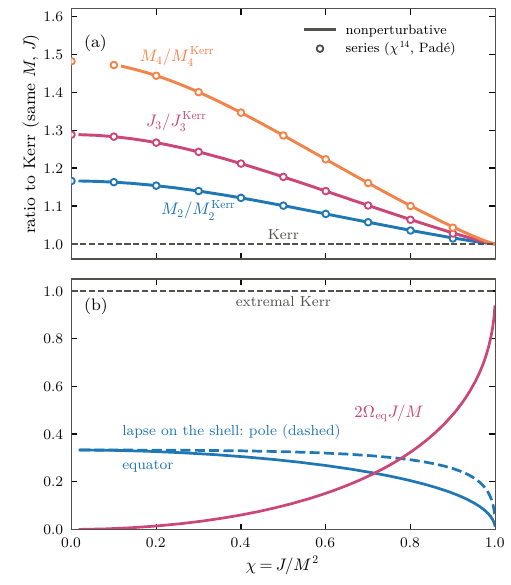}
  \caption{(a) Multipole moments as ratios to Kerr's at the same $M$ and $J$: nonperturbative (solid) and Pad\'e-summed series (circles). Below $\chi=0.1$ the nonperturbative $M_4$ is not
  resolved and only the series is shown. (b) Lapse on the shell at the equator (solid) and the pole (dashed), and $2\Omega_{\rm eq}J/M$, with $\Omega_{\rm eq}$ the ZAMO angular velocity on the equator of the shell.}
  \label{fig:multipoles}
\end{figure}

The multipole moments are the part of the spacetime that a gravitational-wave measurement reads most directly. They need
only the vacuum exterior and no model of emission or accretion. For Kerr they are fixed by $M$ and $J$
(Sec.~\ref{sec:exterior}), whereas for the shell they are set by the junction and by the state of the matter.

Every multipole moment we computed has the sign of Kerr's and a larger magnitude (Fig.~\ref{fig:multipoles}a,
Table~\ref{tab:family}), so the field of the shell is oblate, like that of Kerr, and somewhat more so. The excess is largest for the slowly rotating shell, it grows with
the order of the moment, and it falls toward zero as the spin grows. The series gives
\begin{align}
  \frac{M_2}{M_2^\Kerr}= & \ 1.1660-0.3210\chi^2+0.3119\chi^4-0.3700\chi^6\nonumber \\
  & +0.4998\chi^8-0.7154\chi^{10}+1.0738\chi^{12}+\dots,
  \label{eq:series}
\end{align}
whose leading coefficient is the value that Tolman's law gives at second order, Eq.~\eqref{eq:tauT}. The coefficients
alternate in sign and grow, so we sum the series by Pad\'e approximants. Near $\chi=1$ we use the nonperturbative
solution, and there all ratios approach $1$ (Table~\ref{tab:family}).

That the quadrupole exceeds Kerr's rather than falling short of it is a consequence of equilibrium. By the relation
between quadrupole and tide, Eq.~\eqref{eq:M2tau}, the quadrupole of a slowly rotating shell grows linearly with the
tide of the AdS interior. Without a tide it is $0.77$ of
Kerr's value, and the tide that Tolman's law requires, Eq.~\eqref{eq:tauT}, lifts it to $1.166$. A gravitational-wave measurement can test this prediction, because during an inspiral the quadrupole that
rotation induces in each body enters the phase of the signal through the ratio
$M_2/M_2^\Kerr$~\cite{Poisson:1997ha,Krishnendu:2017shb}. This ratio is $1$ for a black hole, and Fig.~\ref{fig:multipoles}(a) shows it for the black shell. A companion paper~\cite{gwcompanion} discusses what this prediction
implies for gravitational-wave observations.

\subsection{Size and shape of the shell}
\label{sec:shape}

\begin{figure}[t]
  \includegraphics[width=\columnwidth]{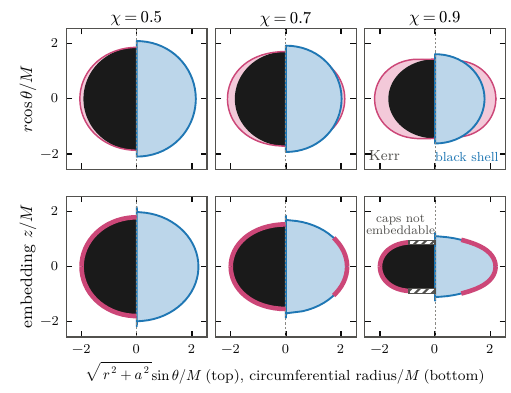}
  \caption{The black shell (right halves, blue) and the Kerr horizon (left halves, black) at $\chi=0.5$, $0.7$ and $0.9$; ergoregions in pink. Top: meridional sections in Boyer--Lindquist coordinates, obtained from the Weyl coordinates by the map of Kerr, of
    which Eq.~\eqref{eq:rbl} is the equatorial part. Bottom: isometric embeddings; Kerr's polar caps cannot be embedded above $\chi=\sqrt3/2$~\cite{Smarr:1973zz}, and at $\chi=0.9$ the hatched strips stand in for them.}
  \label{fig:shape}
\end{figure}

To describe the size and shape of the shell we use quantities measured on the shell itself, because its shape in
coordinates depends on the choice of coordinates. These quantities are its circumferences, its area and its intrinsic
shape. By the intrinsic shape we mean the surface in flat space that has the same geometry as the shell
(Fig.~\ref{fig:shape}, bottom row).

Spin flattens the shell, mainly by pulling in its poles. The polar circumference shrinks steadily, to three quarters of
its static value at $\chi=0.9$. The equatorial circumference shrinks much less, by at most $3\%$ of its static value
$2\pi\times9M/4$ near $\chi=0.95$, and then grows again toward the extremal limit
(Table~\ref{tab:family}).\footnote{This near-extremal growth is a genuine feature of the family, and the solutions there have converged
(Appendix~\ref{app:convergence}). In the Boyer--Lindquist chart the shell
approaches the place of the extremal Kerr horizon, $r_{\rm BL}\to r_+$, yet its equatorial circumference stays larger
than Kerr's $4\pi M$. Just like a rotating star or disk that approaches extremal
Kerr~\cite{Bardeen:1971,Meinel:2005fv,Meinel:2008kpy}, the shell can sit at the horizon of extremal Kerr in the exterior
chart and still have a size and shape of its own (Sec.~\ref{sec:extremal}).} The shell is therefore intrinsically oblate,
as a Kerr horizon and a rotating star are. Its area also falls with spin, as the area of a Kerr horizon does, but
its area and its equatorial circumference stay larger than those of the Kerr horizon at every spin. The bottom row of
Fig.~\ref{fig:shape} shows these intrinsic shapes. At all three spins shown the shell can be embedded in flat space,
whereas the polar caps of the Kerr horizon cannot be embedded above $\chi=\sqrt3/2$~\cite{Smarr:1973zz}.

A larger area does not yet tell us where the shell lies relative to the horizon. Since the shell and the Kerr horizon belong to different spacetimes, we need a chart common to both to compare their positions. Every stationary axisymmetric
vacuum has geometrically defined Weyl coordinates $(\rho,z)$~[Eq.~\eqref{eq:metric}], and the Boyer--Lindquist
coordinates of Kerr are a known function of them, which we use to define an equatorial radius in both spacetimes,
\begin{equation}
  r_{\rm BL}(\rho)\equiv M+\sqrt{M^2(1-\chi^2)+\rho^2}\quad\text{at }z=0,
  \label{eq:rbl}
\end{equation}
which for Kerr is the Boyer--Lindquist radius. A horizon has $\rho=0$ and hence $r_{\rm BL}=r_+$, whereas the shell has
$\rho>0$, because its lapse does not vanish, and hence $r_{\rm BL}>r_+$. In this sense the shell lies outside the place
where the horizon of Kerr would be, and the excess shrinks toward zero as $\chi\to1$, as Fig.~\ref{fig:lightrings} in Sec.~\ref{sec:images} shows. The
top row of Fig.~\ref{fig:shape} shows the shell and the horizon in this chart, and we quote all equatorial radii of
surfaces, light rings and orbits as $r_{\rm BL}$.

\subsection{Ergoregion and the frames on the shell}
\label{sec:ergo}

A Kerr black hole has an ergoregion at every spin, whereas the black shell has none until $\chi=0.585$. The reason for the later onset can
be read off the boundary metric~\eqref{eq:hads}. On the shell
\begin{equation}
  g_{tt}=R^2\Big[(\Omega+W)^2\sin^2\!\Theta-\tA^2e^{2T}\Big].
  \label{eq:gtt}
\end{equation}
The first term is the dragging of frames, which tilts $\partial_t$ toward the azimuth. The second is the redshift, which
keeps $\partial_t$ timelike. On a horizon the lapse vanishes and only the dragging remains, so a black hole always has an ergoregion,
whereas on the shell the lapse is finite and the dragging must first overcome it. This happens first on the equator,
which is farthest from the axis and where the lapse is smallest, and from there the ergoregion spreads toward the poles
as the spin grows, covering most of the shell at high spin (Fig.~\ref{fig:shape}).

Horizonless objects with an ergoregion can be unstable, because waves trapped between the ergoregion and a reflecting
surface are amplified~\cite{Friedman:1978ygc}. The instability requires the surface to reflect most of the incident
radiation, and a mild to moderate absorption at the surface quenches it~\cite{Maggio:2017ivp,Maggio:2018ivz}. The matter
on the black shell is a gas of high entropy that absorbs whatever reaches it, which is why the shell is as dark as a
black hole~\cite{Danielsson:2017riq,Danielsson:2017pvl,Danielsson:2023onl}. To absorb incident waves this
efficiently, the matter is expected to have a large shear viscosity when the shell is perturbed~\cite{Giri:2024cks}. With this
absorption, which is close to complete, we do not expect an ergoregion instability.

The lapse and the frame dragging on the shell, Eq.~\eqref{eq:NRT}, show a second difference from a horizon. The ZAMOs on a Kerr horizon all go around at the same
rate, whereas on the shell their rate is $\Omega+W(\Theta)$, which the current-type tide makes vary with latitude. At
$\chi=0.9$ the frames at the poles are dragged at $0.88$ of the rate at the equator, so the frames on the shell shear, whereas the matter rotates rigidly (Sec.~\ref{sec:matter}).

\subsection{No closed timelike curves}
\label{sec:causal}

A rotating spacetime without a horizon might contain closed timelike curves, as the Kerr metric does inside its inner
horizon~\cite{Hawking:1973uf}, but the black shell contains none. What matters here is not $g_{tt}$ of
Eq.~\eqref{eq:gtt}, the norm of the Killing vector $\partial_t$, but the inverse component $g^{tt}=-1/N^2$, the norm of
the gradient of $t$. Outside the shell it is negative everywhere, because the lapse is positive down to the shell. In the
Lewis--Papapetrou form~\eqref{eq:metric} the other components are positive as well, $g_{\phi\phi}=\rho^2e^{-2\nu}$ and
$g_{\rho\rho}=g_{zz}=e^{2\mu}$, since $\rho>0$ outside the shell and the metric functions stay finite down to it. The
gradient of $t$ is therefore timelike, and $t$ increases along every future-directed causal curve. No such curve can
return to its starting point, and in particular the orbits of the axial Killing vector (the circles around the axis) are spacelike. Inside the shell the lapse of the AdS interiors we constructed, from $\chi=0.3$ to $0.999$, is positive as well
(Sec.~\ref{sec:bubble}), and $t$ is continuous across the shell. The ergoregion, where $g_{tt}>0$, does not
change this conclusion, because it restricts which observers can remain static, not the causal order of events. On every solution we
computed the exterior is regular down to the shell and the rest frame of the matter is timelike
(Appendix~\ref{app:sol-np}).

\subsection{The extremal limit}
\label{sec:extremal}

A star can in principle spin with $\chi>1$, but a black hole cannot, and the black shell behaves like the black hole in this
respect. As the shell spins faster, the lapse on it falls monotonically, and the spin approaches $1$ from below as the lapse
on the equator goes to zero (Fig.~\ref{fig:multipoles}b). We computed shells up to $N_{\rm eq}=0.017$, where
$\chi=0.999$ (Appendix~\ref{app:convergence}). The matter does not limit the spin, because it obeys the energy
conditions at every spin (Sec.~\ref{sec:matter}).

As $\chi\to1$ the exterior of the shell approaches that of extremal Kerr, although none of the assumptions of the
construction refers to Kerr. Every multipole ratio we computed approaches $1$ (Table~\ref{tab:family}),
and so does $2\Omega_{\rm eq}J/M$, which for a Kerr black hole equals $1$ only at extremality. The thermal term of the
Smarr relation~\eqref{eq:smarr} goes to zero, as it does for Kerr. This is what the theorem of Ref.~\cite{Meinel:2005fv}
leads one to expect for a rotating body that approaches a black hole continuously.

The shell itself does not become a horizon. Its equator becomes infinitely redshifted, and in the Boyer--Lindquist
chart of the exterior the shell approaches the place of the extremal horizon (Sec.~\ref{sec:shape}). Together with the
multipole moments and $2\Omega_{\rm eq}J/M$, every quantity of the exterior that we computed therefore approaches extremal
Kerr, but the intrinsic geometry of the shell does not. Its equatorial circumferential radius is
$2.23M$ at $\chi=0.999$ and still grows (Table~\ref{tab:family}), whereas on the extremal Kerr horizon it is $2M$, and it stays $2M$ throughout the
near-horizon geometry of extremal Kerr, the throat obtained by zooming in on the horizon~\cite{Bardeen:1999px}. The
region next to the shell is therefore not that throat. A rigidly rotating disk of dust~\cite{Neugebauer:1995pm} behaves in the same way. In its extremal limit its exterior also becomes extremal
Kerr, while the disk itself has a geometry of its own, a separate ``inner world''~\cite{Bardeen:1971,Meinel:2008kpy}.
Like the disk, the shell has an inner world of its own.

\section{Light rings and images}
\label{sec:images}

We saw in Sec.~\ref{sec:spacetime} that the surface of the shell lies outside the place where the Kerr horizon would
be, and closer to it the faster the shell spins. If the surface shows itself anywhere, we expect it to be in light that passes close to it. A distant observer sees
such light in the image that the object forms on the sky when it is lit by surrounding gas, as in the images of the Event
Horizon Telescope. Photons that orbit the object many times before they escape form a bright photon ring in this image,
and the edge of the image tells the observer whether what bounds it is an orbit of light or the surface. We therefore test whether the surface ever
appears at the edge of the image, and whether the image differs measurably from that of a Kerr black hole. We will find
that the edge is always an orbit of light, and that a measurable difference remains only in the shape of the photon
ring of a source seen far from its axis. In this section and the next we compare the shell first with Kerr of the same
$M$ and $J$ and then with its Kerr twin (Sec.~\ref{sec:intro}), since only a difference that survives a fit can be
observed.

We compute orbits in the numerical exterior and images by tracing light rays through it with a ray tracer we wrote
(Appendix~\ref{app:sol-obs} and Ref.~\cite{Danielsson:2026code}).

\subsection{Light rings and the ISCO}
\label{sec:lightrings}

\begin{figure}[t]
  \includegraphics[width=\columnwidth]{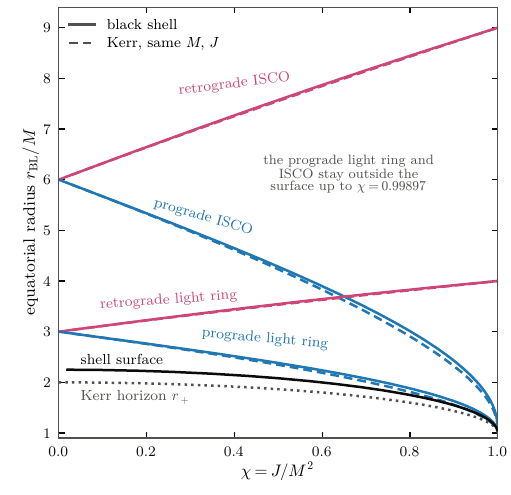}
  \caption{Equatorial light rings and ISCOs, prograde (blue) and retrograde (red), and the surface, in $r_{\rm BL}$ [Eq.~\eqref{eq:rbl}]: black shell (solid), Kerr (dashed) and its horizon (dotted).}
  \label{fig:lightrings}
\end{figure}

Two orbits determine most of what we observe from a black hole, the light ring and the ISCO, where a thin disk ends.
For the black shell in equilibrium both lie outside the surface at every spin and follow Kerr's closely
(Fig.~\ref{fig:lightrings}). The prograde light ring lies slightly outside Kerr's and outside the
surface at every spin. The distance between the light ring and the surface shrinks as the spin grows and, extrapolated
from our solutions up to $\chi=0.999$, goes to zero only at $\chi=1$. The prograde ISCO also lies slightly outside Kerr's, and it is an ordinary ISCO: at every spin
the energy of circular orbits has a single minimum, so there is no second band of stable orbits near the surface, and
the inner edge of a thin disk is the ISCO throughout. Because the ISCO lies slightly farther out, a thin disk radiates
slightly less efficiently than around Kerr ($15.0\%$ against $15.6\%$ of the rest mass at $\chi=0.9$). The retrograde
orbits differ from Kerr's even less.

The outward shift of the prograde orbits comes from the larger quadrupole, and the same excess quadrupole sets the sign
of every electromagnetic effect in this section. At order $\chi^2$ this holds for any compact object, because the
exterior then differs from Kerr's only through the excess quadrupole $\delta M_2=M_2-M_2^\Kerr$; the higher moments
$J_3$ and $M_4$ enter only at orders $\chi^3$ and $\chi^4$~\cite{Hartle:1968si}. A quadrupole larger
than Kerr's, that is a more oblate field, moves the light ring and the ISCO outward, and for the black shell this
accounts for the offset from Kerr at low spin (the shift is about $1.1\,|\delta M_2|/M^2$ in circumferential radius,
which for the shell is $0.18\,\chi^2M$; Appendix~\ref{app:ht}). For a Kerr black hole of given mass the prograde orbits lie farther out at lower spin, so a Kerr analysis of a black shell
returns a spin that is slightly too low.

\subsection{The edge of the image and the inner shadow}
\label{sec:imageresults}

\begin{figure}[t]
  \includegraphics[width=\columnwidth]{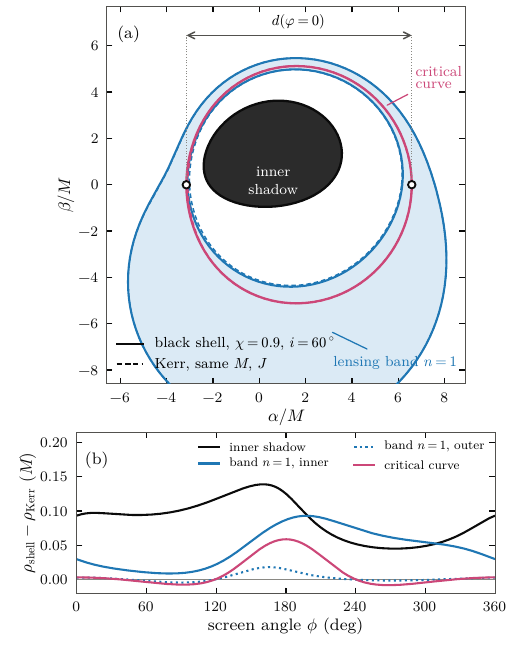}
  \caption{(a) Image of the black shell (solid) and of Kerr (dashed) at $\chi=0.9$, $i=60^\circ$: inner shadow, first lensing band and critical curve. Circles: the points that set the projected diameter $d(\varphi)$ (Sec.~\ref{sec:vlbi}) for a horizontal baseline. (b) Shell minus Kerr screen radii.}
  \label{fig:image}
\end{figure}

Because the light ring lies outside the surface, it also decides what bounds the photon ring in the image. For a black
hole the photon rings pile up against a critical curve, the outline on the sky of rays that approach the unstable photon
orbits. For a star the image ends instead at the apparent edge of its surface, where rays graze the surface and leave
again. A ray can leave the shell tangentially only where the total stress on the shell
violates the null energy condition (Sec.~\ref{sec:matter}). For a null vector $\ell$ tangent to the shell, the junction
conditions give
\begin{equation}
  S_{ab}\ell^a\ell^b=-\frac{1}{8\pi}K^{\rm out}_{ab}\ell^a\ell^b ,
  \label{eq:nec-ray}
\end{equation}
and this contraction is negative exactly where a ray launched along $\ell$ initially moves away from the shell. The
total stress violates the null energy condition above $\chi=0.924$ (Sec.~\ref{sec:matter}), so above that spin rays
can lift off the shell. They cannot climb over the photon orbits, which lie outside the surface, and each circles the
shell about once and falls back. We launched rays tangent to the shell in all directions at every latitude, at spins from
$0.93$ to $0.999$, and followed them forward and backward in time. A ray at the edge of the image would have to reach
infinity in both directions, and none does. For every observer the edge of the image is therefore a critical curve, as
for a black hole. An example of a shell whose surface does appear at the edge of the image is the shell with a pure-AdS interior, without
tides, as in our earlier construction of the rotating shell~\cite{Danielsson:2023onl}. Its matter is not in equilibrium,
and at high spin its light ring and ISCO meet the surface, so that the edge of the surface bounds the image
(Appendix~\ref{app:pure}).
\label{sec:limb}

Inside the edge, the image of the black shell and that of Kerr are compared in Fig.~\ref{fig:image}, at $\chi=0.9$ and
an inclination of $60^\circ$, for emission from the equatorial plane. The surface of the shell appears there in only one
place, the inner shadow, which is the image of the surface, or of the
horizon, seen directly through the emitting plane. The inner shadow of the shell is larger than Kerr's, because the
surface lies outside the horizon, but it belongs to the direct image, and so its size depends on the emission. Farther
out the image is made of lensing bands, the regions of the screen whose rays cross the equatorial plane a given number
of times~\cite{Gralla:2020yvo}, and the $n$-th photon ring is the light of the emitting gas seen through the $n$-th band.
The bands, and with them the photon rings, converge on the critical curve. The critical curve of the shell
is very close to Kerr's (within about $0.01M$ over most of its length and up to $0.06M$ on one side;
Fig.~\ref{fig:image}b). In the next subsection we estimate whether a difference this small can be measured.

\subsection{What long-baseline interferometry would see}
\label{sec:vlbi}

\begin{figure}[t]
  \includegraphics[width=\columnwidth]{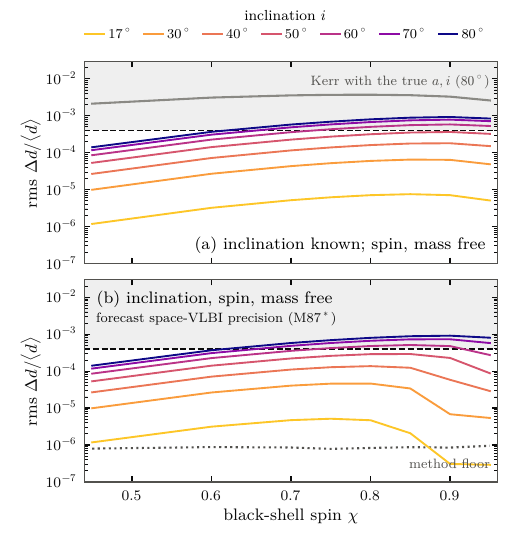}
  \caption{Rms misfit of the best Kerr critical curve to the projected diameter of the black shell's, against the shell's spin, one line per inclination (darker: closer to edge-on). (a) Inclination known; gray: spin also held at the shell's, at $i=80^\circ$. (b) Inclination free. Dashed: forecast space-VLBI precision~\cite{Gralla:2020srx}; shaded above it, misfits such observations would resolve. Dotted: accuracy of the method.}
  \label{fig:vlbi}
\end{figure}

\begin{figure*}[t]
  \includegraphics[width=\textwidth]{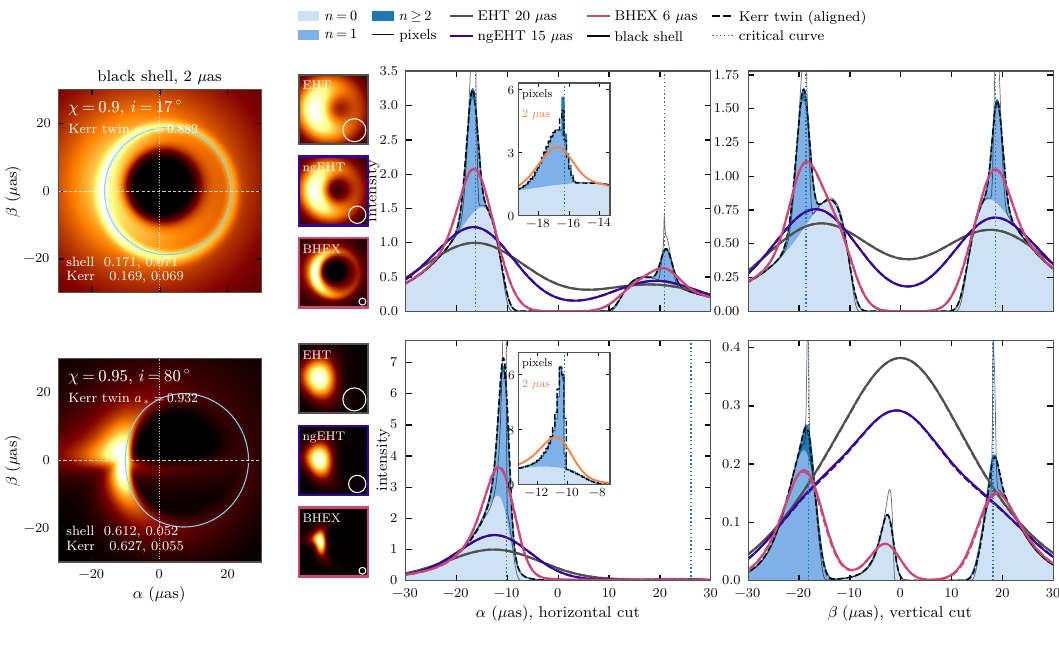}
  \caption{Black shell and Kerr twin imaged in an optically thin equatorial accretion flow (M87$^*$ scale, $1M=3.8\,\mu$as): $\chi=0.9$,
    $i=17^\circ$, $a_*=0.889$ (top); $\chi=0.95$, $i=80^\circ$, $a_*=0.932$ (bottom). The twin's spin is the ring fit with known
    inclination (Fig.~\ref{fig:vlbi}a); its size, position and flux are fitted at the EHT beam. Left to right: the shell at
    $2\,\mu$as with critical curve and subring ratios $F_1/F_0$, $F_{\ge2}/F_1$; the EHT, ngEHT and BHEX beams; horizontal and
    vertical cuts (shell by subring, stacked; Kerr dashed; both after each beam). Insets: pixel resolution.}
  \label{fig:ehttwins}
\end{figure*}

On its longest baselines an interferometer measures the projected diameter $d(\varphi)$ of the photon ring as a function
of the baseline direction $\varphi$~\cite{Gralla:2020yvo}. Because the photon rings converge to the critical curve,
this diameter probes the spacetime nearly independently of the emission~\cite{Johnson:2019ljv,Gralla:2020srx}. A
space-VLBI experiment on M87$^*$ has been forecast to test the Kerr prediction for $d(\varphi)$ to
$4\times10^{-4}$~\cite{Gralla:2020srx}, and we compare our results with this precision. This forecast assumes baselines
long enough to resolve the $n=2$ ring, formed by light that crosses the equatorial plane twice more than the direct
image. The Black Hole Explorer, a proposed mission, targets the $n=1$ ring and forecasts the mass and spin of M87$^*$ to
about $10\%$~\cite{Johnson:2024ttr,Lupsasca:2024xhq}, so the precision we compare with lies beyond the first planned
mission. We computed the critical curve of
the black shell on a grid of spins from $0.45$ to $0.95$ and inclinations from $17^\circ$ to $80^\circ$, and fitted each
curve with Kerr curves (Fig.~\ref{fig:vlbi}).

Compared with Kerr of the shell's own $M$, $J$ and inclination, the diameter differs by a few parts in a thousand. An
observer, however, infers the mass and spin by fitting the ring with Kerr (Sec.~\ref{sec:intro}), so what matters is
whether the Kerr twin, the best-fitting Kerr ring, reproduces the shell's. For a source seen near its axis the twin reproduces it well: at $17^\circ$, about the inclination of M87$^*$, and with
the inclination known, as it would be from a jet, the misfit is at least fifty times below the forecast precision. The fit returns a spin below the shell's, because the prograde orbits of the shell lie farther out than Kerr's
(Sec.~\ref{sec:lightrings}). It also returns a mass lower by $0.2$--$0.9\%$, because the larger quadrupole makes the
ring seen near the axis smaller (Appendix~\ref{app:ht}).

For a source seen far from its axis, by contrast, no Kerr ring reproduces the shell's. The misfit grows with
inclination, and with the inclination known it exceeds the forecast precision at high spin and high inclination
($\chi\gtrsim0.7$ and $i\gtrsim55$--$60^\circ$; Fig.~\ref{fig:vlbi}a). Freeing the inclination lowers the misfit at $60^\circ$,
but at $70^\circ$ and $80^\circ$ the fit runs to the edge-on limit with almost no gain (Fig.~\ref{fig:vlbi}b). The
residual is converged (Appendix~\ref{app:convergence}) and comes from the exterior, since the surface does not reach the
edge of the image (Sec.~\ref{sec:limb}). At low spin Appendix~\ref{app:ht} shows that an excess quadrupole changes the
shape of the critical curve differently at different inclinations, and we attribute the residual to the quadrupole and
the higher moments of the shell. M87$^*$ is seen near its axis, and probably so is Sgr~A$^*$, whose favored models have
$i\le30^\circ$~\cite{EventHorizonTelescope:2022urf}.

To see whether the difference survives in an image, Fig.~\ref{fig:ehttwins} compares the shell with its Kerr twin (Sec.~\ref{sec:intro}), here the
Kerr black hole whose critical curve fits the shell's best with the inclination known (Fig.~\ref{fig:vlbi}a). For the comparison we computed images of an optically thin accretion flow in the equatorial plane by ray tracing, using
the emission profile of Ref.~\cite{Gralla:2020yvo} as a model of the source, for
one source seen near its axis and one seen nearly edge-on. Once the twin's size, position and flux are fitted, the
images show no difference beyond that in the critical curve. At the EHT beam they agree to within a few hundredths of a
percent of the peak ($0.03\%$ and $0.04\%$), and the cuts through them coincide at all three beams, which blur a
difference of $10^{-3}$ in the shape of the ring. At $80^\circ$ the subrings of the shell are slightly fainter than
Kerr's, but the difference shows only at the resolution of single pixels (the light in the $n=1$ subring relative to the
direct image is $F_1/F_0=0.612$ against $0.627$). The shell differs from Kerr in the shape of its photon ring, and of the observations considered here only a measurement of $d(\varphi)$ at high inclination is sensitive to it.

\subsection{A hot spot plunging from the ISCO}
\label{sec:plunge}

\begin{figure*}[t]
  \includegraphics{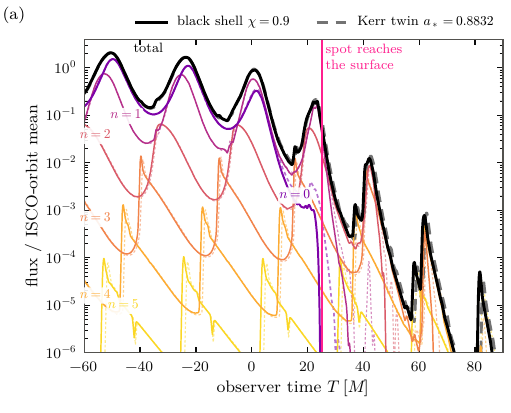}\hfill
  \includegraphics{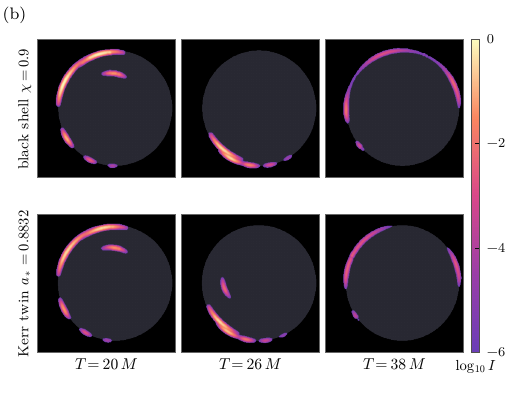}
  \caption{A hot spot plunging from the ISCO at $i=20^\circ$: black shell with $\chi=0.9$ (solid, top) and its Kerr twin, $a_*=0.8832$ (dashed, bottom). (a) Light curve (thick) and its direct ($n=0$) and lensed ($n\ge1$) parts (thin). Pink: the spot reaches the surface. (b) The screen at three moments.}
  \label{fig:plunge}
\end{figure*}

The photon ring is formed by light that passes outside the light ring and never comes close to the surface. Light from
gas that falls toward the shell does come close. Such gas is observed: flares from Sgr~A$^*$ are now followed in position
and polarization~\cite{GRAVITY:2018orbital,GRAVITY:2023flares} and modeled as hot spots near the
ISCO~\cite{Yfantis:2024}, and a first fit to an ALMA flare~\cite{Ruales:2026Bayes}, with a model of inspiraling
spots~\cite{Ruales:2026PRD}, favors spots that spiral inward over spots on fixed orbits. Gas plunging from the ISCO comes
closer to the surface than any other source we consider, and we expect it to look different from gas falling into a black
hole. A hot spot plunging into a Kerr black hole fades
gradually as its light is redshifted, just like the surface of a collapsing star~\cite{Ames:1968}. On a surface that absorbs
what reaches it, by contrast, the spot should vanish abruptly.

To test this expectation we followed a short stream of gas that leaves the ISCO and falls freely, seen at $20^\circ$
(Fig.~\ref{fig:plunge}). We compare it with the Kerr black hole of the same mass and the same orbital period at the ISCO,
$a_*=0.883$. This is the Kerr twin for this observation, since an observer who knows the mass infers the spin from the
orbital period. It differs from the twin of the photon ring, $a_*=0.889$, because each observation selects its own twin.
Until the spot reaches the surface the twin reproduces the light curve of the shell (to $2\%$ overall, once the two are
aligned in time and flux). At that moment the direct image of the shell's spot switches off while Kerr's is still
fading, and the later lensed echoes differ by a factor of about two. By then, however, the flare is too faint to observe:
its flux has fallen to a few percent of its mean on the ISCO orbit, and the echoes are fainter still by a factor of a
hundred or more, below the quiescent emission of Sgr~A$^*$~\cite{GRAVITY:2020flux}. The plunge therefore differs from Kerr in principle, but we do
not expect present observations to see the difference.

\section{Disk spectra and what a Kerr analysis infers}
\label{sec:spectra}

The observations of Sec.~\ref{sec:images} resolve the source on the sky, which is possible only for nearby
supermassive black holes, at present M87$^*$ and Sgr~A$^*$. For black holes of stellar mass in X-ray binaries the spin is measured instead from the X-ray spectrum of the thin accretion disk, whose
inner edge is the ISCO. We saw in Sec.~\ref{sec:lightrings} that the ISCO of the shell lies slightly outside Kerr's and
that the accretion disk around it ends there, as it does around a black hole. A spectral measurement assumes that the source is
Kerr and fits the spectrum with models of a thin accretion disk around Kerr. We repeat this measurement on spectra that we
computed for thin accretion disks around black shells. The fit selects the Kerr twin of the shell (Sec.~\ref{sec:intro}),
and we look for the shell in three places: in the spin of the twin, in the quality of the fit, and in a disagreement
between the two methods that measure spin. We will see that the fit does not fail and that it returns a spin slightly
below that of the shell, as the outward shift of the ISCO leads one to expect. In this section we
work with computed spectra, and in Sec.~\ref{sec:data} we fit real X-ray data from two binaries.

\subsection{Spin measurements and the disk model}
\label{sec:diskmodel}

The spin of an accreting stellar-mass black hole is measured in mainly two ways~\cite{Reynolds:2020jwt}, and both
read it off the inner edge of the disk. \emph{Continuum fitting}~\cite{Zhang:1997dy,McClintock:2013vwa} uses the
thermal emission of the disk: the temperature and the flux of the spectrum together fix the emitting area. With the
mass, the distance and the inclination known from other measurements, the fit then determines the inner radius of the
disk, which is identified with the Kerr ISCO and converted to a spin. \emph{Reflection spectroscopy}~\cite{Reynolds:2020jwt}
instead uses the fluorescent iron line that the disk emits when hot electrons above it, the corona, illuminate it. Doppler
shifts and the gravitational redshift broaden this line, and the more so the closer the disk reaches to the object. We apply both methods to the black shell, to find how
far below the shell's spin they land and whether the fit reveals the shell in any other way.

We give the black shell the same disk as Kerr, the standard relativistic thin disk~\cite{Novikov:1973kta,Page:1974he},
so that any difference in the spectrum comes from the spacetime alone. In this
model the gas moves on circular geodesics and drifts slowly inward, radiating the energy it loses. The local flux follows
from the conservation of rest mass, energy and angular momentum, with a torque that vanishes at the inner
edge~\cite{Page:1974he}. Since the inner edge is
the ISCO at every spin (Sec.~\ref{sec:lightrings}), exactly as for Kerr, the model carries over without change. Each
element of the disk emits as a blackbody whose color temperature is raised above the effective temperature by a fixed
factor, the color correction, which accounts for scattering in the disk atmosphere~\cite{McClintock:2013vwa}. We obtain the observed
spectrum by tracing rays from a distant camera to the disk and summing the emission with the redshift factor of each
ray~\cite{Cunningham:1975zz}, and the Kerr spectra come from the same code. We leave out of both sets
of spectra the returning radiation, which is disk light bent back onto the disk, and the emission of the corona.

One assumption is specific to the black shell. Gas that leaves the ISCO plunges onto the surface, where it arrives with
energy still to release because the lapse on the shell is finite. We assume that the matter on the shell absorbs this
energy without radiating it, so that it adds to the mass of the shell. If the shell radiated this energy instead, the spectrum would gain a hotter
component. The same property makes the shell dark (Sec.~\ref{sec:whatis}), and we discuss it in Sec.~\ref{sec:discussion}.

\subsection{Continuum fits}
\label{sec:contfits}

\begin{figure}[t]
  \includegraphics[width=\columnwidth]{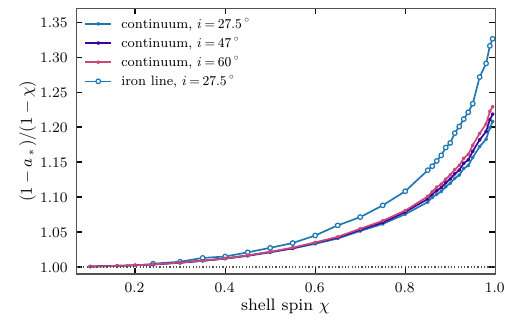}
  \caption{The Kerr spin $a_*$ fitted to a thin disk around the black shell, as its distance $1-a_*$ from the extremal limit relative to the shell's, $1-\chi$ (a value of $1$ means that the fit recovers the shell's spin): from the continuum at three inclinations (solid) and from the iron line at $27.5^\circ$ (open circles). The line is shown from $\chi=0.24$; below, its offset is no larger than the accuracy of the line fit.}
  \label{fig:fit27}
\end{figure}

To find the spin that a Kerr fit returns, we fitted the disk spectra of shells with spins from $0.1$ to $0.994$, seen at
inclinations from $27.5^\circ$ to $60^\circ$, with our Kerr disk spectra, as an observer would fit a real source. With
the mass, the distance and the inclination known and the spin and the accretion rate free, the fit returns a spin
slightly below that of the shell (Fig.~\ref{fig:fit27}). That the fitted spin is lower, rather than higher, agrees
with the slow-rotation estimate of the spin offset, Eq.~\eqref{eq:ht-spin}, for a quadrupole above Kerr's.

The offset $\chi-a_*$ is small at every spin and nearly independent of the inclination, and it is largest near
$\chi=0.75$, where it is $0.016$. Toward the extremal limit the offset decreases again, but measured against the distance
$1-\chi$ from that limit it increases all the way, so that at $\chi=0.994$ the fit places the source about $20\%$
farther from extremality than it is (Fig.~\ref{fig:fit27}). The map from $\chi$ to $a_*$
is smooth and monotonic, so that every Kerr spin in the range we covered is the image of exactly one shell. This map
$a_*(\chi)$ lets us convert a Kerr fit of a real source into a black-shell spin (Sec.~\ref{sec:data}).

\subsection{Could an observation tell?}
\label{sec:kev}

\begin{figure}[t]
  \includegraphics[width=\columnwidth]{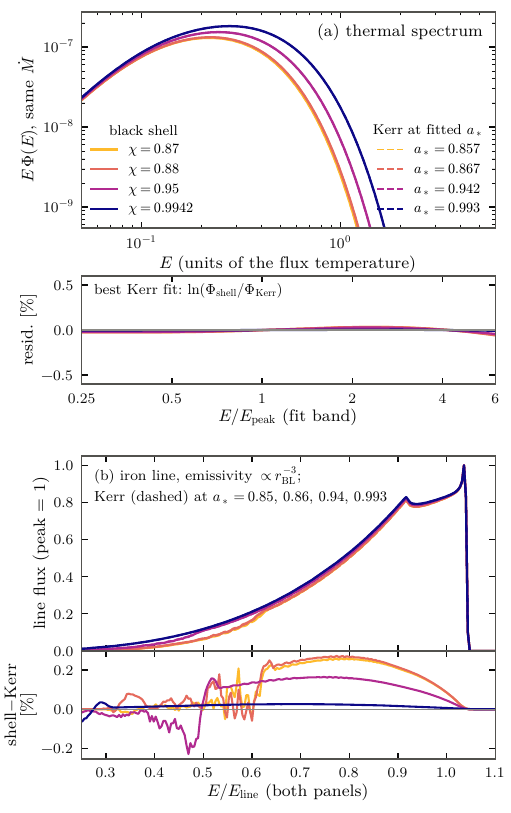}
  \caption{Disk spectra at $i=27.5^\circ$ and equal accretion rate. (a) Continuum spectra of disks around black shells (solid) and of Kerr
    at the spin the continuum fit returns (dashed); below, the residual of that fit. (b) Iron-line profiles for an emissivity
    $\propto r_{\rm BL}^{-3}$, with Kerr at the tabulated spin nearest the line fit's, and their difference.}
  \label{fig:spectra}
\end{figure}

A fit that returns a shifted spin might still fit badly, and a bad fit would reveal the shell. To find out whether it
does, we repeated the fits in physical units for a source like Cyg~X-1 (its mass, $3\%$ of the Eddington luminosity,
$40$ bins between $0.8$ and $10$\,keV, and errors of $1\%$ per bin). We fitted the noise-free spectrum of the shell with Kerr and recorded $\gof$ of the best fit
(here $\gof$ is the fit statistic, not the spin). This number measures how far the shell's spectrum lies from the
nearest Kerr spectrum, and a real observation would add noise on top of it. It is far too small for an observation of this kind to reject the Kerr fit: along the whole family and at every
inclination it is about a hundred times smaller than needed (below $0.15$, whereas a rejection at $95\%$ confidence in
half of all observations would need about $16$). The spectra themselves show why: after the fit, the shell's spectrum and Kerr's at $27.5^\circ$ differ by less than
$0.06\%$ between a quarter of the peak energy and six times the peak energy (Fig.~\ref{fig:spectra}a). Within the thin-disk model, the spectrum of a disk around the black shell is therefore, to this precision, a
Kerr spectrum of slightly lower spin.

\subsection{The iron line}
\label{sec:ironline}
Even if each method returns a shifted spin, the two methods could still disagree, and the disagreement would reveal the
shell. The iron line gives a second, independent measurement of the spin with which to check this. We computed the
profile of a line emitted by the disk with the usual emissivity, which falls as the inverse cube of the radius, and
fitted it with Kerr line profiles (Fig.~\ref{fig:fit27}, open circles). The two methods agree: for every shell, the Kerr spin from
the line fit differs from the one from the continuum fit by at most about $0.006$, less than the typical uncertainty of a reflection fit, so the two methods select
nearly the same Kerr twin and a black shell does not show up as a disagreement between them. The line fit is as good as
our ray-traced profiles can show (after the fit the profiles differ by less than $0.5\%$ of the peak, the level of the
pixel noise; Fig.~\ref{fig:spectra}b). Its spin is shifted in the same direction as the continuum spin, by an offset that
is generally somewhat larger and never more than about $0.02$.

\section{X-ray data}
\label{sec:data}

Section~\ref{sec:spectra} made a prediction that real data can test: where a Kerr disk fits a spectrum, a disk around a
black shell should fit it about as well, at a spin higher by about $0.01$. In this section we check this on the spectra of
two X-ray binaries, LMC~X-1 and Cyg~X-1, which we fit directly with the black shell. Both are well studied and were
observed in the high/soft (thermal) spectral state, in which most of the X-rays come from the accretion disk rather than from the
corona. The published spin of LMC~X-1 is
$0.92$~\cite{Gou:2009ks} and that of Cyg~X-1 close to extremal~\cite{Zhao:2021bhj}, so between them they test the
prediction at high and at near-extremal spin. We fit each binary only at the central values of its mass, distance and
inclination. Moving these within their uncertainties shifts the fitted Kerr spin by several hundredths, but
Sec.~\ref{sec:spectra} found the shell's disk spectrum to be a Kerr disk spectrum with the spin relabeled, at every spin and
inclination we computed. We therefore expect such a shift to move the shell spin with the Kerr spin and to leave the
comparison unchanged, and we did not repeat the fits at the ends of the ranges.\footnote{For the shell with a pure-AdS
interior, considered in Appendix~\ref{app:pure}, this argument does not hold: its disk can end at the surface rather than at the ISCO, its spectrum then differs more
from a Kerr disk's, and which edge the disk has can change with the binary parameters. For that shell we repeated the fits with each of the mass, the distance, the inclination and the
color correction moved to either end of its $1\sigma$ range, and at ten combinations of these ends.} We regard these fits as a first
comparison of the black shell with real data rather than as a measurement of its spin.

\subsection{A direct fit of LMC~X-1}

LMC~X-1, in the Large Magellanic Cloud, has been in the soft state for as long as it has been observed. A continuum fit
takes the mass, the distance, the inclination and the color correction from outside the X-ray data. For LMC~X-1 the mass
and the inclination are known from the orbit of the companion star and the distance from that of the Large Magellanic
Cloud, so we fix them at $10.91\,M_\odot$, $48.1$\,kpc and $36.4^\circ$~\cite{Orosz:2008kk}, and the color correction
at $1.7$. The spectrum combines data from NICER~\cite{Gendreau:2016}, an X-ray telescope on the International Space
Station, with simultaneous data from NuSTAR~\cite{Harrison:2013md}, which extends the spectrum to higher energies. It
has $652$ energy channels between $1$ and $30$\,keV, the energy bins in which the detectors count photons. Besides the
disk, the spectral model contains the absorption by interstellar gas along the line of sight, a power-law tail of disk
photons that the corona scatters to higher energies (a Comptonized tail~\cite{Zdziarski:2020thcomp}), and the iron
fluorescence line and absorption edge. We fitted the spectrum twice, with everything identical except the
disk: one fit uses a thin disk around Kerr and the other a thin disk around the black shell, and in both the spin and
the accretion rate are free. The black-shell disk interpolates our ray-traced spectra at $21$ spins between $0.3$ and
$0.994$, with the radius of the ISCO as the variable, and the Kerr disk comes from the same code. The fitting code we
wrote is available in the repository~\cite{Danielsson:2026code}, and Appendix~\ref{app:xray} describes the fits and
shows the spectrum with both models (Fig.~\ref{fig:spec}a).

\begin{figure*}[t]
  \includegraphics[width=\textwidth]{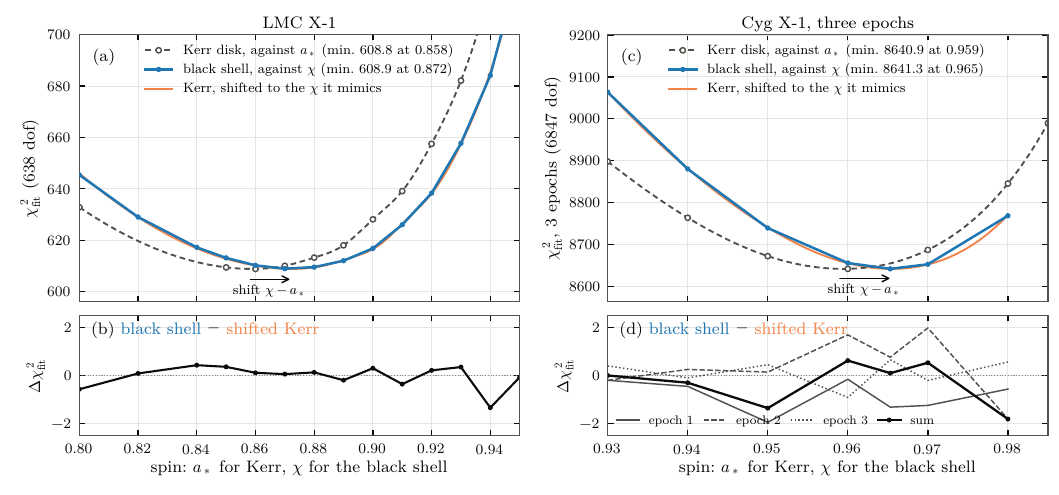}
  \caption{LMC~X-1 (left) and Cyg~X-1 (right) fitted with the Kerr disk and with the black-shell disk ($\gof$: fit statistic). LMC~X-1: NICER with NuSTAR; Cyg~X-1: three epochs of NICER with NuSTAR, each fitted with its own parameters, and $\gof$ summed over the three. (a), (c) $\gof$ against $a_*$ for Kerr (dashed) and against $\chi$ for the black shell (blue). Orange: the Kerr profile moved to the shell spin $\chi$ whose spectrum it matches, $a_*(\chi)$ of Fig.~\ref{fig:fit27}. Arrow: the resulting shift of the minimum. (b), (d) Difference between the black-shell fit and the shifted Kerr fit at the same $\chi$: how much better ($<0$) or worse ($>0$) the black shell fits than the Kerr black hole it mimics; for Cyg~X-1 for each epoch (thin) and for the sum (bold).}
  \label{fig:xrayfits}
\end{figure*}

The black shell fits the spectrum of LMC~X-1 as well as Kerr does (Fig.~\ref{fig:xrayfits}a): the Kerr fit has its minimum at $a_*=0.858$
and the black shell at $\chi=0.872$, with $\gof=608.8$ and $608.9$ for $638$ degrees of freedom (the $652$ channels less the $14$ free parameters). The two minima differ by $0.1$ in $\gof$, and the offset between them is the one that
Fig.~\ref{fig:fit27} predicts at this spin and inclination: the Kerr spin that mimics the shell at $\chi=0.872$ is
$a_*=0.858$. The agreement also holds away from the minimum. If we compare each shell spin $\chi$ with the Kerr spin $a_*(\chi)$
that it mimics, the two profiles differ by at most $0.5$ in $\gof$ over every spin that the data allow at three
standard deviations (where $\gof$ lies less than $9$ above its minimum; Fig.~\ref{fig:xrayfits}b; Appendix~\ref{app:xray} says when
such a reading holds).
This is half the rise by $1$ that marks one standard deviation, so the two fits give nearly the same best spin and the
same uncertainty. To this accuracy the fit of the black
shell is the Kerr fit with the spin relabeled, as we expected from Sec.~\ref{sec:spectra}.

\subsection{A direct fit of Cyg~X-1}

Cyg~X-1, in our Galaxy, alternates between the soft state and the hard state (in which the corona outshines the disk),
and in 2023 it was in the soft state. We fitted three
epochs of that soft state~\cite{Steiner:2024cygx1}, that is, three separate observations (Table~\ref{tab:obs}), each with
NICER and simultaneous NuSTAR data, $6892$ energy channels between $1$ and $79$\,keV in all. We fixed the mass, the distance and the inclination at $21.2\,M_\odot$, $2.22$\,kpc and the orbital inclination
$27.5^\circ$~\cite{Miller-Jones:2021plh}, and the color correction again at $1.7$. The spectral model is the one we used
for LMC~X-1, with reflection of the Comptonized tail added, because the NuSTAR spectra of Cyg~X-1 reach the Compton hump
near $30$\,keV, a broad bump made by coronal X-rays that the disk scatters back. The epochs differ in accretion rate and in the strength of the tail, so we fitted each epoch with its own
parameters. The spin of the compact object cannot change between the epochs, and the sum of the three $\gof$ profiles is
the profile of a single spin shared by all three.

The result is the one we found for LMC~X-1 (Fig.~\ref{fig:xrayfits}c; the spectra of the three epochs with both
fits are in Fig.~\ref{fig:spec}b--d). Summed over the three epochs, the Kerr fit has its
minimum at $a_*=0.959$ with $\gof=8640.9$ for $6847$ degrees of freedom, and the black shell at $\chi=0.965$ with
$\gof=8641.3$. The Kerr spin that mimics the shell at $\chi=0.965$ is $a_*=0.959$, the Kerr minimum itself, and once we compare each shell spin with the Kerr spin it mimics, the summed profiles differ by $0.1$ in $\gof$ at the minimum and
by less than $2$ over the range shown (Fig.~\ref{fig:xrayfits}d). The single epochs agree less closely, by up to $2$ in
$\gof$ and with either sign. This scatter is the accuracy to which our fits find the best values of the other
parameters, which have several nearby minima (Appendix~\ref{app:xray}), and in the sum these differences largely cancel.
The minimum of the third epoch, at $\chi=0.985$, lies among the fastest shells that we tabulated, where our disk
spectra are spaced most widely, so its position is less certain than those of the other two epochs.

\subsection{What this implies}

Within the thin-disk model the spectrum of a black shell of spin $\chi$ coincides with that of a Kerr black hole of
spin $a_*(\chi)$, so a Kerr continuum fit of any source dominated by its disk implies a black-shell fit of the same
quality at $\chi\simeq a_*+0.01$. The two binaries confirm this at the spins we found for them, $\chi=0.872$ and $0.965$, and we see no reason why
other sources would behave differently.

\begin{figure}[t]
  \includegraphics[width=\columnwidth]{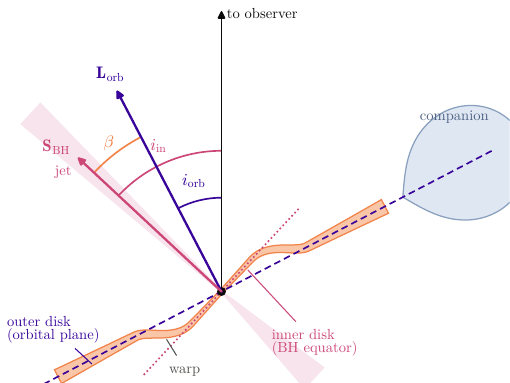}
  \caption{The inclinations of an X-ray binary (schematic). The outer disk lies in the orbital plane (normal
    $\mathbf L_{\rm orb}$, inclination $i_{\rm orb}$), the inner disk and the jet in the equatorial plane of the compact object
    (normal $\mathbf S_{\rm BH}$, $i_{\rm in}$); here $i_{\rm orb}=27.5^\circ$ and $i_{\rm in}=47^\circ$.}
  \label{fig:diskgeom}
\end{figure}

The comparison in this section does not depend on our Kerr spins agreeing with the published ones, since the Kerr disk
and the black-shell disk are fitted to the same data with the same model. They do differ. For LMC~X-1 continuum fitting
gives $a_*=0.92^{+0.05}_{-0.07}$~\cite{Gou:2009ks}. Our value, $0.86$, lies $0.06$ below it; the published value rests on
RXTE spectra and a color correction computed for each spectrum, and with a color correction of $1.6$ instead of $1.7$ we
find $a_*=0.91$. For Cyg~X-1 continuum fitting gives $a_*>0.9985$~\cite{Zhao:2021bhj}. This bound rose from
$0.95$~\cite{Gou:2011nq} and $0.983$~\cite{Gou:2013dna} as the distance and the mass were remeasured, and reflection fits
give lower spins~\cite{Tomsick:2013nya,Draghis:2024nustar}. Our $0.959$, at the same orbital inclination, lies below the
bound, which rests on other observations and a different treatment of the high-energy tail. Published spins thus differ
between analyses. The spectral model and the inclination assumed for the inner disk are among the main systematic
uncertainties of continuum fitting~\cite{McClintock:2013vwa,Reynolds:2020jwt}. For Cyg~X-1 the
inclination is the less certain input: its reflection spectrum, which comes from the inner disk, prefers about
$40^\circ$ or more~\cite{Tomsick:2013nya,Parker:2015cygx1,Walton:2016cygx1,Draghis:2024nustar}, so either the inner disk
is tilted against the orbit (Fig.~\ref{fig:diskgeom}) or the reflection models are biased, and at ${\sim}40^\circ$ the
published continuum spin would fall from about $0.998$ to about $0.96$~\cite{Walton:2016cygx1}.

The prediction is limited by the range of our disk spectra: the map $a_*(\chi)$ covers Kerr spins up to $0.993$, the
image of the fastest shell for which we computed disk spectra. Some fits prefer still higher Kerr spins, such as the
published bound $a_*>0.9985$ for Cyg~X-1~\cite{Zhao:2021bhj} and the near-extremal fits of
GRS~1915+105~\cite{McClintock:2006xd}, and these would correspond to shells closer to the extremal limit. Our solutions
reach $\chi=0.999$, but we have not computed disk spectra for the fastest of them.

Better spectra would not by themselves separate the two models. An observer could try to separate them by the spins
the two fits find or by the quality of the fits, and we find that neither works. The spin found by a continuum fit moves by
several hundredths when the mass, the distance or the color correction moves within its uncertainty. For LMC~X-1 our
Kerr fits range from $0.78$ to $0.915$ over the $1\sigma$ ranges of the three, and for Cyg~X-1 from $0.922$ to $0.987$
(Kerr column of Table~\ref{tab:pure-data} in Appendix~\ref{app:pure}), and each such shift is larger than the
offset between the black shell and Kerr. Even if the binaries were known perfectly, the two models would still fit
equally well, because their spectra coincide. A continuum fit can therefore measure the spin of a black shell, up to the
small offset, but it cannot tell a black shell from a black hole.

\section{Discussion}
\label{sec:discussion}

We have followed the rotating black shell at all spins from its spacetime to X-ray data. Its multipoles, its surface and
its matter are not Kerr's (Sec.~\ref{sec:summary}), yet in nearly all the electromagnetic observables we computed a Kerr
analysis infers a Kerr black hole of slightly lower spin. The larger quadrupole moves the prograde orbits of the shell
outward, and a Kerr black hole of the same mass has prograde orbits that far out only if it spins more slowly. The
surface does not show itself: it does not reach the edge of the image, a thin disk ends at an ISCO outside it, and a
hot spot plunging from
the ISCO disappears only after its flare has faded (Sec.~\ref{sec:plunge}). The only difference we find is in the shape
of the photon ring at $i\gtrsim55^\circ$ and $\chi\gtrsim0.7$, which, with the inclination known, differs from every
Kerr ring by more than the forecast precision of space VLBI (Sec.~\ref{sec:vlbi}). The shell also fits the X-ray spectra
of LMC~X-1 and Cyg~X-1 as well as Kerr does, so on the evidence we have it remains a viable alternative to a Kerr black
hole.

Some of these results follow from general arguments, others from our numerical solutions, and some from assumptions
about the matter. That every shell in equilibrium is a stationary point of the entropy at fixed mass and angular
momentum follows from the first law alone. That this stationary point is a maximum is proved for the static shell and rests on numerical
evidence at finite spin (Sec.~\ref{sec:maximum}). The existence of the AdS interior is a numerical result for $\chi=0.3$
to $0.999$ (Sec.~\ref{sec:bubble}), and uniqueness holds along the branch connected to the static shell, with
disconnected branches not excluded. The multipoles and the orbits depend on the reference, which identifies the matter.
The reference rests on idealizing the collapse as a thin shell (Assumption \As{4}), but once we take the branch
connected to flat space it has no freedom of its own (Sec.~\ref{sec:ref}). The violation of the null energy condition
by the total stress above $\chi=0.924$ does not limit the spin if the brane term $S_{\rm ref}$ is counted as geometry
rather than matter (Sec.~\ref{sec:matter}). Its identification as the Brown--York stress of the vacuum that would fill
the shell supports this view, and in braneworlds a part of the four-dimensional stress can be the image of
higher-dimensional geometry~\cite{Shiromizu:1999wj} and violate the energy
conditions~\cite{Dadhich:2000ba,Bronnikov:2002rn}, but whether this
is what $S_{\rm ref}$ is remains open. A microscopic construction of the shell in five dimensions, on which we are
working, would settle it. Finally, the entropy $S=A_{\rm irr}/4$ and the Smarr relation of a Kerr black hole
rest on a further proposal, that the matter is a gauge theory with a deconfinement transition, and at high spin they need
a coupling that changes slowly with the spin (Sec.~\ref{sec:species}). What would set this change we leave to future
work.

The assumptions about the matter itself are tracelessness and equilibrium. Tracelessness is natural for a high-entropy gas
on the brane, but it is an assumption. Equilibrium is better motivated, as the state of largest entropy and the only
stationary state of a gas with transport, although we have no dynamical account of how a collapsing, rotating body
reaches it. The earlier rotating black shells were fixed not by equilibrium but by a pure-AdS interior or by
matter made of perfect fluids~\cite{Danielsson:2017pvl,Danielsson:2021ruf,Danielsson:2023onl}, and they differ from the shell of this paper. A different condition,
for instance that the total stress obey the null energy condition at every spin, would give yet another family of black shells,
which we have not studied. How much the choice matters is shown in Appendix~\ref{app:pure}, where we follow the family of shells with a pure-AdS
interior through the same computations: at high spin their prograde light ring meets the surface, and the surface then
becomes visible at the edge of the image.

The disk results use that the shell absorbs the energy of the gas that plunges from the ISCO onto it
(Sec.~\ref{sec:diskmodel}). This is what we expect of the black shell (Sec.~\ref{sec:whatis}): the infalling gas is
thermalized into the matter on the brane, whose temperature is comparable to the Hawking temperature, so its energy raises
the mass of the shell instead of being reradiated. Surfaces that take in baryons more slowly than a horizon would build up an
atmosphere that radiates the accreted energy from a thermal photosphere~\cite{Faraji:2026oof}, but because the shell
absorbs the gas this does not apply to it.

Several questions remain open, and the first is stability. We do not expect the ergoregion that forms at $\chi=0.585$ to
destabilize the shell, because the matter on the shell absorbs nearly all the radiation that reaches it, and a moderate
absorption already quenches the ergoregion instability (Sec.~\ref{sec:ergo}). The shells we have constructed, however, are stationary: their matter is in equilibrium,
rotates rigidly and has no viscous stress. A perturbed shell is no longer stationary, and viscosity and the transfer of
energy between brane and matter then enter through the perturbation. How the components of the shell respond is a question for the microscopic construction, so the dynamics of a perturbed
shell cannot yet be studied in full. What is known comes from simplified models of the
nonrotating shell. A general form of the transfer was proposed~\cite{Danielsson:2017riq} and studied with nonlinear evolutions in spherical symmetry~\cite{Danielsson:2021ykm}. To absorb incident waves
efficiently, as the argument about the ergoregion assumes, the shell is also expected to have a large shear viscosity when it
is perturbed~\cite{Giri:2024cks}, and a surrogate model of the shell suggests that a large shear viscosity may be
enough to stabilize it~\cite{Husain:2026}. These results show what the microscopic construction has to provide, and we will return to
the dynamics once we have it. Together with the rotating solutions, now explicit at all spins, it would allow a study of
nonradial stability, also at the nonlinear level. Our entropy results bear on the
question, because among tidal deformations the shell in equilibrium is the preferred state, and the link between the
second variation of the entropy and dynamical stability established for stars~\cite{Green:2013ica} suggests how this
could become a statement about dynamics.

The same caution applies to the tidal response of the shell. Studies of the tidal deformability and nonradial stability
of thin shells point to an instability of another kind: a self-gravitating membrane whose surface density and pressure
have the same sign is unstable to short-wavelength ripples~\cite{Yang:2022gic}, and negative tidal Love numbers of gravastars have
been tied to this instability~\cite{Yang:2022gic,Chen:2026nar}. The black shell lies on the stable side of
this criterion: for $\ell_{\rm AdS}\ll M$ the brane tension dominates, so the total
pressure on the shell is negative while its density is positive. Its quadrupolar Love number, which measures how much it deforms in a tidal field, is positive for the
nonrotating shell~\cite{Giri:2024cks}, and in this limit Ref.~\cite{Chen:2026das} also finds the even-parity Love
numbers positive for $\ell\le6$. The odd-parity ones, which describe the response of the currents, come out negative,
and what this means for stability is not yet clear. These calculations, however, prescribe how the shell
responds, treating it as a membrane with tension alone, without its matter, its viscosity, the transfer of energy or the
absorption. As for the dynamics, the response has to come from the microscopic construction, so these results should
be taken with caution. A Love number, the response of the exterior to an external tide, is also not the same as
the tides of this paper, which are fields of the AdS interior set by equilibrium, but the linear response of
Appendix~\ref{app:secondvar} is a natural starting point once the response of the components is known.

The other open questions concern the matter, the origin of the shell and its observation. Whether the matter is a gauge
theory of the kind proposed in Sec.~\ref{sec:species}, and how the heating of the shell by the Unruh effect
(Sec.~\ref{sec:buchdahl}) relates to its equilibrium, is open. Apart from this paper, the thermodynamics of black shells
has been worked out only as a canonical ensemble for nonrotating shells in AdS~\cite{Danielsson:2025vyd}. Besides
settling whether $S_{\rm ref}$ is geometry and fixing how the components of the shell respond when it is perturbed, the
microscopic construction should tell what the matter is. For gravitational waves, waveform
modelling needs the tidal deformability and the absorption of the rotating shell and a model of how black shells merge,
and well-posed frameworks beyond perturbations of Kerr are still largely lacking~\cite{Pretorius:2025tcy}. For
electromagnetic observations, images from realistic accretion flows and their visibilities on real
baselines~\cite{Johnson:2019ljv,Gralla:2020yvo}, the origin of the photon-ring residual at high inclination, disk models
beyond the thin disk, such as the flows of general-relativistic magnetohydrodynamics, in which the gas inside the ISCO
reaches the surface, and reflection spectra in the black-shell spacetime remain to be computed.

We expect the quadrupole to show the structure of the black shell most clearly, because gravitational waves measure it
without a model of emission or accretion. It is larger than Kerr's at every spin (Sec.~\ref{sec:multipoles}), by enough for the measurements discussed in
Sec.~\ref{sec:intro} to tell it from Kerr's~\cite{gwcompanion}. For the black
shell, then, the departures from Kerr that could be observed are in the quadrupole and in the photon ring at high
inclination, and both follow from the same solution.

In this paper we have followed one concrete proposal for a compact object, the black shell, from its construction to the
full rotating solutions, and we have computed every electromagnetic observable of it that we could think of. Nothing in
this approach is specific to the black shell, and any other compact object could be followed in the same way, from its
construction to observation.

\begin{acknowledgments}
  We are grateful to Alejandro C\'ardenas-Avenda\~no, Will East, Bengt Gustafsson, Luis Lehner, Frans Pretorius and Nils Siemonsen for useful discussions. U.D. would like to thank Kungliga Fysiografiska s\"allskapet i Lund
  and Olle Engkvists Stiftelse for support. The work of S.G. is funded by Olle Engkvists Stiftelse. S.G. acknowledges the
  computing resources of project UPPMAX 2026/1-334, provided by Uppsala University at UPPMAX.

  \textit{Data and software.}---This research has made
  use of data and/or software provided by the High Energy Astrophysics Science Archive Research Center (HEASARC), which is a
  service of the Astrophysics Science Division at NASA/GSFC. This research has made use of the NuSTAR Data Analysis Software
  (NuSTARDAS) jointly developed by the ASI Space Science Data Center (SSDC, Italy) and the California Institute of Technology
  (Caltech, USA).

  \textit{AI declaration.}---We used Claude (Anthropic) to explore solution strategies, assist with the development and
  debugging of the analysis code, and help prepare the manuscript. We independently verified all scientific arguments,
  derivations, results, and code, and take full responsibility for the contents of this paper.
\end{acknowledgments}

\section*{Data availability}
All code, results and figure data are openly available on GitHub at
\url{https://github.com/goodmoonmountain/rotating-black-shells}~\cite{Danielsson:2026code}, together with a methods
document that describes how the code works and how to reproduce every result and figure.

\appendix
\makeatletter
\let\orig@addcontentsline\addcontentsline
\def\toc@subsection{subsection}\def\toc@subsubsection{subsubsection}
\renewcommand{\addcontentsline}[3]{\def\toc@level{#2}%
  \ifx\toc@level\toc@subsection\else\ifx\toc@level\toc@subsubsection\else
  \orig@addcontentsline{#1}{#2}{#3}\fi\fi}
\makeatother

\section{Field equations and the solvers}
\label{app:solvers}

Section~\ref{sec:methods} gave the strategy for solving the problem of Sec.~\ref{sec:problem}. Here we give what is
needed to follow the construction or to reproduce it. The
solvers we wrote, every stored solution and a longer methods document are available in the repository~\cite{Danielsson:2026code}.

\subsection{Field equations}
\label{app:sol-fieldeqs}

For the exterior and the reference we measure lengths in units of the prolate scale $\sigma$ of the prolate coordinates~\eqref{eq:prolate}, so that
$\rho^2=(x^2-1)(1-y^2)$ and $z=xy$. With subscripts for partial derivatives, the vacuum equations for $\nu(x,y)$ and
$\omega(x,y)$ in the metric~\eqref{eq:metric} are~\cite{Bardeen:1971}
\begin{align}
  & \partial_x[(x^2-1)\nu_x]+\partial_y[(1-y^2)\nu_y]\nonumber \\
  & \qquad=\tfrac12e^{-4\nu}\rho^2\big[(x^2-1)\omega_x^2+(1-y^2)\omega_y^2\big],\label{eq:nu} \\
  & \partial_x[(x^2-1)^2(1-y^2)e^{-4\nu}\omega_x]\nonumber \\
  & \qquad+\partial_y[(x^2-1)(1-y^2)^2e^{-4\nu}\omega_y]=0.\label{eq:om}
\end{align}
The first is a Poisson equation for the potential $\nu$, with the rotation as its source. The second says that a current
is conserved, and the flux of this current through a closed surface is the angular momentum inside it. The third metric
function, $\mu$, is not an independent unknown, since we obtain it from $\nu$ and $\omega$ by a line integral that starts
on the axis, where regularity fixes its value.

The reference obeys the same two equations inside the shell, and we write it in the same form as the exterior,
\begin{align}
  ds^2_{\rm ref}= & -e^{2\nu_{\rm ref}}d\tilde t^{\,2}+\tilde\rho^{\,2}e^{-2\nu_{\rm ref}}(d\tilde\phi-\omega_{\rm ref}\,d\tilde t)^2\nonumber \\
  & +e^{2\mu_{\rm ref}}\big(d\tilde\rho^{\,2}+d\tilde z^{\,2}\big),
  \label{eq:sol-ref}
\end{align}
with regularity at the center in place of asymptotic flatness, and it is glued to the shell by $\tilde t=Bt$ and
$\tilde\phi=\phi+\Omega t$. We normalize $\nu_{\rm ref}=0$ at the center, so that the constant $B$ is the redshift factor between the center of the reference and infinity. Without a current-type tide $\omega_{\rm ref}=0$, and
Eq.~\eqref{eq:nu} reduces to the Laplace equation, whose regular solutions are the growing harmonics $\tilde r^{\,l}P_l$.
With a current-type tide the reference has a frame dragging that matches $W$ on the shell, and $\nu_{\rm ref}$ is
then no longer harmonic.

\subsection{The gluing is stationary}
\label{app:sol-gluing}

In the boundary metric~\eqref{eq:hads} each point of the shell stays glued to the same point of the AdS interior, since
$\Theta$ depends on $y$ but not on $t$, and Assumptions~\As{1} and~\As{3} require this. If the gluing changed with time,
the metric induced on the shell would change with time as well, unless the gluing moved along a conformal symmetry of the
boundary. A boundary with tides generically has no conformal symmetries other than translations in time and rotations
about the axis, and these are the constants $\tA$ and $\Omega$ already in the boundary metric. The boundary of pure AdS
has more of them, but those that commute with rotations about the axis are odd under reflection through the equator, and
Assumption~\As{1} excludes them. A gluing that winds around the axis more than once, or does not cover the sphere exactly
once, would leave a conical singularity in the AdS interior, which Assumption~\As{3} excludes. The same argument holds for
the reference of Sec.~\ref{sec:ref}, where the condition is stronger, since the reference must reproduce the full induced
metric and not only its conformal class.

\begin{figure}[t]
  \centering\includegraphics[width=\columnwidth]{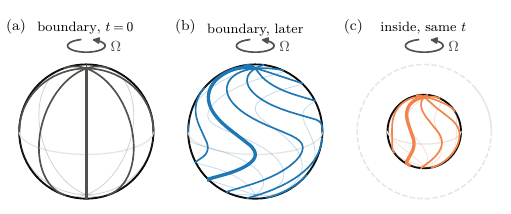}%
  \caption{Lines of ZAMOs wound up by the current-type tide $W$ at $\chi=0.9$, drawn in the frame that turns rigidly
    with $\Omega$ (grey arrow). The lines start along meridians at $t=0$, and each ZAMO then moves at its own angular
    velocity; one line is drawn thick, and faint curves lie on the far side. (a) The boundary of the AdS interior at $t=0$.
    (b) The boundary after about $2.9$ rigid turns: the ZAMOs at polar angle $\Theta$ have fallen behind by
    $|W(\Theta)|\,t$ [the gluing relations~\eqref{eq:NRT}], from zero at the equator to $120^\circ$ at the poles. (c) The sphere
    $2\varrho/\pi=0.55$ inside the AdS interior (boundary dashed) at the same $t$, where the ZAMOs move with the frame
    dragging $\omega$ of Fig.~\ref{fig:adsinterior}; the lag is $16^\circ$ at the equator and $64^\circ$ at the poles.}
  \label{fig:winding}
\end{figure}

What this excludes is a gluing that slides with time, not a differential rotation of the frames. A gluing
$\phi\to\phi+f(\Theta)\,t$ that turned each latitude at its own rate would add to the induced metric a term proportional
to $f'(\Theta)\,t\,d\Theta\,d\phi$, which grows with time. A stationary differential rotation of the frames of the AdS
interior is described instead by the tide $W$, and Fig.~\ref{fig:winding} shows what it does. The metric and the gluing
stay the same at all times, but the ZAMOs at different latitudes go around the axis at different rates, so a line of them
that starts along a meridian winds up at a steady rate. Inside the AdS interior the frame dragging is weaker and the lines
wind more slowly, but there the winding does not vanish in the equatorial plane.

\subsection{Unknowns and equations}
\label{app:sol-count}

The shell is one surface, but we must locate it in each of the three geometries. We label its points by the exterior
coordinates $(t,y,\phi)$, so that in the exterior the shell is $x=X(y)$. In the AdS interior the point labelled $y$ lies at the radius $R(y)$ and the polar cosine $\cos\Theta=Y_A(y)$ on the round sphere of the conformal
boundary~\eqref{eq:hads}. In the reference it lies at the radius $\tilde R(y)$ and the polar cosine $Y_F(y)$, in spherical
coordinates $\tilde\rho=\tilde r\sqrt{1-\tilde y^2}$, $\tilde z=\tilde r\tilde y$. Table~\ref{tab:sol-count} pairs these
five functions, the boundary values of the fields and the two tides with the conditions that fix them.

\begin{table}[t]
  \caption{Functions of latitude on the shell and the condition that most directly fixes each; the constant in brackets is fixed by the uniform part of the condition.}
  \label{tab:sol-count}
  \begin{ruledtabular}
    \begin{tabular}{@{}ll@{}}
      unknown on the shell & condition \\
      \hline
      $\nu$, $\omega$ (exterior, boundary values) & \eqref{eq:eqi}: $tt$, $t\phi$ \ [$\tA$, $\Omega$] \\
      $R$, $Y_A$ (place in the AdS interior) & \eqref{eq:eqi}: $\phi\phi$, $yy$ \\
      $\nu_{\rm ref}$, $\omega_{\rm ref}$ (boundary values) & \eqref{eq:eqii}: $tt$, $t\phi$ \ [$B$] \\
      $\tilde R$, $Y_F$ (place in the reference) & \eqref{eq:eqii}: $\phi\phi$, $yy$ \\
      $X$ (shape) & \eqref{eq:eqiii}: $K_{\rm out}=K_{\rm ref}$ \\
      $T$ (mass-type tide) & \eqref{eq:eqiv}: Tolman's law \ [$\Tinf$] \\
      $W$ (current-type tide) & \eqref{eq:eqiv}: rigid rotation \ [$\OmL$] \\
    \end{tabular}
  \end{ruledtabular}
\end{table}

Given their values on the shell, the field equations determine the exterior and the reference, so the count reduces to the
eleven functions of latitude in Table~\ref{tab:sol-count}. Conditions \eqref{eq:eqi}--\eqref{eq:eqiv} give four, four,
one and two equations at each latitude, also eleven. A tide is defined only up to a constant, because a constant in $T$
is a rescaling of $\tA$ and a constant in $W$ is a shift of $\Omega$. In both solvers we fix this constant by making the
tides vanish on the equator, and we write them as functions of the exterior latitude, $T(y)\equiv T(\Theta(y))$ and likewise
$W(y)$. The uniform parts of the two equilibrium conditions are then absorbed by the unknown constants $\Tinf$ and $\OmL$,
so the system stays square, and the shell without tides
(Appendix~\ref{app:pure}) is the same system with the last two rows removed.

\subsection{The stress of the matter}
\label{app:sol-stress}

Tracelessness needs only the mean curvatures $K_{\rm out}$ and $K_{\rm ref}$, but equilibrium needs the full stress tensor
of the matter. Both solvers therefore compute all components of $K_{ab}$ on the exterior side and on the reference side,
and the difference gives the stress of the matter by the split of the stress~\eqref{eq:split}. The symmetries decouple the $(t,\phi)$ block of
this tensor from the meridional direction, and the timelike eigenvector of the block is the rest
frame~\eqref{eq:restframe}, with eigenvalue, angular velocity and redshift factor
\begin{align}
  \varepsilon & =-\tfrac12\Big[S^t{}_t+S^\phi{}_\phi-\sqrt{\big(S^t{}_t-S^\phi{}_\phi\big)^2+4S^t{}_\phi S^\phi{}_t}\Big],\nonumber \\
  \Omega_{\rm m}(y) & =\frac{S^\phi{}_t}{-\varepsilon-S^\phi{}_\phi},\nonumber \\
  N_{\rm m}^2 & =-\big(h_{tt}+2\Omega_{\rm m} h_{t\phi}+\Omega_{\rm m}^2h_{\phi\phi}\big).
  \label{eq:sol-rest}
\end{align}
We take the root that tends to the static energy density at zero spin, while the other root is the azimuthal pressure
$p_\phi$ and $S^y{}_y$ is the meridional pressure $p_y$. Since $\mathcal T=(\varepsilon/a)^{1/3}$, Tolman's law states
that the combination
\begin{equation}
  \mathcal C(y)\equiv\varepsilon(y)^{1/3}N_{\rm m}(y)
  \label{eq:sol-tolman}
\end{equation}
is the same at every latitude. Its constant value is $\Tinf$ up to the constant $a$ of the equation of state, so $a$ never
enters the solvers. The difference $p_y-p_\phi$ enters no equation either, and this makes it our main diagnostic.

\subsection{The series solver}
\label{app:sol-series}

The series solver expands the whole problem about the static shell. We solve the exterior exactly, once, with every
multipole moment kept as a symbol, and the junction and equilibrium conditions then fix these symbols numerically, order
by order, together with the shell, the reference and the tides. For the exterior we use the Ernst form~\cite{Ernst:1967wx},
whose linearization about Schwarzschild separates, with the Ernst potential $\mathcal E=f+i\Psi$ that combines
$f=-g_{tt}$ with the twist potential $\Psi$ of the rotation. In terms of $\zE\equiv(1-\mathcal E)/(1+\mathcal E)$,
the vacuum equations~\eqref{eq:nu} and~\eqref{eq:om} become
\begin{equation}
  (\zE\zE^*-1)\nabla^2\zE=2\zE^*\,\nabla\zE\!\cdot\!\nabla\zE ,
  \label{eq:sol-ernst}
\end{equation}
with $\nabla^2\zE\equiv\partial_x[(x^2-1)\zE_x]+\partial_y[(1-y^2)\zE_y]$ and
$\nabla\zE\!\cdot\!\nabla\zE\equiv(x^2-1)\zE_x^2+(1-y^2)\zE_y^2$. Schwarzschild is $\zE=1/x$, with the static shell at
$x=5/4$. We expand $\zE=1/x+\sum_nq^n\delta_n$ and define $q$ by the leading rotational term, ${\rm Im}\,\delta_1=-y/x^2$,
so that $q=\chi$ at first order, and we re-expand all results in $\chi$ at the end. Because reversing the rotation maps the
family to itself, even orders are real and even in $y$ and describe the mass distribution and the shape, while odd orders are imaginary and odd in $y$ and describe the rotation.

At order $q^n$ the Ernst equation~\eqref{eq:sol-ernst} separates into one radial equation for each Legendre polynomial $P_l(y)$ with
$l\le n$. Its solutions are polynomials in $x$ and $1/x$ times powers of $\operatorname{artanh}(1/x)$, which we find
exactly over the rationals. Asymptotic flatness removes the growing solution, and we keep the amplitude of the decaying one
as a symbol, the free multipole moment of that order. With all symbols set to zero the procedure returns the Kerr
solution, which is our first check. The junction must then fix every symbol.

On the shell each unknown function is, at each order, a polynomial in $y$ whose parity and degree follow from the order,
so that, with $m\ge1$,
\begin{align}
  X(y) & =\tfrac54+\sum_mq^{2m}\sum_{n=0}^mx_{m,n}y^{2n},\nonumber \\
  Y_A(y) & =y+y(1-y^2)\sum_mq^{2m}\sum_{j=0}^{m-1}d_{m,j}y^{2j},\nonumber \\
  T(y) & =\sum_mq^{2m}\sum_{n=1}^{m}t_{2m,n}\,y^{2n},\nonumber \\
  W(y) & =\sum_mq^{2m+1}\sum_{n=1}^{m+1}w_{2m+1,n}\,y^{2n} .
  \label{eq:sol-shell}
\end{align}
The factor $y(1-y^2)$ in $Y_A$ keeps the poles and the equator in place. We expand the radii $R$ and $\tilde R$ like $X$,
about $9/4$, and $Y_F$ like $Y_A$, while the constants $\tA$ and $B$ have even expansions about $4/27$ and $1/3$ and
$\Omega$ has an odd one. The reference is a polynomial in $\tilde\rho^{\,2}$ and $\tilde z$, with free amplitudes for its
regular harmonics of mass type and of current type. The two constants of equilibrium have the expansions $\Tinf=\sum_{m\ge0}q^{2m}\,\mathcal T_{2m}$ and $\OmL=\sum_{m\ge0}q^{2m+1}\varpi_{2m+1}$.
The mass-type tide enters at second order, but the current-type tide starts only at third order, because at first order the
matter rotates rigidly without a tide (Appendix~\ref{app:slow}).

Each order becomes linear once we expand the parts of the problem that depend nonlinearly on the unknowns. The junction
needs the exterior at $x=X(y)$, and $X$ contains unknowns, so we expand every exterior quantity as a double series in $q$ and in $\delta x\equiv x-5/4$ and substitute
$\delta x=X(y)-5/4=O(q^2)$. Likewise the equilibrium conditions contain a square root, an inverse and a cube root
[the rest frame~\eqref{eq:sol-rest} and Tolman's combination~\eqref{eq:sol-tolman}], each acting on a quantity whose static value is nonzero, so each
has a power series in $q$. Stage $m$ then collects the orders $q^{2m}$ and $q^{2m+1}$, and it is a linear system for its
new unknowns against eleven conditions at each latitude. We impose these conditions at the roots of a Legendre
polynomial in $y$, keeping only the nodes with $|y|\le0.8$ to avoid a loss of precision near the poles, and solve each
stage by least squares in $50$-digit arithmetic with the mpmath library.

Because each stage has many more equations than unknowns, it tests the formulation as well as the arithmetic. Every stage
through the fourteenth order has full rank, so no combination of unknowns is left free, and its residual vanishes at the
working precision, so the redundant equations are consistent. The anisotropy $p_y-p_\phi$, which enters no equation,
vanishes at every order and every node to the working precision, as equilibrium requires (Sec.~\ref{sec:matter}). With the tides switched off the solver reproduces the
shell of Appendix~\ref{app:pure} coefficient by coefficient, whereas with $T$ and Tolman's law alone, and $W=0$, the
matter comes out anisotropic and rotates differentially, so both tides are needed.

To quote values at finite spin we sum the series. Since the series for the multipole ratios alternate in sign and their
coefficients grow [the moment series~\eqref{eq:series}], we sum them by the near-diagonal Pad\'e approximant in $\chi^2$ and accept it only where three
neighbouring approximants agree with it to $0.5\%$. Invariant radii and lapses have better-behaved series, which we sum
directly.

\subsection{The nonperturbative solver}
\label{app:sol-np}

\begin{figure}[t]
  \includegraphics[width=\columnwidth]{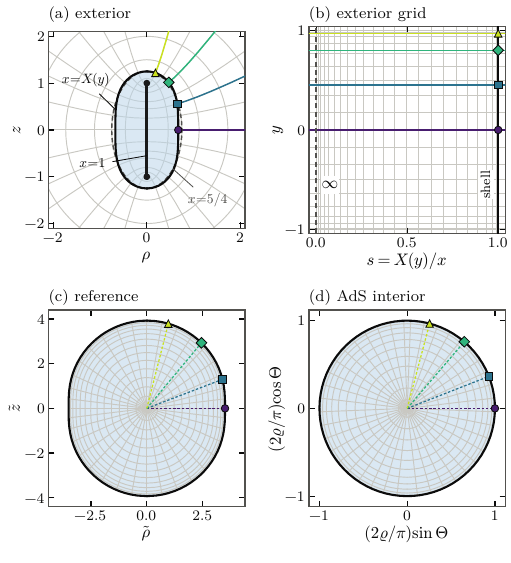}%
  \caption{The shell at $\chi=0.9$ in the coordinates of each geometry, with the grids on which we solve. Each symbol is one
    point of the shell, at exterior latitude $y=0$, $0.45$, $0.8$ or $0.97$, in every panel. (a) Exterior, metric~\eqref{eq:metric}, in Weyl
    coordinates $(\rho,z)$ ($\sigma=1$): ellipses of constant $x$ and hyperbolas of constant $y$ of Eq.~\eqref{eq:prolate}, the rod
    $x=1$ between the foci, the static shell $x=5/4$ (dashed) and the shell $x=X(y)$ (filled). (b) The computational domain
    $(s,y)$ of the exterior, the same metric in $s=X(y)/x$, with the shell at $s=1$ and infinity at $s=0$; every fourth grid line is drawn. (c) The
    reference, metric~\eqref{eq:sol-ref}, with its Weyl coordinates written in spherical form $\tilde\rho=\tilde r\sqrt{1-\tilde y^2}$, $\tilde z=\tilde r\tilde y$: the shell at
    radius $\tilde R(y)$ and polar cosine $Y_F(y)$, and the grid $\tilde r=u\tilde R(y)$ that fills it (every second line
    in $u$, every fourth in $y$). (d) The AdS interior, metric~\eqref{eq:bubblemetric}, drawn in the radius $2\varrho/\pi$: the shell sits on the
    conformal boundary~\eqref{eq:hads} (circle), at $\cos\Theta=Y_A(y)$; grey lines
  through the collocation nodes (every second line). Dashed rays in (c) and (d) give the latitude of each point inside.}
  \label{fig:grids}
\end{figure}

To reach spins where the series no longer converges, the nonperturbative solver solves the full nonlinear problem, with
the shape of the shell among the unknowns. Because the shape of the shell is unknown, we use the coordinate $s=X(y)/x$, which maps the exterior to the fixed rectangle $0\le s\le1$,
$-1\le y\le1$, with infinity at $s=0$ and the shell at $s=1$. An ergosurface appears as the spin grows, so we solve
for $\nu(s,y)$ and $\psi(s,y)\equiv\omega/s^3$, which stay smooth across it, and not for the Ernst potential. Near the extremal limit
the fields steepen close to the shell, and we place the radial nodes at
$s=\sinh(\beta\varsigma)/\sinh\beta$, with $\varsigma$ at Chebyshev points, which makes them nearly uniform in $\ln s$, and
we raise $\beta$ toward $\ln(8M/5)+1/2$ (with the pole of the shell at $X(1)=5/4$) as the fields steepen. Each field is represented by its values at Chebyshev
points, with $N_s$ intervals in $s$ and $N_y$ in $y$, and only from the pole to the equator, since all fields are even in
$y$. With a current-type tide the reference rotates and obeys the full vacuum equations~\eqref{eq:nu} and~\eqref{eq:om}, so it gets a
grid of its own, $\tilde r=u\,\tilde R(y)$ with $N_u$ Chebyshev intervals in $u$, placed so that no node falls on
the center. Figure~\ref{fig:grids} shows the shell at $\chi=0.9$ with these grids: in Weyl coordinates in
panel (a), where its shape is the unknown curve $x=X(y)$, and in the coordinates $(s,y)$ in panel (b), where it is the
fixed edge $s=1$ of a rectangle. Panels (c) and (d) show the grids of the reference and of the AdS interior.

At each node of the shell we compute all components of $K_{ab}$ on both sides, with the Christoffel symbols from automatic
differentiation~\cite{jax2018github} of a first-order Taylor model of the metric that is exact at the node.
The rest frame~\eqref{eq:sol-rest} and Tolman's combination~\eqref{eq:sol-tolman} then give $\mathcal C(y_j)$ and $\Omega_{\rm m}(y_j)$ at all
nodes except the poles. The tides are the delicate part, because a tide changes the lapse and the energy density in
opposite directions. Their effects therefore largely cancel in $\mathcal C$, already at $l=2$ and more so at shorter
wavelengths, and Tolman's law constrains short-wavelength tides only weakly. With tides free at every node and Tolman's
law imposed at every node, the solver would try to remove the node-to-node discretization noise in $\mathcal C(y_j)$
with tides of order one, and it diverges already at zero spin. We therefore give the tides a short Legendre series,
\begin{align}
  T(y) & =\sum_{k=1}^{K}t_k\big[P_{2k}(y)-P_{2k}(0)\big],\nonumber \\
  W(y) & =\sum_{k=1}^{K}w_k\big[P_{2k}(y)-P_{2k}(0)\big],
  \label{eq:sol-tides}
\end{align}
whose terms vanish on the equator, so that the equatorial lapse is $N_{\rm eq}=\tA R(0)$. We project
$\mathcal C(y_j)-\Tinf$ and $\Omega_{\rm m}(y_j)-\OmL$ on $P_0,P_2,\dots,P_{2K}$ by least squares over the nodes and
require the $K+1$ coefficients of each to vanish, which gives $2K+2$ equations for the $2K$ tide coefficients and the two
constants. We take $K=N_y/4$ up to $\chi=0.95$ and about $0.3N_y$ above it, where the structure at the equator is steeper
(Appendix~\ref{app:convergence}). In both cases the tides have far fewer modes than there are angular nodes
($K$ against $N_y/2+1$), so they cannot follow the noise. After convergence $\mathcal C$ and
$\Omega_{\rm m}$ are uniform at every node to the accuracy of the discretization, so the part of the equilibrium
conditions that the projection leaves out is satisfied as well.

\begin{table}[t]
  \caption{Unknowns and equations of the nonperturbative system, with $n_h=N_y/2+1$, $n_u=(N_u+1)/2$ and $\psi\equiv\omega/s^3$. The unknowns and the equations have equal totals for every grid.}
  \label{tab:sol-npcount}
  \begin{ruledtabular}
    \begin{tabular}{lr}
      unknowns & number \\
      \hline
      $\nu$, $\psi$ at all exterior nodes & $2(N_s+1)n_h$ \\
      $X$, $R$, $Y_A$, $\tilde R$, $Y_F$ on the shell & $5n_h$ \\
      $\nu_{\rm ref}$, $\omega_{\rm ref}$ at all reference nodes & $2n_un_h$ \\
      tide coefficients $t_k$, $w_k$ & $2K$ \\
      constants $\tA$, $\Omega$, $B$, $\Tinf$, $\OmL$ & $5$ \\
      \hline
      equations & \\
      \hline
      \eqref{eq:nu}, \eqref{eq:om} at $0<s<1$ & $2(N_s-1)n_h$ \\
      $\nu=0$ and $\psi X^3$ uniform at $s=0$ & $2n_h-1$ \\
      $\psi X^3/2$ at $s=0$ equals the Komar $J$ & $1$ \\
      \eqref{eq:eqi}, \eqref{eq:eqii}: four components each & $8n_h$ \\
      \eqref{eq:eqiii}: $K_{\rm out}=K_{\rm ref}$ & $n_h$ \\
      \eqref{eq:nu}, \eqref{eq:om} in the reference, $u<1$ & $2(n_u-1)n_h$ \\
      \eqref{eq:eqiv}: Legendre coefficients $0,\dots,2K$ & $2K+2$ \\
      scale, center of the reference, spin & $3$ \\
    \end{tabular}
  \end{ruledtabular}
\end{table}

Table~\ref{tab:sol-npcount} shows that on every grid the discrete system has exactly as many equations as unknowns, with
the junction conditions in place of the field equations at the nodes of the shell. A direct comparison of the induced
metrics would lose accuracy at the poles and near extremality, so we impose the $tt$ component through the norm of the
Killing vector $\partial_t-\Omega\,\partial_\phi$ that corotates with the AdS interior,
\begin{equation}
  -N^2+\frac{\rho^2(\omega+\Omega)^2}{N^2}=-\tA^2R^2e^{2T}+W^2R^2\sin^2\!\Theta .
  \label{eq:sol-corot}
\end{equation}
At infinity we impose $\nu=0$ and the falloff $\omega\simeq2J/r^3$, and one row ties $J$ to the Komar flux through the
shell. Three scalar rows fix the scale by $X=5/4$ at the pole, normalize the reference at its center and select the member
of the family, by its spin $\chi$ or by its equatorial lapse $N_{\rm eq}$. The mass is not imposed, since it is an output
that we read from the falloff of $\nu$.

We solve the system by Newton's method, with an exact Jacobian obtained by automatic differentiation of the residuals, and
halve any step that would more than double the largest residual. We accept a solution when the largest residual is below
$10^{-11}$ or has stalled at the level of round-off. The family starts at the static shell, and each solution, extrapolated
along the secant through the last two, is the starting point for the next. Up to $\chi=0.95$ we step in $\chi$, but beyond
that the spin hardly changes while the lapse on the shell falls by an order of magnitude, so we step in $\ln N_{\rm eq}$
instead and reject a converged step unless the spin and the polar lapse continue the trend of the previous steps.

A solution can satisfy its own equations and still be inaccurate, so for every stored solution we also compute quantities
that we did not impose and that would show an error. The spin from the Komar flux must agree with the spin read from the
field on the axis. The matter must be isotropic, since $p_y-p_\phi$ enters no equation, and $\mathcal C$ and
$\Omega_{\rm m}$ must be uniform at every node and not only in their projection on $P_0,\dots,P_{2K}$. Both hold to the
accuracy of the grid (Appendix~\ref{app:convergence}). The Komar relations~\eqref{eq:komar} must hold, and so must the
first law~\eqref{eq:firstlaw}, which we test by differentiating $M$, $J$ and $S$ numerically along the family and which
holds to a relative $10^{-7}$ (Appendix~\ref{app:firstlaw}). The Smarr relation~\eqref{eq:smarr} is not a separate test,
because it follows from the Komar relations once Tolman's law and rigid rotation hold. Between the nodes we check the vacuum
equations, the curvature and the absence of closed timelike curves. On every solution from $\chi=0.02$ to $0.999$ the metric is Lorentzian and finite
down to the shell, the axis is regular, and the lapse has its minimum on the equator of the shell and is positive there.
The curvature of the exterior is finite, largest at the shell, and grows as the extremal limit is approached. With the tides switched off the solver reproduces the earlier code for the
shell of Appendix~\ref{app:pure}.

\subsection{The AdS interior}
\label{app:bubble}

For the AdS interior of Sec.~\ref{sec:bubble} we set the AdS length to one, so that $R_{ab}=-3g_{ab}$. We use a radial coordinate
$\varrho\in[0,\pi/2)$ that runs from the center to the conformal boundary, and write the metric of the AdS interior as
\begin{align}
  ds^2= & \ \frac{1}{\cos^2\!\varrho}\Big[-e^{2\bar T}(1+b_1)\,dt^2+(1+b_2)\,d\varrho^2\nonumber \\
    & +2\sin\varrho\,b_3\,d\varrho\,d\Theta+\sin^2\!\varrho\,(1+b_4)\,d\Theta^2\nonumber \\
    & +\sin^2\!\varrho\,\sin^2\!\Theta\,\big(1+b_4+b_5\sin^2\!\Theta\big)\nonumber \\
  & \ \ \times\big(d\phi+[\bar W+b_6]\,dt\big)^2\Big],
  \label{eq:bubblemetric}
\end{align}
with six unknown functions $b_i(\varrho,\Theta)$. This is the most general stationary, axisymmetric metric that we need.
We call $\hat N(\varrho,\Theta)\equiv e^{\bar T}\sqrt{1+b_1}$ the lapse of the rescaled metric. It is $1$ in pure AdS and
$e^{T}$ on the boundary. The functions $\bar T(\varrho,\Theta)$ and $\bar W(\varrho,\Theta)$ are fixed extensions of the
tides into the interior, smooth at the center: if $T=\sum_kc_kP_{2k}(\cos\Theta)$ on the boundary, we take
$\bar T=\sum_kc_k\sin^{2k}\!\varrho\,P_{2k}(\cos\Theta)$, and likewise for $\bar W$. Each term is smooth at the center,
because $\sin^{2k}\!\varrho\,P_{2k}(\cos\Theta)$ has the form $r^{2k}P_{2k}$ of a harmonic polynomial. The constants $\tA$ and $\Omega$ of
the boundary metric~\eqref{eq:hads} do not appear, because a constant rescaling of $t$ and a rigid rotation are changes of coordinates.
With all $b_i=0$ and no tides the metric~\eqref{eq:bubblemetric} is pure AdS, and the boundary data enter through the condition
that all $b_i$ vanish at $\varrho=\pi/2$, which puts the boundary metric in the conformal class~\eqref{eq:hads} with the
tides of the shell.
The shell solvers store the tides as functions of $y$, whereas the AdS interior needs them as
functions of $\cos\Theta=Y_A(y)$, which differs substantially from $y$ at high spin, so we re-expand both tides in
Legendre polynomials of $\cos\Theta$.

The Einstein equations do not determine the six functions $b_i$ as they stand, because a change of the coordinates
$(\varrho,\Theta)$ turns one solution into another. Following the Einstein--DeTurck
method~\cite{Headrick:2009pv}, we choose a background metric $\bar g$ and solve
\begin{equation}
  R_{ab}+3g_{ab}-\nabla_{(a}\xi_{b)}=0,\qquad \xi^a=g^{bc}\big(\Gamma^a_{bc}-\bar\Gamma^a_{bc}\big).
  \label{eq:sol-deturck}
\end{equation}
The added term makes the six equations an elliptic system, and a solution is an Einstein metric only if $\xi^a=0$, which we
check afterwards. For $\bar g$ we take the metric~\eqref{eq:bubblemetric} with all $b_i=0$, and the one boundary condition
imposed as an equation is $b_i=0$ at $\varrho=\pi/2$. Smoothness at the center, on the axis and across the equator is
built into the basis, Chebyshev series in $\varrho$ that are even under $\varrho\to-\varrho$ and series in $\cos2n\Theta$, or
$\sin2n\Theta$ for $b_3$, and the factor $\sin^2\!\Theta$ in front of $b_5$ prevents a conical defect on the axis. We
solve by Newton's method with the exact Jacobian, on $N_\varrho$ radial and $N_\Theta$ angular collocation nodes that avoid
the center, the axis and the equator. For large tides pure AdS is not close to the solution, so we impose the boundary
data $\lambda T$ and $\lambda W$ and raise $\lambda$ from $0$, which is global AdS, to $1$.

Along the continuation we record quantities that would each reveal a different way in which the construction could fail.
The largest value of $\xi_a\xi^a$ must tend to zero as the grid is refined, or the solution is not an Einstein metric. The
smallest value of $\hat N^2$ would vanish if a horizon formed. The largest Weyl
invariant $C_{abcd}C^{abcd}$ would diverge with the tidal curvature, and the smallest singular value of the Jacobian would
tend to zero at a turning point. None of them signals a failure at any spin (Appendix~\ref{app:convergence}). We test
the solver against the static $l=2$ tide of AdS, which is known in closed form to
linear order in its amplitude, and since the two solutions are in different gauges we compare the Weyl invariant, which
is quadratic in the tide and gauge independent at that order. Extrapolated to zero amplitude from five amplitudes, the ratio
of the numerical to the analytic invariant converges to one everywhere inside as the grid is refined.

\subsection{Observables}
\label{app:sol-obs}

We read the mass from the falloff of $\nu$ and the angular momentum from the Komar flux. The Geroch--Hansen moments follow
from the Ernst potential on the axis: with $\zE=\sum_km_kz^{-k-1}$ there, they are polynomials in the
$m_k$~\cite{Fodor:1989aa}. The series solver gives the $m_k$ order by order, while in the nonperturbative solver we reconstruct
$\zE$ on the axis from $\nu$ and $\omega$ and fit a ratio of polynomials in $1/z$, because the high coefficients of a plain
power series are very sensitive to small errors in the field. This extraction is accurate well beyond what we need for the
moments we quote, up to $M_4$: applied to exact Kerr it reproduces $M_2$ and $J_3$ to $10^{-9}$ and $M_4$ to $10^{-7}$.
On the numerical field the error comes instead from the field itself, and it appears as the small offset between the two
solvers at low spin (Appendix~\ref{app:convergence}).

The images of Sec.~\ref{sec:images} and the spectra of Sec.~\ref{sec:spectra} use the nonperturbative exterior as it is,
with no fit to an analytic metric. We integrate null geodesics backward from a distant camera as a Hamiltonian system, with
the derivatives of the metric from automatic differentiation of the spectral interpolant, and a ray ends when it escapes
or reaches the shell, which absorbs it. The disk spectra are those of a thin disk~\cite{Novikov:1973kta,Page:1974he} in
the computed metric, with its inner edge at the ISCO. A line profile is a histogram of the redshifts of the rays that
hit the disk. We spread the weight of each ray over the three nearest redshift bins, with quadratic weights, so that the
profile changes smoothly as the sharp blue edge of the line moves across the bins, and we compute it on a screen of
$640\times384$ rays, four times as fine in each direction as for the continuum, against Kerr profiles at $100$ spins
spaced by at most $0.02$. The line fits in Fig.~\ref{fig:fit27} are accurate to about $0.001$ above $\chi=0.65$ and to
about $0.003$ below: this is how much the spin changes on a screen of $320\times192$ rays, and on the finer screen
shifting the bins moves it by at most $0.0003$. Below $\chi\approx0.24$ the offset of the line spin is no larger than
this accuracy. The continuum, an integral over the whole disk, agrees between screens of $160\times96$ and
$320\times192$ rays to $5\times10^{-4}$ in spin.
The same code traces Kerr, on whose closed-form critical curve we
validated it, and produces the Kerr spectra used for comparison.

\subsection{The energy of the matter}
\label{app:sol-emat}

The energy $E$ of the Komar relations~\eqref{eq:komar} is measured at infinity, and for the static shell it is $M/2$. The
matter also has a local energy, measured on the shell itself, which Sec.~\ref{sec:matter} compares with its static value
$3M/2$. The traceless matter is the quasilocal stress of the exterior with the reference subtracted (Sec.~\ref{sec:matter}), so
its energy is a quasilocal energy: on the cut $t=0$ of the shell,
\begin{equation}
  E_{\rm mat}=E_{\rm WY}-m_{\rm ST} .
\end{equation}
Here $E_{\rm WY}$ is the Wang--Yau energy functional~\cite{Wang:2008jy,Wang:2008cmp,Liu:2003bx,Chen:2013lza}, which
compares the mean curvature of a closed surface with that of its isometric embedding in Minkowski space, taken at its
critical point of vanishing time function. It equals the Wang--Yau quasilocal energy if this critical point is the
minimizer, which we have not shown. For the shell it is $\frac1{8\pi}\oint(\mathcal H_0-\mathcal H_{\rm out})\,dA$,
with $\mathcal H_{\rm out}$ the mean curvature of the cut in the exterior and $\mathcal H_0$ that of its isometric
embedding in flat $\mathbb R^3$. The term $m_{\rm ST}\ge0$ is the Shi--Tam mass~\cite{Shi:2002} of the tidal
reference, a measure of how much the tides deform it. For the static shell $m_{\rm ST}=0$, and the energy of the matter
is $4\pi R^2\varepsilon=3M/2$ by the static stress~\eqref{eq:staticstress}. Along the rotating family the subtraction
is small, and the energy of the matter stays within one percent of its static value up to $\chi=0.95$
($E_{\rm mat}=1.513M$ there). The Shi--Tam mass grows as $\chi^4$ at small spin and reaches $8.2\times10^{-2}M$ at
$\chi=0.95$.

\section{Convergence and the approach to the extremal limit}
\label{app:convergence}

\begin{figure*}[t]
  \includegraphics[width=\textwidth]{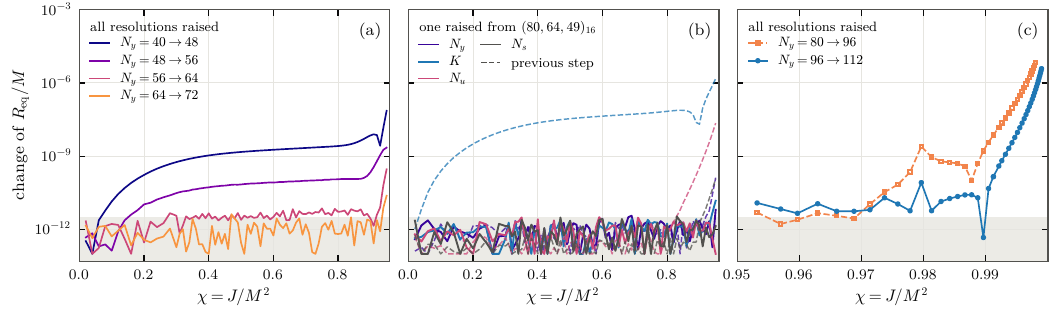}
  \caption{Change of the equatorial circumference under grid refinement. Grids are labelled $(N_s,N_y,N_u)_K$, and in the legends each refinement by its $N_y$. (a) All four resolutions raised together: $(64,40,29)_{10}\to(72,48,31)_{12}\to(80,56,33)_{14}\to(96,64,49)_{16}$, and $(80,64,49)_{16}\to(96,72,57)_{18}$. (b) One resolution raised at a time from $(80,64,49)_{16}$ (solid) and the previous refinement of the same resolution, starting from coarser grids listed in the companion data (dashed). (c) Above $\chi=0.95$: from $(64,80,51)_{26}$ to $(72,96,61)_{30}$ (dashed, up to $\chi=0.998$, where the coarser grid is still clean) and from $(72,96,61)_{30}$ to $(80,112,71)_{34}$ (solid). Grey band: rounding level.}
  \label{fig:conv}
\end{figure*}

\begin{figure}[t]
  \includegraphics[width=\columnwidth]{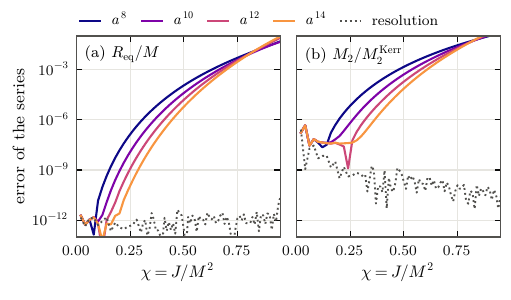}
  \caption{Series at orders $8$--$14$ minus the nonperturbative solution on $(96,72,57)_{18}$, for (a) the equatorial circumference and (b) $M_2/M_2^\Kerr$. Dotted: change of the nonperturbative value from $(80,64,49)_{16}$.}
  \label{fig:pertconv}
\end{figure}

A discrete solution of a continuous equation can be trusted when it solves its own discrete equations, with every
residual below a stated tolerance, and when it approaches a limit as the grid is refined in the way the method predicts,
which for a spectral method and smooth fields means exponentially, down to the rounding level. The first condition alone is
not enough, because a coarse grid solves its own equations as well as a fine one does. When both hold, we take the change
under refinement as the remaining error.

Our nonperturbative solutions meet both conditions. Newton's method stops only when the residuals are below $10^{-11}$
or have stalled at round-off (Appendix~\ref{app:sol-np}), and, as we show below, the solutions converge exponentially in
every resolution. The equatorial circumference, which we use as the measure, is converged to the rounding level (about
$3\times10^{-12}$ in $R_{\rm eq}/M$) up to $\chi\approx0.93$ and to $10^{-11}$ at $\chi=0.95$. Toward the extremal limit
the change under the last refinement grows but stays below $10^{-5}$ (it is $4\times10^{-6}$ at the last solution).

\subsection{Up to $\chi=0.95$}

We label a grid $(N_s,N_y,N_u)_K$ by its radial resolution outside the shell, its angular resolution, the radial
resolution of the reference and its number $K$ of tide modes. When all four are raised together, each step of eight
angular points lowers the change of the equatorial circumference by a factor of about twenty, until the change reaches the
rounding level (Fig.~\ref{fig:conv}a). Measured against the finest grid, the errors of the coarser grids fall by five
orders of magnitude and follow an exponential in $N_y$ much more closely than a power law (companion data), as a spectral
method should. To find out which resolution limits the error, we raise one at a time from $(80,64,49)_{16}$
(Fig.~\ref{fig:conv}b). Each reaches the rounding level, the tide modes last, so at these spins nearly all of the remaining
error comes from cutting the expansion of the tides~\eqref{eq:sol-tides} at $K$ modes. All results up to $\chi=0.95$ use the finest grid, $(96,72,57)_{18}$.

\subsection{Toward the extremal limit}

\begin{figure}[t]
  \includegraphics[width=\columnwidth]{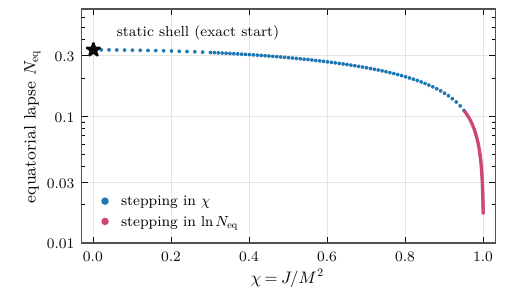}
  \caption{The computed family in the plane of spin and equatorial lapse. Each dot is a converged solution, from the static
    shell (star), stepped in $\chi$ (blue) and then in $\ln N_{\rm eq}$ (red).}
  \label{fig:continuation}
\end{figure}

The family is one continuous curve from the static shell (Fig.~\ref{fig:continuation}), stepped as described in
Appendix~\ref{app:sol-np}. Along it the spin rises monotonically as the equatorial lapse falls and approaches $1$ only as
the lapse goes to zero, so the curve has no turning point.

Near the extremal limit we use the isotropy of the matter as our test of resolution. As the lapse on the shell falls, Tolman's law concentrates
the matter on the equator, and the fields there vary on ever shorter scales. Equilibrium makes the matter isotropic exactly
(Sec.~\ref{sec:matter}), but the solver imposes Tolman's law only up to a finite Legendre degree. On a grid that is too
coarse, $p_y-p_\phi$ therefore develops an oscillation from node to node while every imposed equation is still satisfied,
and this is the first error to appear. We call a solution clean when $p_y-p_\phi$ shows no such oscillation. On the grids
we use, $p_y$ and $p_\phi$ equal $\varepsilon/2$ to within $3\times10^{-4}\,\varepsilon$ on the equator, where the
anisotropy is largest, for every solution up to $\chi=0.999$.

Refining one resolution at a time does not remove the oscillation, because the resolutions are coupled. Tolman's law is
imposed only up to the Legendre degree $2K$, which the angular grid resolves only if $N_y$ grows with $K$, and tides of
higher degree need more radial points in the reference, so $N_u$ must grow as well. Above $\chi=0.95$ we therefore computed
the family on three grids refined in this way, at the same values of the equatorial lapse (Fig.~\ref{fig:conv}c). Each
refinement reduces the change by a large factor, but by less as the extremal limit is approached (about $50$ at
$\chi=0.991$ and $13$ at $\chi=0.998$), because the structure at the equator steepens faster than the grid can follow it.
Above $\chi=0.95$ the figures and Table~\ref{tab:family} use the finest grid. The last solution on which the two finer
grids are both clean has $\chi=0.99897$, and this is the solution that we call $\chi=0.999$ throughout the paper. Closer
to the limit, resolving the steepening structure at the equator would need all resolutions raised together, at a cost
that grows quickly, and a grid adapted to the equator would be the better tool.

The ray-traced images and the disk spectra were computed on earlier, coarser solutions. Recomputed on the final solutions,
the critical curve changes by less than $2\times10^{-5}$ of its size, and the misfit of the best Kerr curve in
Fig.~\ref{fig:vlbi} is the same to three digits, so the coarser solutions are accurate enough for those figures.

\subsection{Series against nonperturbative solution}

The series solution is approximated in a different way. Its exterior is exact and its junction conditions hold to $50$
digits (Appendix~\ref{app:sol-series}), so its only approximation is the truncation of the series in $\chi$. The two
solvers share only the formulation of Sec.~\ref{sec:setup}, with different variables, different representations of the
shell and different ways of imposing the conditions on it, and no code. Their approximations are independent of each
other, so their agreement tests both of them. We compare quantities that do not depend on coordinates, namely the
circumferences of the shell, the lapse on it and the multipole moments, at equal spin and in units of the mass.

At small spin the two solvers agree to the rounding level in the geometry of the shell. In the multipole ratios they agree
to a few parts in $10^{8}$ at every order of the series (Fig.~\ref{fig:pertconv}b), and we take this floor as the accuracy
with which we extract the moments from the numerical field. At higher spin the difference is the truncation error of the
series. Its partial sums converge more and more slowly as the spin grows: at $\chi=0.7$ the fourteenth-order sum is still
off by $10^{-3}$ in the circumference, and near $\chi=0.8$ adding orders no longer helps (Fig.~\ref{fig:pertconv}a). For
the multipole ratios, whose coefficients alternate in sign and grow, the Pad\'e sums of Appendix~\ref{app:sol-series}
agree with the nonperturbative values up to about $\chi=0.7$ [Fig.~\ref{fig:multipoles}(a)]. We therefore quote
nonperturbative values at every nonzero spin and use the series for its closed-form coefficients and as an independent
check.

\subsection{The AdS interior}

\begin{figure}[t]
  \includegraphics[width=\columnwidth]{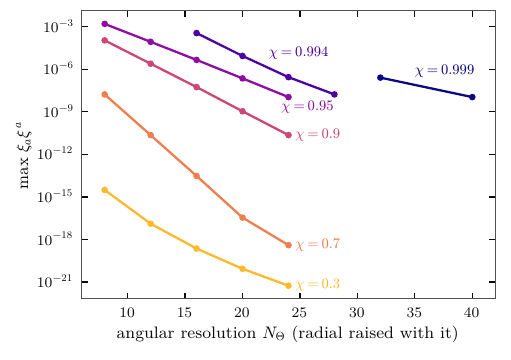}
  \caption{Largest squared DeTurck vector in the AdS interior against the angular resolution, with the radial resolution raised together with it, at six spins. At $\chi=0.999$ both tides are included; at the other spins only $T$, since adding $W$ leaves $\xi_a\xi^a$ unchanged on every grid where we ran both.}
  \label{fig:bubbleconv}
\end{figure}

For the AdS interior the question is whether the solution of the DeTurck equations is an Einstein metric, and the measure
of this is the DeTurck vector, which must vanish. We raise the radial and angular resolutions together, using the boundary
data of the final shell solutions, and at every spin the largest $\xi_a\xi^a$ falls exponentially, which appears as a
straight line in Fig.~\ref{fig:bubbleconv}, while the largest Weyl invariant converges along with it. At $\chi=0.999$, the
highest spin, we solved on two grids only, so this spin does not test the rate. Between them the largest $\xi_a\xi^a$
falls from $3\times10^{-7}$ to $1\times10^{-8}$, and the largest Weyl invariant changes by one part in $10^4$. The rate slows as
the spin grows, because the boundary lapse varies more and more between equator and pole, and near the extremal limit the
radial resolution must grow faster than the angular one. At every spin the AdS interior stays regular: its lapse never
vanishes, and the smallest singular value of the Jacobian changes smoothly along the continuation in the amplitude of the boundary
data, with no dip that
would signal a turning point.

\section{Slow rotation in closed form}
\label{app:slow}

At second order in the spin the whole problem of Sec.~\ref{sec:problem} can be solved in closed form. We use the closed
form to test the formulation independently of both solvers, and to show in the simplest setting how the tide of the AdS
interior moves the quadrupole and how Tolman's law fixes the tide. Its exterior also tells us, for any slowly rotating
compact object, how a quadrupole that differs from Kerr's moves orbits and images (Appendix~\ref{app:ht}). We keep the mass
$M$ and the angular momentum $J$ explicit, so that every expansion is in $J^2/M^4=\chi^2$, and we write
$P_2(\cos\theta)=(3\cos^2\theta-1)/2$. In the closed form the only transcendental number is $\ln3$, which enters through
$\operatorname{artanh}(1/x)=\ln3$ at the static shell, $x=r/M-1=5/4$. The results of the first three subsections are exact
at their order, and we checked each step with computer algebra. The code for them and for the ray tracing of
Appendix~\ref{app:ht} is available in our repository~\cite{Danielsson:2026code}.

\subsection{First order in spin}

At first order in $J$ the exterior is the Lense--Thirring metric, with frame dragging $\omega=2J/r^3$, and the
shell stays at $r=9M/4$. A tide enters the boundary metric~\eqref{eq:hads} only at higher order: the mass-type tide $T$ is
even in $J$ and starts at $J^2$, while the current-type tide $W$ is odd, and its lowest admissible harmonic has $l=3$, which
the junction first sources at $J^3$. At first order the frames on the shell therefore rotate rigidly, at
$\omega=2J/R^3=128J/(729M^3)$.

The rotation of the matter then follows from the angular momentum alone, because the AdS interior carries none and the
Komar integrals~\eqref{eq:komar} assign all of it to the matter. Its static energy density is $\varepsilon=2/(27\pi M)$,
from the static stress~\eqref{eq:staticstress} at $R=9M/4$,
and its pressure is $p=\varepsilon/2$. A momentum density $j_0\sin\Theta$, measured by the zero-angular-momentum observers
on the shell, carries the angular momentum $J=8\pi j_0R^3/3$, so that $j_0=3J/(8\pi R^3)$ and the matter moves relative to
these observers with the velocity $v=j_0\sin\Theta/(\varepsilon+p)=(8/27)(J/M^2)\sin\Theta$. With the lapse $N=1/3$ its
angular velocity seen from infinity is
\begin{equation}
  \OmL=\omega+\frac{vN}{R\sin\Theta}=\omega+\frac{32J}{729M^3}=\frac54\,\omega=\frac{160J}{729M^3} .
  \label{eq:thm-OmL1}
\end{equation}
The factor $\sin\Theta$ cancels, so at this order the matter rotates rigidly whatever the AdS interior does, and rigid
rotation, the second condition of equilibrium~\eqref{eq:thermalconds}, holds identically. To carry all the angular
momentum the matter must move relative to the local frames, and it goes around a quarter faster than they do.

\subsection{Second order in spin}

At second order the exterior is the Hartle--Thorne metric~\cite{Hartle:1967he,Hartle:1968si},
\begin{align}
  ds^2= & -f(r)\,\big[1+2h(r,\theta)\big]\,dt^2+\Big[1+\frac{2m(r,\theta)}{r-2M}\Big]\frac{dr^2}{f(r)}\nonumber  \\
  & +r^2\big[1+2k(r,\theta)\big]\big[d\theta^2+\sin^2\theta\,\big(d\phi-\omega(r)\,dt\big)^2\big]\nonumber \\
  & +O\Big(\frac{J^3}{M^6}\Big),
  \label{eq:thm-ht}
\end{align}
with $f(r)=1-2M/r$ and $\omega(r)=2J/r^3$. In this appendix only, $h$, $m$ and $k$ denote the Hartle--Thorne functions and
not the induced metric or the AdS scale. They are $h=h_0(r)+h_2(r)P_2(\cos\theta)$, $m=m_0(r)+m_2(r)P_2(\cos\theta)$ and
$k=k_2(r)P_2(\cos\theta)$, with $h_0(r)=J^2/[r^3(r-2M)]$, $m_0(r)=-J^2/r^3$ and
\begin{align}
  h_2(r) & =J^2\Big(\frac1{Mr^3}+\frac1{r^4}\Big)+\gamma\,\frac{J^2}{M^4}\,Q_2^2(x),\nonumber \\
  k_2(r) & =-J^2\Big(\frac1{Mr^3}+\frac2{r^4}\Big)\nonumber \\
  & \quad+\gamma\,\frac{J^2}{M^4}\Big[\frac{2M\,Q_2^1(x)}{\sqrt{r(r-2M)}}-Q_2^2(x)\Big],\nonumber \\
  m_2(r) & =(r-2M)\Big(\frac{6J^2}{r^4}-h_2(r)\Big).
  \label{eq:thm-htfunctions}
\end{align}
Here $x=r/M-1$, and $Q_2^1(x)=\sqrt{x^2-1}\,\big[(3x^2-2)/(x^2-1)-3x\operatorname{artanh}(1/x)\big]$ and
$Q_2^2(x)=3(x^2-1)\operatorname{artanh}(1/x)-(3x^3-5x)/(x^2-1)$ are associated Legendre functions of the second kind. The
constant $\gamma$, together with $M$ and $J$, fixes the exterior completely at this order. With $\gamma=0$ the metric is
the Kerr metric to second order in $J$, and the terms in $\gamma$ are the only addition allowed at this order: a static
quadrupolar deformation of Schwarzschild that decays at infinity, like the field outside a slightly flattened static star.
The vacuum equations leave $\gamma$ free, so it is fixed by
the object, and it sets the quadrupole of the object,
\begin{equation}
  \frac{M_2}{M_2^\Kerr}=1+\frac85\,\gamma ,
  \label{eq:thm-M2K}
\end{equation}
so that $\gamma>0$ means a quadrupole above Kerr's. Below we find $\gamma\simeq0.104$ for the black shell and
$\gamma\simeq-0.142$ for the pure-AdS shell of Appendix~\ref{app:pure}.

To locate the shell in this exterior we place it at $r_{\rm s}(\theta)=9M/4+\delta_0+\delta_2P_2(\cos\theta)$, with
constants $\delta_0$ and $\delta_2$ of order $J^2/M^3$. On the shell the lapse is $N^2=f(1+2h)$, and the spatial
two-metric is $r^2(1+2k)\,d\Omega^2$, which is round up to a conformal factor, with the slope of the shell entering only at
fourth order. Comparing with the boundary metric~\eqref{eq:hads} gives $\Theta=\theta$ and $R^2=r^2(1+2k)$, and the lapse relation
$N=\tA R\,e^{T}$ of Eq.~\eqref{eq:NRT} becomes the first condition below. At this order the tide is a single harmonic,
\begin{equation}
  T=\tau\,P_2(\cos\Theta),\qquad \tau=O(J^2/M^4),
\end{equation}
because its constant part is absorbed in $\tA$.

The reference is flat space with a tide (Sec.~\ref{sec:ref}). To this order it is the static Weyl metric
\begin{gather}
  ds^2_{\rm ref}=-e^{2U}d\tilde t^2+e^{-2U}\big(d\tilde r^2+\tilde r^2d\Omega^2\big),\nonumber \\
  U(\tilde r,\tilde\theta)=u_2\,\frac{\tilde r^2}{M^2}\,P_2(\cos\tilde\theta),
  \label{eq:thm-ref}
\end{gather}
with the growing quadrupolar harmonic $U$ of constant amplitude $u_2=O(J^2/M^4)$, while the second metric function of a
Weyl solution is quadratic in $U$ and drops out at this order. We glue the reference along $\tilde t=Bt$ and
$\tilde\phi=\phi+\omega t$, with the shell at $\tilde r=9M/4+s_0+s_2P_2$.

Conditions \eqref{eq:eqi}--\eqref{eq:eqiii} of Sec.~\ref{sec:problem} then become four scalar equations at each point of the
shell,
\begin{gather}
  r^2(1+2k)\,\tA^2e^{2T}=N^2,\qquad B^2e^{2U}=N^2,\nonumber \\
  e^{-2U}\tilde r^2=r^2(1+2k),\qquad K_{\rm out}=K_{\rm ref}.
  \label{eq:thm-conditions}
\end{gather}
The first equation is condition (i) with the tide. The second and third are condition (ii), for the lapse and for the
two-metric, and the fourth is tracelessness. The tide of the AdS interior appears only in the first equation, while the
other three involve the exterior and the reference alone and are those of the pure-AdS shell (Appendix~\ref{app:pure}).

The monopole parts of Eqs.~\eqref{eq:thm-conditions} fix $\delta_0$, $s_0$, $\tA$ and $B$, and the tide does not enter them:
\begin{align}
  \delta_0 & =s_0=-\frac{32}{81}\frac{J^2}{M^3},\qquad \tA=\frac4{27M}\Big(1-\frac{128}{729}\frac{J^2}{M^4}\Big),\nonumber \\
  B & =\frac13\Big(1-\frac{256}{729}\frac{J^2}{M^4}\Big),\qquad \frac{\mathcal A}{4\pi M^2}=\frac{81}{16}-\frac{16}{9}\frac{J^2}{M^4} ,
  \label{eq:thm-monopole}
\end{align}
where $\mathcal A$ is the area of the shell. The $P_2$ parts are four linear equations for $\delta_2$, $\gamma$, $s_2$ and
$u_2$, in which $\tau$ acts as a source. We solve them one after another: the first gives $\delta_2$ in terms of $\gamma$
and $\tau$, the second gives $u_2$, the third gives $s_2$, and tracelessness leaves a single equation for $\gamma$, whose
coefficient is $\mathcal D/27$, with
\begin{equation}
  \mathcal D\equiv573\ln3-548\simeq81.5 ,
\end{equation}
which is the only transcendental denominator of the problem. The solution is
\begin{align}
  \gamma\,\frac{J^2}{M^4} & =-\frac{2816}{243\,\mathcal D}\,\frac{J^2}{M^4}+\frac{32}{\mathcal D}\,\tau,\nonumber \\
  u_2 & =-\frac{256\,(111\ln3-460)}{59049\,\mathcal D}\,\frac{J^2}{M^4}+\frac{32\,(59\ln3-60)}{27\,\mathcal D}\,\tau\nonumber \\
  & \simeq0.0180\,\frac{J^2}{M^4}+0.0701\,\tau,\nonumber \\
  \frac{\delta_2}{M} & \simeq0.184\,\frac{J^2}{M^4}+\frac{5\,(135\ln3-172)}{4\,\mathcal D}\,\tau,\nonumber \\
  \frac{s_2}{M} & \simeq0.410\,\frac{J^2}{M^4}+\frac{9\,(135\ln3-172)}{4\,\mathcal D}\,\tau .
  \label{eq:thm-solution}
\end{align}
Inserting $\gamma$ into the quadrupole~\eqref{eq:thm-M2K} gives the relation~\eqref{eq:M2tau} between quadrupole and
tide that we use in the main text, with $\chi^2=J^2/M^4$. Without a tide the quadrupole is $0.7725$ of Kerr's. A positive
$\tau$ makes the clocks on the equator run slower relative to those at the poles than the conformal factor alone would,
and it raises the quadrupole. The same tide reshapes the shell and its reference. Since $135\ln3-172<0$, it lowers
$\delta_2$, so that the shell moves outward on the equator relative to the poles, and it raises $u_2$, the tide of the
reference. The area and the other monopole quantities~\eqref{eq:thm-monopole} do not depend on $\tau$ at this order.

\subsection{Tolman's law fixes the tide}

For any $\tau$ the junction is now solved, and with it the stress of the matter, the matter part of the split~\eqref{eq:split}, so the remaining
question is which $\tau$ puts the matter in equilibrium. For radiation in two dimensions
$\mathcal T\propto\varepsilon^{1/3}$, and the redshift factor of the rest frame is $N_{\rm m}=N(1-v^2/2)$ to this order, so
that up to a constant
\begin{equation}
  \ln(\mathcal TN_{\rm m})=\tfrac13\ln\varepsilon+\ln N-\tfrac12v^2 .
  \label{eq:thm-tolmancomb}
\end{equation}
Each term is a constant plus a multiple of $P_2$, so Tolman's law reduces to a single equation: the redshifted
temperature must be the same on the equator as at the poles. Writing $\Delta$ for the value on the equator minus the value
at the pole, the three terms contribute
\begin{align}
  \tfrac13\Delta\ln\varepsilon & \simeq-0.0016\,\frac{J^2}{M^4}+0.823\,\tau,\nonumber \\
  \Delta\ln N & =-\frac32\cdot\frac{81}{16}u_2\simeq-0.137\,\frac{J^2}{M^4}-0.532\,\tau,\nonumber \\
  -\tfrac12\Delta v^2 & =-\frac{32}{729}\,\frac{J^2}{M^4} .
  \label{eq:thm-pieces}
\end{align}
The second line follows from the second of Eqs.~\eqref{eq:thm-conditions}, because the quadrupole of the lapse on the shell
is the tide of the reference there, $81u_2/16$. The sum is
\begin{align}
  \Delta\ln(\mathcal TN_{\rm m}) & =\frac{32\,(111\ln3-460)}{729\,\mathcal D}\,\frac{J^2}{M^4}-\frac{135\ln3-172}{\mathcal D}\,\tau\nonumber \\
  & \simeq-0.182\,\frac{J^2}{M^4}+0.291\,\tau .
  \label{eq:thm-tolmanvar}
\end{align}
Without a tide the redshifted temperature is therefore too low on the equator. The tide of the reference slows the clocks
there, the motion of the matter slows its own clocks further, and the energy density hardly changes. The tide of the AdS
interior acts mainly through the energy density: it moves matter toward the equator, and this outweighs the extra slowing
of the clocks that comes with it. Setting this sum to zero gives the tide of equilibrium~\eqref{eq:tauT} used in the main
text,
\begin{equation}
  \tau=\frac{32\,(111\ln3-460)}{729\,(135\ln3-172)}\,\frac{J^2}{M^4}\simeq0.6265\,\frac{J^2}{M^4} ,
\end{equation}
and with it $M_2/M_2^\Kerr\simeq1.1660$ and $u_2\simeq0.0619\,J^2/M^4$. The tide that equilibrium requires is large compared
with the tide that the shell forces on its reference when the AdS interior has none: at $\tau=0$ the reference tide on the
shell is $81u_2/16\simeq0.091\,J^2/M^4$, about a seventh of $\tau$, and it has the same sense. Kerr's quadrupole would need
$\tau\simeq0.362\,J^2/M^4$, a little more than half the tide that Tolman's law selects, and nothing in the junction singles
out that value.

The anisotropy of the matter is not an independent quantity at this order. On the equator the algebra gives
\begin{equation}
  \frac{p_y-p_\phi}{\varepsilon}=-\frac32\,\Delta\ln(\mathcal TN_{\rm m})
  \label{eq:thm-aniso}
\end{equation}
for every $\tau$, and away from the equator the anisotropy falls off as $\sin^2\Theta$, so it is proportional to the
violation of Tolman's law. Without a tide the matter is anisotropic ($0.273\,J^2/M^4$ on the equator), and at the tide
that satisfies Tolman's law the anisotropy vanishes identically, as the general argument of Sec.~\ref{sec:matter} requires.
Together with the rigid rotation~\eqref{eq:thm-OmL1}, this makes the matter a perfect fluid in equilibrium through order
$J^2$, with one free amplitude, $\tau$, fixed by one condition.

\begin{figure}[t]
  \includegraphics[width=\columnwidth]{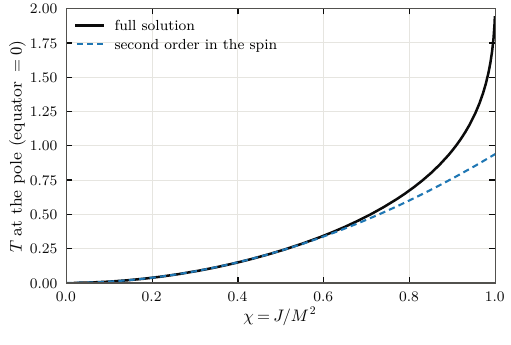}
  \caption{Mass-type tide at the pole ($T=0$ on the equator): full solution (solid) and second order, $3\tau/2$ of Eq.~\eqref{eq:tauT} (dashed).}
  \label{fig:tides-pole}
\end{figure}

The series solver of Appendix~\ref{app:solvers} reproduces $\gamma$, $u_2$ and $\tau$ at its second order to its
working precision, so the closed form and the series test each other. The nonperturbative solver tests the closed form at
finite spin. At the pole the full tide agrees with the closed form to about a percent up to $\chi\approx0.5$, and at higher
spin it grows faster, to about twice the closed form near the extremal limit (Fig.~\ref{fig:tides-pole}).

The same pattern continues at higher orders. At order $J^3$ the matter of a shell without current-type tides begins to
rotate differentially, and rigid rotation fixes the $l=3$ part of $W$, while at order $J^4$ Tolman's law fixes the $l=4$
part of $T$, and so on. We know these orders only from the series, whose third and fourth orders give the leading ratios
of the next two moments (the row $\chi=0$ of Table~\ref{tab:family}), and we have not put them in closed form.

\subsection{What the quadrupole does to orbits and images}
\label{app:ht}

For any slowly rotating compact object, how a quadrupole that differs from Kerr's moves the orbits and the image follows
from the second-order exterior alone, because to second order in the spin every stationary, asymptotically flat vacuum
exterior is the Hartle--Thorne metric~\eqref{eq:thm-ht}. It differs from the Kerr metric with the same $M$ and $J$ only
by the terms in $\gamma$, whose amplitude is, by the quadrupole~\eqref{eq:thm-M2K}, the excess quadrupole
\begin{equation}
  \delta M_2\equiv M_2-M_2^\Kerr=-\frac85\,\gamma\,\frac{J^2}{M} .
  \label{eq:ht-dM2}
\end{equation}
In Weyl's prolate coordinates $(x,y)$, with $\rho=M\sqrt{(x^2-1)(1-y^2)}$, $z=Mxy$ and again $x=r/M-1$ on Schwarzschild,
the perturbation is the linearized Erez--Rosen solution~\cite{Erez:1959}, in which the potential $\psi=\ln(-g_{tt})/2$ of
the static part reads
\begin{equation}
  \psi=\frac12\ln\frac{x-1}{x+1}-\frac{15\,\delta M_2}{2M^3}\,P_2(y)\,Q_2(x),
  \label{eq:ht-erezrosen}
\end{equation}
with $Q_2$ the Legendre function of the second kind. For a slowly rotating object the changes in orbits and images relative to Kerr are therefore proportional to $\delta M_2$, with coefficients that are the same for a neutron star, a boson
star or a black shell.

We computed these coefficients from the metric in the equatorial plane. Circular orbits in that plane need only $g_{tt}$
and $g_{\phi\phi}$ there, and we differentiate the conditions for the light ring and for the marginally stable orbit with
respect to $\delta M_2$. In circumferential radii, and with $\eta=1-E_{\rm ISCO}$ the efficiency of a thin disk, we find
\begin{align}
  \delta R_{\rm LR}           & =-1.082\,\frac{\delta M_2}{M^2},  & \delta R_{\rm ISCO} & =-1.106\,\frac{\delta M_2}{M^2},\nonumber \\
  \delta(M\Omega_{\rm ISCO}) & =0.0164\,\frac{\delta M_2}{M^3}, & \delta\eta          & =0.0081\,\frac{\delta M_2}{M^3}.
  \label{eq:ht-response}
\end{align}
The direction of these shifts follows from the sign of the quadrupole. Kerr's quadrupole is $M_2^\Kerr=-J^2/M$, where the
negative sign means an oblate field. By a quadrupole above Kerr's we mean $M_2/M_2^\Kerr>1$, a more oblate field, for
which $\delta M_2<0$. An oblate field pulls harder in the equatorial plane than a spherical one, with an
extra force that falls off faster than the Newtonian force. Like the relativistic correction to the Newtonian force, this
extra pull makes circular orbits unstable further out, and it moves the light ring outward too. A quadrupole above Kerr's,
$\delta M_2<0$, adds to this pull and moves the light ring and the ISCO outward, whereas a quadrupole below Kerr's reduces it and moves them inward. Prograde and retrograde orbits shift alike, because the spin and $\delta M_2$ act
together only at order $J^3$.

The black shell has $\delta M_2=-0.166\,J^2/M$ (from the quadrupole--tide relation~\eqref{eq:M2tau} at the
tide~\eqref{eq:tauT}), so its light ring and ISCO lie $0.18\,J^2/M^3$ outside Kerr's, which accounts for the offset of the
prograde orbits in Sec.~\ref{sec:lightrings} at low spin. The pure-AdS shell has $\delta M_2=+0.2275\,J^2/M$ (by the
closed form~\eqref{eq:pure-M2closed}), and its orbits lie about $0.25\,J^2/M^3$ inside Kerr's
(Appendix~\ref{app:pure}). Since a Kerr black hole of given mass can move its prograde ISCO only by changing its spin, inward by
$4\sqrt{2/3}\,M$ per unit of spin at low spin, a Kerr analysis that matches the ISCO returns
\begin{equation}
  a_*-\frac J{M^2}\simeq-0.34\,\Big(\frac{M_2}{M_2^\Kerr}-1\Big)\frac{J^2}{M^4} ,
  \label{eq:ht-spin}
\end{equation}
which is too low a spin for the black shell and too high a spin for the pure-AdS shell. The full fits of disk spectra give
the same signs, a Kerr spin below the black shell's (Sec.~\ref{sec:contfits}) and above the pure-AdS shell's
(Appendix~\ref{app:pure}).

An excess quadrupole changes the critical curve with opposite signs seen from the equatorial plane and seen along the
axis. To find these changes we need rays that leave the equatorial plane, and we traced them through the
metric~\eqref{eq:ht-erezrosen} at small positive and negative $\delta M_2$. For an observer at inclination $i$, the point of the
critical curve at screen angle $\alpha$, measured from the direction of the equator, moves by
$\delta b=D(i,\alpha)\,\delta M_2/M^2$. Seen edge-on, the side of the equator has $D=-0.825$, which is the shift of the
equatorial light ring~\eqref{eq:ht-response} seen from infinity. Seen face-on, $D=+0.296$ has the opposite sign, because the photon
orbits that form the face-on ring pass over the poles, where $P_2$ has the sign opposite to the one it has on the equator. A quadrupole above Kerr's therefore enlarges the ring seen from the equatorial plane and
shrinks the ring seen along the axis, and a quadrupole below Kerr's does the reverse. A rough rule, which averages $P_2$ over
the photon orbit that forms each point of the curve, gives $D\approx1.65\,(1/4-(3/4)\cos^2\alpha\sin^2i)$. This rule is
exact on the equator and good to a few percent for orbits near the equatorial plane, but it overestimates the face-on shift
($0.41$ against $0.296$).

The ray-traced images of the two shells agree with these estimates. At $\chi=0.45$ the mean diameter of the critical curve of
the black shell is $0.13\%$ smaller than Kerr's at $i=17^\circ$ and $0.08\%$ larger at $80^\circ$, while the pure-AdS shell
shows the opposite changes, $0.22\%$ larger and $0.14\%$ smaller. The rule, evaluated with the quadrupoles of the two shells at this spin, reproduces
these numbers to within about $20\%$. A Kerr fit of the image of the black shell returns too low a mass (Sec.~\ref{sec:vlbi}) because the ring seen along the axis is smaller, and the fit
of the pure-AdS shell returns too high a one.

\section{The first law, the Smarr relation and the entropy extremum}
\label{app:firstlaw}

In this appendix we derive the statements of Sec.~\ref{sec:thermo}, taking the matter throughout to be classical radiation
with a fixed constant $a$ in $\varepsilon=a\mathcal T^3$. We work in the auxiliary spacetime of Sec.~\ref{sec:aux}, which consists
of the exterior with the reference glued inside it along the shell, and in which the matter $S^a{}_b$ on the shell is the
only source. We write $M$ and $J$ as integrals over the matter, find how $M$ changes between neighbouring solutions, and
rewrite that change at each point of the shell as heat and work, which gives the first law and the Smarr relation. From the
first law we then find that every shell in equilibrium is a stationary point of the entropy, and we show that it is a
maximum among tidal shapes but a minimum in the radial direction. The Killing vectors are $\xi=\partial_t$ and $\psi=\partial_\phi$, and integrals run over a section
$t=\text{const}$ of the shell.

\subsection{Komar relations}

For a stationary, axisymmetric and
asymptotically flat spacetime, the mass and the angular momentum are the Komar integrals of $\xi$ and $\psi$ over a sphere
at infinity. A Killing vector obeys $\nabla^b\nabla_b\xi_a=-R_{ab}\xi^b$, so Stokes' theorem turns each integral into an
integral of the Ricci tensor over a slice $\Sigma$ of constant $t$~\cite{Bardeen:1973gs}. Since the auxiliary spacetime is
regular everywhere and the reference closes it at the center, the slice has no inner boundary, and with Einstein's equations
we obtain
\begin{align}
  M & =\int_\Sigma\big(-2\,T^t{}_t+T^\mu{}_\mu\big)\sqrt{-g}\,d^3x,\nonumber \\
  J & =\int_\Sigma T^t{}_\phi\,\sqrt{-g}\,d^3x .
  \label{eq:thm-komarvol}
\end{align}
The exterior and the reference are vacua, so the only stress is that of the shell,
$T^\mu{}_\nu=\delta(\ell)\,S^a{}_b\,e^\mu_ae^b_\nu$, with $\ell$ the proper distance along the normal. In Gaussian normal
coordinates $\sqrt{-g}=\sh$ on the shell, and the integral over $\ell$ gives
\begin{align}
  M & =\int\big(-2S^t{}_t+S^a{}_a\big)\sh\,dy\,d\phi,\nonumber \\
  J & =\int S^t{}_\phi\,\sh\,dy\,d\phi .
  \label{eq:thm-komarshell}
\end{align}
Because the matter is traceless, the second term of $M$ vanishes and $M=2E$, which gives the Komar
relations~\eqref{eq:komar}. The factor of two arises because the Komar normalization weights the energy density and the
pressures as $\varepsilon+\sum p$, and tracelessness makes $\sum p=\varepsilon$. Matter with a trace would add
$\int S^a{}_a\sh$.
Since we assumed nothing about the tides, both relations hold for any AdS interior and not only for the black shell of the
main text. For a Kerr black hole the slice has a second boundary on the horizon, and the Komar integral there gives the term $2\mathcal T_{\rm H}S_{\rm BH}$ of its Smarr relation, while for the shell the corresponding term will come from the
matter.

\subsection{The variation of the mass and its local form}

The first law rests on a formula for the change of the mass between two neighbouring stationary, axisymmetric
solutions of the auxiliary problem, which may differ in spin or in their tides. For a
diffeomorphism-invariant theory the Hamiltonian method of Ref.~\cite{Iyer:1994ys} constructs from the Killing vector $\xi$
a two-form, $\delta Q_\xi-\xi\cdot\Theta$, the Iyer--Wald form, which is closed wherever the background and the
perturbation solve the vacuum equations, and whose integral over the sphere at infinity is $\delta M$. Because the reference
is regular, the same form can be integrated there over a sphere that shrinks to a point, so its integral over the inner
face of the shell vanishes. All of $\delta M$ therefore comes from the jump of the form across the shell, which is the
matter term of Refs.~\cite{Sorkin:1981wd,Iyer:1996ky}, with the surface stress in place of a bulk stress,
\begin{equation}
  \delta M=\delta E+\frac12\int S^{ab}\,\delta h_{ab}\,\sh\,dy\,d\phi ,
  \label{eq:thm-firstvar}
\end{equation}
which is the first variation~\eqref{eq:firstvar} of the main text. Here $\delta h_{ab}$ is the change of the induced metric at fixed coordinates
$(t,y,\phi)$ on the shell. How the points of the two shells are identified is a choice of gauge, but
the first variation~\eqref{eq:thm-firstvar} does not depend on it: the matter is conserved on the shell, $D_aS^{ab}=0$, so a relabelling
changes the second term by a total derivative and leaves $E$ unchanged. We do not write out the jump of the Iyer--Wald
form across a thin shell in more detail, and we test the first variation~\eqref{eq:thm-firstvar} numerically instead, with
variations of the spin and of four tide modes, each formed as the difference of two independently solved junctions. For
shells in equilibrium, pure-AdS shells and an arbitrarily deformed AdS interior, the two sides agree in every case to the
accuracy with which the grid resolves the matter.

To bring in the entropy we need a local identity. With $u=\xi_{\rm m}/N_{\rm m}$ the rest frame~\eqref{eq:restframe}, whose
angular velocity $\Omega_{\rm m}(y)$ may vary over the shell, we split the stress into a perfect fluid of
radiation and an anisotropic remainder,
\begin{equation}
  S^a{}_b=(\varepsilon+p)\,u^au_b+p\,\delta^a{}_b+\Pi^a{}_b,\qquad p=\tfrac12\varepsilon ,
  \label{eq:fluid}
\end{equation}
where $\Pi$ is traceless and orthogonal to $u$, with $\Pi^y{}_y=-\Pi^\phi{}_\phi=(p_y-p_\phi)/2$. We assign the entropy to
the perfect-fluid part, with $s=3\varepsilon/(2\mathcal T)$, and treat the two parts in turn.

We use the densities $e=-S^t{}_t\sh$ and $j=S^t{}_\phi\sh$ of Sec.~\ref{sec:firstlaw}. For the perfect fluid the
normalization $u^t(u_t+\Omega_{\rm m} u_\phi)=u^au_a=-1$ gives
\begin{equation}
  e-\Omega_{\rm m} j=\varepsilon\,\sh,\qquad j=(\varepsilon+p)\,u^tu_\phi\,\sh ,
  \label{eq:thm-eOmj}
\end{equation}
and hence $\delta e-\Omega_{\rm m}\,\delta j=\delta(\varepsilon\sh)+j\,\delta\Omega_{\rm m}$. The metric term is
\begin{equation}
  \tfrac12S^{ab}\delta h_{ab}\,\sh=\tfrac12(\varepsilon+p)\,u^au^b\delta h_{ab}\,\sh+p\,\delta\sh .
\end{equation}
The redshift factor $N_{\rm m}^2=-h_{ab}\xi_{\rm m}^a\xi_{\rm m}^b$ varies as
\begin{equation}
  \frac{\delta N_{\rm m}}{N_{\rm m}}=-\tfrac12u^au^b\delta h_{ab}-\frac{u_\phi}{N_{\rm m}}\,\delta\Omega_{\rm m} .
  \label{eq:thm-dN}
\end{equation}
With $\hat s=s\,\sh/N_{\rm m}$ and the thermodynamics of radiation, $\delta\varepsilon=\mathcal T\delta s$ and
$\varepsilon+p=\mathcal Ts$, the variation of the redshifted entropy density is
\begin{align}
  \mathcal TN_{\rm m}\,\delta\hat s= & \ \delta\varepsilon\,\sh+(\varepsilon+p)\,\delta\sh\nonumber \\
  & +(\varepsilon+p)\,\sh\Big[\tfrac12u^au^b\delta h_{ab}+\frac{u_\phi}{N_{\rm m}}\delta\Omega_{\rm m}\Big] .
  \label{eq:thm-TNdsigma}
\end{align}
By the perfect-fluid relations~\eqref{eq:thm-eOmj} the last term is $j\,\delta\Omega_{\rm m}$, and when we add the pieces every other term cancels:
\begin{equation}
  \delta e+\tfrac12S^{ab}\delta h_{ab}\,\sh=\mathcal TN_{\rm m}\,\delta\hat s+\Omega_{\rm m}\,\delta j
\end{equation}
for the perfect-fluid part, at every point of the shell. For the anisotropic part, $\Pi^a{}_bu^b=0$ gives
$\Pi^t{}_t+\Omega_{\rm m}\Pi^t{}_\phi=0$, so its contribution to $e-\Omega_{\rm m} j$ vanishes identically and its
contribution to $\delta e-\Omega_{\rm m}\delta j$ is $\Pi^t{}_\phi\sh\,\delta\Omega_{\rm m}$. Together with its metric term
we find
\begin{align}
  \delta e+\tfrac12S^{ab}\delta h_{ab}\sh= & \ \mathcal TN_{\rm m}\,\delta\hat s+\Omega_{\rm m}\,\delta j\nonumber \\
  +\Big[\,\Pi^t{}_\phi\sh\,\delta\Omega_{\rm m} & +\tfrac12\Pi^{ab}\delta h_{ab}\sh\,\Big]
  \label{eq:local}
\end{align}
at every point of the shell. This thin-shell form of the identity derived for perfect-fluid stars in
Ref.~\cite{Iyer:1996ky} is algebraic and exact, and it uses neither the field equations nor equilibrium. It says that a
change of energy and metric at a point of the shell is heat, $\mathcal TN_{\rm m}\delta\hat s$, plus rotational
work, $\Omega_{\rm m}\delta j$, plus the bracket, which is the work done by the anisotropy. The bracket contains the
anisotropy of the unperturbed shell multiplied by the variation, so it vanishes at first order around an isotropic shell,
even when the variation creates anisotropy.

\subsection{The first law and the Smarr relation}

When we integrate the local identity~\eqref{eq:local} over the shell and insert it into the first
variation~\eqref{eq:thm-firstvar}, we obtain, for any
configuration and any stationary variation,
\begin{align}
  \delta M= & \int\mathcal TN_{\rm m}\,\delta\hat s\,dy\,d\phi+\int\Omega_{\rm m}\,\delta j\,dy\,d\phi\nonumber \\
  & +\int\Big[\Pi^t{}_\phi\sh\,\delta\Omega_{\rm m}+\tfrac12\Pi^{ab}\delta h_{ab}\sh\Big]dy\,d\phi .
  \label{eq:thm-general}
\end{align}
If the matter is isotropic and satisfies the equilibrium conditions~\eqref{eq:thermalconds}, the bracket vanishes and the
constants $\Tinf$ and $\OmL$ come out of the integrals, which gives the first law~\eqref{eq:firstlaw}.

The brane and the AdS interior do no work, and the argument is the one that gave the first
variation~\eqref{eq:thm-firstvar}, now applied to the physical spacetime. There the stress on the shell is the total stress
of the junction condition~\eqref{eq:israel}, and the AdS interior lies inside. If the AdS interior is a regular vacuum, the
Iyer--Wald form is closed there as well, because the cosmological constant is not varied, and we obtain the same equation
with the total stress in place of the matter. Subtracting the two versions shows that brane and AdS interior together do no
work in any variation between stationary solutions, and the same argument applied to $\psi$ shows that the brane carries no
angular momentum. These corollaries need the AdS interior to exist, which Sec.~\ref{sec:bubble} establishes numerically,
whereas the first variation~\eqref{eq:thm-firstvar} holds without it.

Because the junction fixes the energy density of the matter but not its temperature, we write the temperature and the
entropy through two quantities that the junction does fix,
\begin{equation}
  \mathcal C\equiv\varepsilon(y)^{1/3}N_{\rm m}(y),\qquad
  \mathcal I\equiv\int_{-1}^{1}\!dy\int_0^{2\pi}\!d\phi\;u^t\sh\,\varepsilon^{2/3} ,
  \label{eq:CI}
\end{equation}
where $\mathcal C$ is a constant in equilibrium. With $\varepsilon=a\mathcal T^3$ and $s=3\varepsilon/(2\mathcal T)$ we
have $\Tinf=a^{-1/3}\mathcal C$ and $S=\tfrac32a^{1/3}\mathcal I$, and the first law becomes
$\delta M-\OmL\,\delta J=\tfrac32\,\mathcal C\,\delta\mathcal I$, a statement about the geometry alone. It is equivalent to
the first law~\eqref{eq:firstlaw} only if the two shells compared have the same $a$.

Unlike the first law, the Smarr relation can be derived without comparing neighbouring solutions. For a perfect fluid,
the relations~\eqref{eq:thm-eOmj} integrate to $E-\OmL J=\int\varepsilon\,\sh\,dy\,d\phi$ when $\Omega_{\rm m}(y)=\OmL$ is uniform.
Tolman's law gives $\Tinf\hat s=(\varepsilon+p)\sh=(3/2)\varepsilon\sh$, hence $\Tinf S=(3/2)(E-\OmL J)$. With $M=2E$ this
is the Smarr relation~\eqref{eq:smarr},
\begin{equation}
  M=\tfrac43\,\Tinf S+2\,\OmL J .
\end{equation}
The Smarr relation is an identity for each solution, and it holds whatever $a$ is. Tracelessness enters twice, in $M=2E$
and in $p=\varepsilon/2$, and the coefficient $4/3$ is the product $2\times2/3$ of the two.

A star has no such relation, as the same steps applied to a rigidly rotating star made of a perfect fluid show. In
the volume form~\eqref{eq:thm-komarvol}, $u^t(u_t+\Omega u_\phi)=-1$ gives
$-2T^t{}_t+T^\mu{}_\mu=2\Omega\,T^t{}_\phi+\varepsilon+3p$, so $M=2\Omega J+\int_\Sigma(\varepsilon+3p)\sqrt{-g}\,d^3x$.
In thermal and chemical equilibrium the redshifted temperature $\mathcal T/u^t$ and chemical potential $\mu/u^t$ of the
baryons are constant, and the local Euler relation $\varepsilon+p=\mathcal Ts+\mu n$ then gives
\begin{equation}
  M=2\,\Omega J+\Tinf S+\mu_\infty N_{\rm b}+2\!\int_\Sigma p\,\sqrt{-g}\,d^3x ,
  \label{eq:starsmarr}
\end{equation}
with $N_{\rm b}$ the number of baryons and $\mu_\infty$ the redshifted chemical potential. The last term, an integral of
the pressure through the star, is not a function of $M$, $S$, $J$ and $N_{\rm b}$, so the star's identity~\eqref{eq:starsmarr} is
not a Smarr relation among the global variables. On the shell the same steps give
$M=2\,\OmL J+\Tinf S+\int p\,\sh\,dy\,d\phi$, with no chemical potential because radiation carries no conserved number.
Tracelessness and $\varepsilon+p=\mathcal Ts$ give $p=\mathcal Ts/3$, so the pressure term is $\Tinf S/3$, and the relation
becomes the Smarr relation~\eqref{eq:smarr}. Our numerical solutions satisfy both laws: between neighbouring shells from
$\chi=0.1$ to $0.8$ the first law holds to a relative $10^{-7}$, and the Smarr relation holds to rounding error at every
spin.

\subsection{The entropy is stationary}

With $M$ and $J$ fixed,
the first law~\eqref{eq:firstlaw} gives $\Tinf\,\delta S=0$ for every variation to which it applies, and a shell whose matter is
isotropic, obeys Tolman's law and rotates rigidly is therefore a stationary point of the entropy of the matter at fixed mass and
angular momentum. This step is exact, because it uses only that the variation connects two stationary, axisymmetric
solutions of the auxiliary problem, and it does not rely on our numerical solutions.

In our construction these variations are the variations of the tides. The AdS interior restricts the shell only through
the conformal class~\eqref{eq:hads}, and with $T$ and $W$ free this is no restriction, because every axisymmetric
two-metric on a sphere is conformally round, $T$ absorbs any profile of the lapse and $W$ absorbs any profile of the frame
dragging. The tides are thus coordinates on the whole space of configurations with given $M$ and $J$, although we regard
this last step as an argument and not as a proof. Variations that are not stationary or not axisymmetric, and changes of the reference or of the
equation of state, lie outside the statement.

The converse would say that every stationary point is a shell in equilibrium, and we can argue for it only if the tidal
variations are complete and the stationary point is isotropic.
Suppose that a shell is isotropic and that $\delta S=0$ for all variations at fixed $M$ and $J$, or equivalently that
$\delta M=0$ whenever $\delta S=\delta J=0$. By the general variation~\eqref{eq:thm-general} the functional
$\int\mathcal TN_{\rm m}\delta\hat s+\int\Omega_{\rm m}\delta j$ then vanishes whenever $\int\delta\hat s=\int\delta j=0$,
which forces the profiles $\mathcal TN_{\rm m}$ and $\Omega_{\rm m}$ to be uniform, provided the variations produce changes
$(\delta\hat s,\delta j)$ rich enough to detect any nonuniform profile. We have not proved this completeness. Two free
functions, $T$ and $W$, drive two densities, $\hat s$ and $j$, so the count is favourable, but if completeness failed, a
shell out of equilibrium could still be a stationary point of the entropy. An anisotropic stationary point would bring in
the bracket of the general variation~\eqref{eq:thm-general}, and we have no argument that excludes one. Section~\ref{sec:maximum} describes the numerical evidence on both points.

The Hessian of the entropy decides whether a second shell in equilibrium can lie near a given one. If a direction $v$ in
tide space kept the matter in equilibrium to first order at fixed $M$ and $J$, differentiating the first law once more
along $v$ would make $v$ a null direction of the Hessian. A nonsingular Hessian, which we find at every spin up to
$\chi=0.994$ (Appendix~\ref{app:finitespin}), therefore excludes a second shell in equilibrium nearby.

\subsection{The second variation at zero spin}
\label{app:secondvar}

At zero spin we can decide in closed form whether the stationary point is a maximum. The local identity~\eqref{eq:local}
holds at every point of any family of stationary shells, and we take a family at fixed $M$ and $J=0$ in which a single tide of
amplitude $\tau$ grows from zero. Along it $dM/d\tau=0$, which by the general variation~\eqref{eq:thm-general} is a sum of three integrals,
and we differentiate once more at $\tau=0$, where $\mathcal TN_{\rm m}=\Tinf$ is uniform, $\Omega_{\rm m}=0$ and $\Pi=0$. With
a prime for $d/d\tau$, and using $J''=0$,
\begin{align}
  \Tinf\,S''= & -\int(\mathcal TN_{\rm m})'\,\hat s'\,dy\,d\phi-\int\Omega_{\rm m}'\,j'\,dy\,d\phi\nonumber \\
  & -\frac12\int\Pi'^{ab}h'_{ab}\,\sh\,dy\,d\phi .
  \label{eq:secondvar}
\end{align}
A term $\int\Pi'^t{}_\phi\sh\,\Omega_{\rm m}'$ is absent because $\Pi'_{ab}u^b=0$ at an isotropic static shell, so
$\Pi'^t{}_\phi=0$. The second variation~\eqref{eq:secondvar} is thus fixed by first-order
quantities alone, so we need only the linear response of the static shell, with Schwarzschild outside and the flat
reference inside, to one tide at a time. The shell is at $R_0=9M/4$, or $x=r/M-1=5/4$, and we write $S_0$ for its
entropy.

For a mass-type tide, $T=\tau P_l(\cos\Theta)$ with $l=2,4,\dots$, the exterior responds with the static even-parity
perturbation of Schwarzschild that decays at infinity,
\begin{align}
  ds^2= & -f(r)\big[1+2\tau H(r)P_l\big]\,dt^2+\big[1-2\tau H(r)P_l\big]\,\frac{dr^2}{f(r)}\nonumber \\
  & +r^2\big[1+2\tau K(r)P_l\big]\,d\Omega^2,
\end{align}
with $H(r)\propto Q_l^2(r/M-1)$, $P_l=P_l(\cos\theta)$ and $f(r)=1-2M/r$, where
$K(r)=-H(r)+\int_r^\infty2M\,H(r')\,dr'/[r'(r'-2M)]$ follows from the vacuum equations. The reference responds with the
regular harmonic $U=\tau\,u_l\,(\tilde r/M)^lP_l(\cos\tilde\theta)$ of the reference metric~\eqref{eq:thm-ref}, now with
general $l$, and the shell moves to
$r_{\rm s}=R_0+\tau\,\delta_lP_l$ outside and $\tilde r_{\rm s}=R_0+\tau\,\tilde\delta_lP_l$ inside. The coefficients of
$P_l$ in the junction conditions~\eqref{eq:thm-conditions} are four linear equations for the amplitude of $H$ and for the
constants $\delta_l$, $\tilde\delta_l$ and $u_l$. The induced two-metric stays conformally round and $\Pi'$ is traceless with no time
components, so the last term of the second variation~\eqref{eq:secondvar} vanishes, and since the matter does not rotate, the second term
vanishes too. We write $(\mathcal TN_{\rm m})'=\Tinf\,a_lP_l$ and $\hat s'=\hat s\,b_lP_l$, with
\begin{equation}
  a_l=\tfrac13(\ln\varepsilon)'+(\ln N)',\qquad b_l=\tfrac23(\ln\varepsilon)'+(\ln h_{\Theta\Theta})' ,
\end{equation}
and the first term gives
\begin{equation}
  \frac{S''}{S_0}=-\frac{a_lb_l}{2l+1} .
  \label{eq:thm-Sab}
\end{equation}
The four conditions can be solved in closed form, and the result depends on $l$ and on two numbers of the exterior at the
shell, the dimensionless constants $\eta\equiv M\,(dH/dr)/H$ and $\kappa\equiv K/H$ at $r=R_0$:
\begin{align}
  a_l & =-\frac{(l-1)(l+2)\,N_a}{6D},\qquad b_l=-\frac{N_b}{3D},\nonumber \\
  D & =9\eta+4(l^2+2l+6)+\kappa\,(20l^2+4l-8),\nonumber \\
  N_a & =9\eta+12l+16+24\kappa\,(l-2),\nonumber \\
  N_b & =9\eta\,(l^2+l+4)+12l^3+52l^2+40l+112\nonumber \\
  & \quad+24\kappa\,(l^3+4l^2-3l+2).
  \label{eq:thm-ab}
\end{align}
If $D$, $N_a$ and $N_b$ are all negative, then $a_l<0$ and $b_l<0$, and the second variation is negative. All three grow
with $\eta$ and with $\kappa$, so upper bounds on these two numbers suffice. The first bound comes from the Riccati form of
the associated Legendre equation for $q(x)=d\ln H/dx$. The trial function $-(l+1)/x$ fails that equation with a definite
sign and agrees with $q$ at large $x$, and a comparison argument gives $q<-(l+1)/x$ for all $x>1$, hence
$\eta<-4(l+1)/5$. The second bound follows from the integral for $K$, because by the first bound $H$ falls at least as fast
as $x^{-(l+1)}$ outside the shell, which gives $\kappa\le-1+40/(9l)$. With both bounds inserted, $D$, $N_a$ and $N_b$ become
polynomials in $l$ with negative leading coefficients, whose largest real roots lie below $l=7$. They are therefore
negative for every even $l\ge8$, and the exact values at $l=2$, $4$ and $6$ are negative as well
(Table~\ref{tab:thm-modes}).

\begin{table}[t]
  \caption{Second variation of the entropy of the static shell per unit tide. Left: $T=\tau P_l$ [Eq.~\eqref{eq:thm-ab}]. Right: $W=(w/M)\,P_l'$ [Eq.~\eqref{eq:thm-W}].}
  \label{tab:thm-modes}
  \begin{ruledtabular}
    \begin{tabular}{rccc@{\hspace{1.2em}}rcc}
      $l$ & $a_l$ & $b_l$ & $S''/S_0$ & $l$ & $\hat\omega$ & $S''/S_0$ \\
      \hline
      2  & $-0.194$ & $-2.39$ & $-0.0925$ & 3  & $-2.31$ & $-2.4\times10^2$ \\
      4  & $-0.702$ & $-3.40$ & $-0.266$  & 5  & $-3.32$ & $-9.6\times10^2$ \\
      6  & $-1.22$  & $-4.44$ & $-0.417$  & 7  & $-4.32$ & $-2.4\times10^3$ \\
      8  & $-1.73$  & $-5.47$ & $-0.558$  & 9  & $-5.33$ & $-5.0\times10^3$ \\
      16 & $-3.76$  & $-9.52$ & $-1.08$   & 13 & $-7.33$ & $-1.4\times10^4$ \\
      26 & $-6.27$  & $-14.5$ & $-1.72$   & 17 & $-9.33$ & $-3.1\times10^4$ \\
    \end{tabular}
  \end{ruledtabular}
\end{table}

A current-type tide, $W=(w/M)\,P_l'(\cos\Theta)$ with $l=3,5,\dots$ and $w$ a dimensionless amplitude, behaves
differently: at first order it neither moves the shell nor changes the lapse, the energy density or the two-metric, and
instead drags the frames, through an odd-parity exterior perturbation
$\delta g_{t\phi}\propto\Psi_l(r)\sin^2\!\Theta\,P_l'(\cos\Theta)$ with
\begin{equation}
  \frac{d^2\Psi_l}{dr^2}=V(r)\,\Psi_l,\qquad V(r)=\frac{l(l+1)\,r-4M}{r^2(r-2M)} ,
\end{equation}
and the jump of $K_{t\phi}$ sets the matter rotating differentially, $\Omega_{\rm m}'=\hat\omega\,w\,P_l'$. The part
$l=1$ is a rigid rotation and pure gauge. Only the second term of the second variation~\eqref{eq:secondvar} survives, and it gives
\begin{align}
  \frac{S''}{S_0} & =-9\,\frac{R_0^2}{M^2}\,\hat\omega\,(1+\hat\omega)\,\frac{l(l+1)}{2l+1},\nonumber \\
  \hat\omega & =\frac{9M}{16}\Lambda_l-\frac23,\qquad \Lambda_l=\frac13\,\frac{d\ln\Psi_l}{dr}\Big|_{R_0}-\frac{l+1}{R_0} .
  \label{eq:thm-W}
\end{align}
The sign follows from a convexity argument: outside $r=2M$ the potential $V$ is positive, so the decaying solution
$\Psi_l$ is convex wherever it is positive, and a positive convex function that tends to zero decreases. Hence
$d\ln\Psi_l/dr<0$ at the shell, $\Lambda_l<-(l+1)/R_0\le-16/(9M)$ and $\hat\omega<-5/3$, so that
$\hat\omega(1+\hat\omega)>0$ and the second variation is negative for every odd $l\ge3$.

The static shell is therefore a strict local maximum of the entropy of its matter in every tidal direction, for all $l$, a
result that is analytic and does not rest on our numerical solutions. Table~\ref{tab:thm-modes} shows the scales: for
the mass-type tides the second variation grows in magnitude roughly linearly with $l$, so the quadrupole is the
direction in which the entropy falls most slowly. For the amplitudes defined here, the current-type tides lower the
entropy by three to four orders of magnitude more than mass-type tides of similar $l$. At nonzero spin we know the sign
only numerically (Appendix~\ref{app:finitespin}).

The closed forms agree with the rest of the paper. The quadrupole coefficient reproduces the slow-rotation result of
Appendix~\ref{app:slow}, since the slope in $\tau$ of Tolman's law at second order~\eqref{eq:thm-tolmanvar} is $-3a_2/2$,
where $-3/2=P_2(0)-P_2(1)$ converts the $P_2$ coefficient into the difference between equator and pole. The closed forms
also agree with the numerical Hessian of the static shell, more closely as the resolution grows. The code is available in
the repository~\cite{Danielsson:2026code}.

\subsection{The entropy at finite spin}
\label{app:finitespin}

At nonzero spin we find the sign of the second variation numerically. We keep $M$ and $J$ fixed, treat the coefficients of
the tides $T$ and $W$ as free, and solve the junction for each choice of them without imposing equilibrium. The entropy is
then a function of these coefficients. We obtain its gradient exactly, by differentiating the junction implicitly, and its
Hessian in the lowest eight modes of each tide by central differences of the gradient. The higher modes lower the entropy
much more steeply, as at zero spin, so the direction in which it falls most slowly lies among the low modes. On the shells
in equilibrium the gradient vanishes to the accuracy of the solution, as the first law requires, and the Hessian is
negative definite at every spin up to $\chi=0.994$, with its eigenvalues well away from zero. At $\chi=0.998$ and $0.999$
the finite differences are noisier and we resolve only the lowest modes, and there too the entropy decreases in every
direction we resolve. The maximization of Sec.~\ref{sec:maximum} uses the same gradient, starting from the static shell or
from shells out of equilibrium.

\subsection{The radial direction}

Because no tide changes the radius of the static shell at fixed $M$, the result above says nothing about the radial mode. To probe it we take time-symmetric initial data at fixed $M$: a sphere of radius $R$ at
rest, flat inside and Schwarzschild outside, with all of the energy of the matter in radiation. The energy density is that of the
static stress~\eqref{eq:staticstress}, and with $s\propto\varepsilon^{2/3}$ the entropy is
\begin{equation}
  S(R)\propto R^{4/3}\Big(1-\sqrt{1-\frac{2M}{R}}\Big)^{2/3} .
  \label{eq:thm-SR}
\end{equation}
It is stationary exactly at $R=9M/4$, the radius at which this matter is traceless, but there
\begin{equation}
  \frac1S\frac{d^2S}{dR^2}=+\frac{64}{81M^2} ,
\end{equation}
so in this direction the static shell is a minimum of the entropy. As Sec.~\ref{sec:limits} explains, this is the
thermodynamic form of the radial instability of the black shell when brane and matter do not exchange
energy~\cite{Danielsson:2017riq,Danielsson:2021ykm}. The tidal maximum and the radial minimum concern different
directions.

Letting the number of species vary, as in Sec.~\ref{sec:species}, does not remove the minimum. Suppose that part of the
energy carries no entropy and depends only on the number of species and on the area of the shell. Along a radial
displacement in which $N_{\rm s}$ follows the area law, the entropy then has the same second derivative as at fixed
$N_{\rm s}$, whatever form this energy takes. A maximum would need an energy without entropy that also depends on the
compactness $R/M$ of the shell and rises when the shell moves away from $R=9M/4$.

\subsection{The number of species}

The number of species settles where the free energy vanishes, as Sec.~\ref{sec:species} assumed. In the continuum picture
of that section, let a part $N_{\rm s}c$ of the energy $E$ of the static shell carry no entropy, with $c$ the energy per
species, and let the rest be radiation. At a given geometry the entropy of the radiation grows as
$a^{1/3}\propto N_{\rm s}^{1/3}$ and as the two-thirds power of its energy, so at fixed $E$ it varies as
$S\propto N_{\rm s}^{1/3}(E-N_{\rm s}c)^{2/3}$. This has a strict maximum at $N_{\rm s}c=E/3$, where the free energy
vanishes.

\section{The deconfinement temperature on the rotating shell}
\label{app:hagedorn}

Here we describe the test of Sec.~\ref{sec:species}: we compute the deconfinement temperature of free adjoint matter on
the rotating shell and compare it with the temperature $\Tinf(\chi)$ that the first law assigns to the family. If the
proposal holds, the two temperatures agree on every rotating shell.

At large $N$ and weak coupling, a gauge theory with $N$ colours and adjoint matter on a compact space deconfines at the
temperature where its single-particle partition function, weighted by the field content, reaches
one~\cite{Aharony:2003sx},
\begin{equation}
  n_S\,z_S(\mathcal T_c)+n_M\,z_M(\mathcal T_c)=1,\qquad z(\mathcal T)=\sum_{\rm modes}e^{-\omega/\mathcal T},
  \label{eq:hag}
\end{equation}
with $n_S$ conformal scalars and $n_M$ Majorana fermions, and $z_S$ and $z_M$ the sums over the single-particle modes of
one field of each kind. On the rotating shell the partition function is
$\mathrm{Tr}\,e^{-(H-\OmL J)/\Tinf}$, so the frequencies $\omega$ are those conjugate to the Killing time of the matter,
$\partial_t+\OmL\partial_\phi$.

To find these frequencies we pass to the frame that corotates with the matter, $\phi'=\phi-\OmL t$, in which the induced
metric of the shell takes the form $-\xi^2(dt+A\,d\phi')^2+h_{yy}dy^2+G\,d\phi'^2$, with $\xi$ the norm of the Killing vector of the matter.
The fields are conformal, so the frequencies are unchanged if we divide the metric by $\xi^2$. This gives the
ultrastationary metric $-(dt+A\,d\phi')^2+P\,dy^2+Q\,d\phi'^2$, with $P(y)=h_{yy}/\xi^2$ and $Q(y)=G/\xi^2$, in which the
local temperature $\Tinf/\xi$ of Tolman's law becomes the constant $\Tinf$. For
the conformally coupled scalar, modes $e^{-i\omega t+im\phi'}f(y)$ obey a quadratic eigenvalue problem in $\omega$, with the
coupling $\mathcal R/8$ to the Ricci scalar $\mathcal R=\mathcal R_\gamma+A'^2/(2PQ)$ of the ultrastationary metric, where
$\mathcal R_\gamma$ is that of the spatial metric. For the Dirac fermion the operator, after a rescaling by $Q^{1/4}$, is
linear in $\omega$ with Hermitian coefficients. We solve both by a Galerkin method in Jacobi polynomials with the endpoint behaviour of
(spin-weighted) spherical harmonics, keep the positive-norm roots, and count a Majorana fermion as half a Dirac fermion. On
the static shell the ultrastationary metric is a round sphere of radius $27M/4$, the radius $9M/4$ divided by the lapse
$1/3$, and the spectra reduce to the known ones. The metric of the shell comes from the nonperturbative solutions of the
family (Sec.~\ref{sec:spacetime}), and a basis of $30$ polynomials in $y$ and $|m|\le24$ gives the same entries as $42$
polynomials and $|m|\le34$ to the digits shown.

We choose the field content so that the static shell deconfines at its local Unruh temperature,
$\mathcal T_cR=2/(3\pi)$, and for free matter this fixes one combination of $n_S$ and $n_M$. We take five contents along it, from pure scalar ($n_S=10.27$) to pure fermion ($n_M=54.66$). The
counts of the pure contents are not integers, and the mixed contents meet the condition only approximately, so in the
interacting theory the coupling makes up the difference. We normalize $\mathcal T_c$ and $\Tinf$ to each other on the nearly static shell, at $\chi=0.02$, and hold
the coupling fixed along the family, which assumes that the shift of $\mathcal T_c$ by the coupling does not depend on the
spin.

\begin{table}[t]
  \caption{Deconfinement temperature of free adjoint matter on the rotating shell, $\mathcal T_c/\Tinf-1$ in percent,
    with $\Tinf$ the temperature of the first law and both normalized at $\chi=0.02$. $S$: conformal scalar; Mj: Majorana
    fermion. Positive entries mean that the matter deconfines above $\Tinf$. The spins are rounded to two digits.}
  \label{tab:hagedorn}
  \begin{ruledtabular}
    \begin{tabular}{lrrrrr}
      $\chi$ & $10.27\,S$ & $8\,S+12\,$Mj & $5\,S+28\,$Mj & $2\,S+44\,$Mj & $54.66\,$Mj \\
      \hline
      $0.10$ & $+0.03$ & $+0.02$ & $+0.01$ & $-0.00$ & $-0.01$ \\
      $0.32$ & $+0.34$ & $+0.20$ & $+0.07$ & $-0.01$ & $-0.06$ \\
      $0.52$ & $+0.76$ & $+0.52$ & $+0.30$ & $+0.15$ & $+0.07$ \\
      $0.72$ & $+0.90$ & $+0.90$ & $+0.89$ & $+0.89$ & $+0.89$ \\
      $0.80$ & $+0.57$ & $+0.96$ & $+1.32$ & $+1.57$ & $+1.70$ \\
      $0.90$ & $-1.11$ & $+0.50$ & $+2.08$ & $+3.21$ & $+3.79$ \\
      $0.95$ & $-3.97$ & $-0.87$ & $+2.39$ & $+4.80$ & $+6.06$ \\
      $0.99$ & $-13.22$ & $-7.16$ & $+0.73$ & $+7.22$ & $+10.61$ \\
    \end{tabular}
  \end{ruledtabular}
\end{table}

With the coupling held fixed, the transition temperature follows the temperature of the first law to better than one per
cent up to $\chi\approx0.7$ for every content, but not at high spin (Table~\ref{tab:hagedorn}). At small spin the
difference grows quadratically in the spin. At high spin its sign depends on the content, because the scalars deconfine
below $\Tinf$ and the fermions above it. The pure contents therefore differ from $\Tinf$ by several per cent at
$\chi=0.95$ ($-4\%$ for the pure scalar, $+6\%$ for the pure fermion) and by more than ten per cent at $\chi=0.99$. The
mixed content $5\,S+28\,$Mj stays within $2.4\%$ at every spin in the table. Since $N$ and $k_{\rm CS}$ need not be the
same on shells of different spin, the coupling may change along the family. To first order the change that removes the
difference is $\lambda(\chi)-\lambda_0=\delta(\chi)/(d\ln\mathcal T_c/d\lambda)$, where
$\delta(\chi)=\ln[\Tinf(\chi)/\mathcal T_c^{\rm free}(\chi)]$, with $\mathcal T_c^{\rm free}$ the free-field transition
temperature of the table, is to this order minus the table entry divided by $100$. The slope $d\ln\mathcal T_c/d\lambda$ of adjoint Chern--Simons matter is not known to us, so we cannot yet say whether
the required change of $\lambda$ is natural. The code and the full table are in the repository~\cite{Danielsson:2026code}.
\section{The X-ray fits}
\label{app:xray}

\begin{figure*}[t]
  \includegraphics[width=\textwidth]{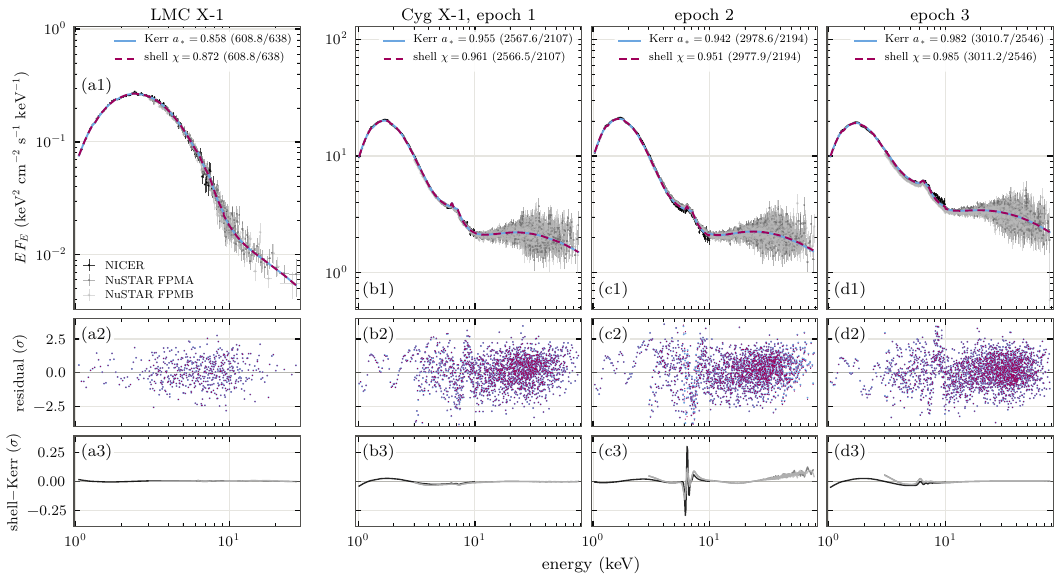}
  \caption{The X-ray spectra of LMC~X-1 (column a) and of the three epochs of Cyg~X-1 (columns b--d), with the best fits
    of the Kerr disk (light blue) and the black-shell disk (dashed, on top); the legends give the spin and $\gof$ per
    degree of freedom of each fit. NICER: black; NuSTAR FPMA: dark gray; FPMB: light gray; NuSTAR covers $3$--$30$\,keV for LMC~X-1 and $3$--$79$\,keV for Cyg~X-1. (a1)--(d1) Unfolded spectra $E\,F_E$ (the counts converted to flux through the instrument response and the best-fitting model); the
    bins are combined for display only, the fits use every channel. (a2)--(d2) Residuals of both fits, (data$-$model)$/\sigma$, with $\sigma$ the
    $1\sigma$ error of the measured rate in each bin: they coincide, because both fits see the same data and the two models
    differ by much less than the noise. (a3)--(d3) That difference, (black shell$-$Kerr)$/\sigma$, for NICER, FPMA and FPMB
    (grays as in the top row). The legends give the fits with the spin free, which can lie a few units of $\gof$ above
    the minimum of its profile in Fig.~\ref{fig:xrayfits}.}
  \label{fig:spec}
\end{figure*}

This appendix describes how we fitted the X-ray spectra of Sec.~\ref{sec:data} and shows the fits. In every channel the
Kerr fit and the black-shell fit predict the same counts to within a small fraction of the error bar (Fig.~\ref{fig:spec}),
and this is why their $\gof$ profiles in Fig.~\ref{fig:xrayfits} agree. We used XSPEC~\cite{Arnaud:1996}, with the fit
statistic $\gof$ (not the spin $\chi$), and the fitting code is in the repository~\cite{Danielsson:2026code}.

Each observation consists of three spectra taken at the same time: one from NICER~\cite{Gendreau:2016}, which covers
$1$--$10$\,keV, where the disk is brightest, and one from each of the two identical telescopes of
NuSTAR~\cite{Harrison:2013md}, FPMA and FPMB, the focal-plane modules of its two telescopes,
which cover $3$--$30$\,keV for LMC~X-1 and $3$--$79$\,keV for Cyg~X-1, so the two instruments overlap between $3$ and
$10$\,keV and only NuSTAR measures the spectrum above $10$\,keV. The NuSTAR band is shorter for LMC~X-1 because this
distant source has a steeply falling soft spectrum, and above $30$\,keV the background outweighs it, whereas the much
brighter Cyg~X-1 is detected up to the upper limit of NuSTAR. Table~\ref{tab:obs} lists the observations. The three epochs of Cyg~X-1 are the three NICER observations of
its 2023 soft state with simultaneous NuSTAR data~\cite{Steiner:2024cygx1}: the first two were taken one after the other
on 24--25 May 2023, and we split the single NuSTAR observation of those days into the two halves that overlap them; the
third was taken on 20 June 2023. Within each observation we fit the NICER, FPMA and FPMB spectra together.

Every physical parameter is shared among them, and a free constant multiplies each
NuSTAR spectrum to absorb the small differences in calibration between the instruments, and it comes out within a few
percent of one. The model is the one commonly used for soft states: interstellar absorption~\cite{Wilms:2000ez} of a
disk whose photons are partly Comptonized, that is scattered to higher energies by hot electrons in a corona, into a power-law tail~\cite{Zdziarski:2020thcomp}, with an iron emission line
and a smeared edge (an iron absorption edge broadened in energy), as in Ref.~\cite{McClintock:2006xd}. For Cyg~X-1, whose NuSTAR spectra reach the Compton hump near
$30$\,keV, we add reflection of the tail~\cite{Magdziarz:1995}. Only the disk differs between the two fits. The Kerr disk
and the black-shell disk are computed with the same code and the same assumptions (Sec.~\ref{sec:diskmodel}): a thin disk
with zero torque at the ISCO, a color correction of $1.7$ and isotropic emission. For the black shell we tabulated the
ray-traced spectra of $21$ shells between $\chi=0.3$ and $0.994$ at the inclinations $27.5^\circ$ and $36.4^\circ$, and the
fit interpolates between them, in spin through the radius of the ISCO. The mass, the distance and the inclination are
fixed at their measured values (Sec.~\ref{sec:data}). The spin and the accretion rate of the disk are free, as are the
absorbing column (of interstellar hydrogen), the index, electron temperature and covering fraction (the fraction of disk
photons that the corona scatters) of the Comptonization, the energy, width and strength of the line and of the edge, and,
for Cyg~X-1, the strength of the reflection. With the two NuSTAR constants this makes $14$ free parameters for LMC~X-1 and
$15$ for each epoch of Cyg~X-1.

\begin{table}[t]
  \caption{The X-ray observations: start date (UT), observation IDs and exposures in ks after removing intervals of high background (NuSTAR: per
    module). Cyg~X-1 epochs 1 and 2 use the first (a) and second (b) half of one NuSTAR observation.}
  \label{tab:obs}
  \begin{ruledtabular}
    \footnotesize\setlength{\tabcolsep}{3pt}
    \begin{tabular}{llll}
      & date & NICER & NuSTAR \\
      \hline
      LMC~X-1     & 2022-10-24 & 5100070106 (2.2) & 90801324002 (15.0) \\
      Cyg~X-1, 1 & 2023-05-24 & 6643010101 (4.7) & 80902318002a (5.2) \\
      Cyg~X-1, 2 & 2023-05-24 & 6643010102 (2.8) & 80902318002b (5.5) \\
      Cyg~X-1, 3 & 2023-06-20 & 6643010103 (2.0) & 80902318006 (8.6) \\
    \end{tabular}
  \end{ruledtabular}
\end{table}

Because $\gof$ can have more than one minimum in the spin, we start every fit from four spins and keep the best result.
The other parameters can also settle in more than one minimum, in particular the line, the edge and the Comptonized
fraction. We therefore fit several disk models to each spectrum (the standard Kerr disk model
\texttt{kerrbb}~\cite{Li:2004aq}, our own Kerr disk, the pure-AdS shell of Appendix~\ref{app:pure} and the black shell)
and restart every one of them from the other parameters of whichever fitted best, so that all of them reach the same
minimum of the other parameters. Without this step the Kerr and black-shell fits of LMC~X-1 stayed in a minimum $1.2$
higher in $\gof$. Even so, the minimizer finds the best fit with the spin free only to within a few units of $\gof$
($3.4$ for the Kerr fit of the second Cyg~X-1 epoch). This accuracy is as large as the differences between the
black-shell and Kerr fits of single Cyg~X-1 epochs, so those differences reflect the minimizer rather than the models. We
therefore read the spins and $\gof$ of Sec.~\ref{sec:data} off profiles: we fix the spin on a grid and refit every other parameter at each point, starting from the best fit and from the previous grid
point, which gives the profiles of Fig.~\ref{fig:xrayfits}. Near the minimum the grid steps are
$0.01$ or finer for both models, and we read the minimum off a parabola through the lowest three points. Where we
computed a profile point more than once, from different starting values, we keep the lowest $\gof$.

We read standard deviations from $\gof$ only along the
spin profile of a single model, where a rise by $1$, $4$ or $9$ above the minimum marks one, two or three standard
deviations. This rule holds if the measurement errors are correct, that is, if $\gof$ per degree of freedom is close to
$1$, as it is for LMC~X-1 ($0.95$). We do not convert the difference in $\gof$ between the Kerr fit and the black-shell
fit into a significance: the two models are not nested, so this difference need not follow a known
distribution~\cite{Protassov:2002sz}. For the two binaries it is in any case below $1$ at the minima. For Cyg~X-1 the ratio is larger ($8640.9$ for $6847$ degrees
of freedom, or $1.26$), which means that the counting errors alone do not describe the scatter of these bright spectra. A
rise by $1$ would then overstate the precision, and for Cyg~X-1 we therefore compare the two profiles with each other but
quote no standard deviations.

Figure~\ref{fig:spec}(a) shows the spectrum of LMC~X-1 with both fits. The two models lie on top of each other across
the whole band, and so do their residuals: the data are the same in both fits, and once each model has adjusted its spin
and the other parameters, the two predict the same counts in every channel to within $0.02$ of the error bar
(Fig.~\ref{fig:spec}a3). The scatter of the residuals is the noise of the measurement.

Columns (b)--(d) show the same for the three epochs of Cyg~X-1, each with its own best fits. Here the spectra
have many more counts, the tail above $10$\,keV is stronger, and the reflection hump near $30$\,keV is visible, but the result is the same: the residuals of the two fits coincide, and the two models differ by less than a third of an error
bar in every channel (Fig.~\ref{fig:spec}b3--d3). The largest differences lie in the iron line of the second
epoch, where the free fits of the two models ended with slightly different line parameters. Fitted one at a time, the epochs
give Kerr spins between $0.94$ and $0.98$ (legends). The spin cannot change in four weeks, so this spread shows how far
the other parameters of a single epoch can move the spin, and a spin shared by all three epochs limits that freedom. This
is why Sec.~\ref{sec:data} uses the summed profile.

\FloatBarrier

\section{The black shell with a pure-AdS interior}
\label{app:pure}

Appendix~\ref{app:ht} shows that a compact
object whose quadrupole lies below Kerr's draws its orbits inward, and if we follow such an object to high spin, its orbits
must eventually meet the surface. We would expect distinctive observable features once the light ring and the inner edge
of the disk reach the surface, and the object to stop being a good mimicker of a black hole.

The black shell gives a concrete case of such an object. The interior of the static black shell is pure AdS, and the
simplest guess for the rotating shell, the one made in our earlier work~\cite{Danielsson:2017pvl,Danielsson:2021ruf,Danielsson:2023onl},
is that it stays so. In this appendix we follow the shell with this interior, which we call the pure-AdS shell, to all
spins with the methods of this paper. It solves the same junction conditions with the same traceless matter as the shell
of the main text, but its matter is not required to be in equilibrium.

The quadrupole of the pure-AdS shell lies below Kerr's at every spin, and everything
that the Hartle--Thorne argument suggests occurs. Its light ring sinks into the surface, and part of its photon ring
is replaced by the apparent edge of the surface. The inner edge of its disk jumps to the surface, opening a gap in the spins that a Kerr
analysis returns, and its matter fails at a maximum spin, $\chi_{\max}=0.938$, below the Kerr limit.

Contrary to that expectation, the pure-AdS shell remains a good mimicker of a Kerr black hole despite all these features.
We looked for observations in which they would show (Sec.~\ref{sec:pure-kerr}). A Kerr analysis of its disk spectra returns a spin higher by
$0.01$--$0.05$, and the shell fits the X-ray spectra of three binaries as well as Kerr does within the uncertainties of
their masses, distances and inclinations. Only idealized spectra of sources seen at high inclination, with errors of $1\%$
per bin, would reject a Kerr fit. The visible edge of the surface changes the photon ring by up to about seven times the
precision forecast for space VLBI if the inclination is known, which is far beyond present arrays, and the quadrupole lies
within the bound that GW241011 sets on the quadrupole of its primary black hole alone~\cite{gwcompanion}. We find no
present observation that excludes the pure-AdS shell.

General statements about mimickers usually assume
that the surface lies close to where the horizon would be and stays hidden: it does not reach the edge of the image, no
thin disk reaches it, and no other feature of this kind shows. The pure-AdS shell is an example of an object whose surface shows itself in all these ways and
whose differences from Kerr are nevertheless below what present observations can detect, so such assumptions may be
stronger than needed. For the black shell itself, the pure-AdS shell isolates the effect of the equilibrium conditions of
the main text, and since it is the natural first candidate for the rotating shell, we explain in Sec.~\ref{sec:pure-why}
why we do not adopt it. Table~\ref{tab:pure} sets the two shells side by side.

\subsection{The assumptions and the solution}
\label{sec:pure-setup}

Of the assumptions of
Sec.~\ref{sec:assumptions}, two change, while Assumptions \As{1}, \As{2}, \As{4} and \As{5} stand as they are. Assumption \As{3} is strengthened to a pure-AdS
interior, in which the tides vanish, $T=W=0$ in the boundary metric~\eqref{eq:hads}, and Assumption \As{6}, the equilibrium of the matter, is dropped.
The problem of Sec.~\ref{sec:problem} becomes conditions \eqref{eq:eqi}--\eqref{eq:eqiii} without \eqref{eq:eqiv}. Since the
two tides $T$ and $W$ and the two equilibrium conditions~\eqref{eq:eqiv}, Tolman's law and rigid rotation, are removed together, the count of equations against unknowns balances as before, and along
the branch that grows from the static shell we again find exactly one solution at each spin. We solved the problem
with the two methods of Appendix~\ref{app:solvers}, with the tides switched off. The series and the nonperturbative
solution agree to four decimal places in the multipole moments up to $\chi\approx0.7$, and the nonperturbative solution reaches
$\chi=0.9995$, beyond the spin $\chi_{\max}=0.938$ at which its matter loses its rest frame (Sec.~\ref{sec:pure-why}).

Our earlier sixth-order construction of the rotating shell~\cite{Danielsson:2023onl} also kept the interior pure AdS, and
the shell of this appendix differs from it in the exterior, the reference and the gluing. There the exterior was the
Quevedo--Mashhoon family~\cite{Quevedo:1991zz}, which beyond second order in the spin does not have the freedom that the
junction conditions require (compare Assumption \As{2}). The reference was Minkowski space, which cannot host a rotating
shell (compare \As{4}), and the gluing used the rotating angle $\tilde\phi=\phi+\Omega(y)\,t$ without one of the terms that
it adds to $d\tilde\phi$.\footnote{The missing term is $t\,\Omega'(y)\,dy$. On the AdS side it does not change the
extrinsic curvature as $k\to\infty$, but it does change the induced metric. In the reference it changes the subtracted
curvature, and through tracelessness the shape of the shell.} With these changes the quadrupole at $\chi=0.45$ moves from
$1\%$ above Kerr's to $20\%$ below it. The estimate of that work that an ergoregion appears near $\chi\approx0.6$ is borne
out, since the pure-AdS shell has one from $\chi=0.606$. That work also described the matter in a frame that moves along
the meridians relative to its rest frame, in which the stress has an energy flux and a shear that it read as heat flow and
viscosity. In the rest frame the symmetries rule out both, and the departure from equilibrium shows instead as an
anisotropic pressure and a nonuniform redshifted temperature (Sec.~\ref{sec:pure-why}).

With $T=W=0$ the metric that the AdS interior induces on the shell is
\begin{equation}
  h=R^2\Big[-\tA^2dt^2+d\Theta^2+\sin^2\!\Theta\,\big(d\phi+\Omega\,dt\big)^2\Big],
  \label{eq:pure-einstein}
\end{equation}
which is conformal to a rigidly rotating static Einstein universe, and the relations~\eqref{eq:NRT} between lapse, frame
dragging and radius on the shell become
\begin{equation}
  N=\tA\,R,\qquad \omega=-\Omega\qquad\text{on the shell.}
  \label{eq:pure-rigid}
\end{equation}
These are the two rigid relations of Sec.~\ref{sec:ads}: the lapse on the shell is tied to
its radius in the AdS interior, and all zero-angular-momentum observers on the shell go around at the same rate, as on a
Kerr horizon. In the shell in equilibrium the tides relax both relations, and the matter determines how, whereas in the
pure-AdS shell the geometry cannot adjust, so the matter must have whatever stress the rigid relations require. The results of
this appendix can all be traced back to these two relations.

The first consequence concerns the quadrupole. Every multipole moment of the pure-AdS shell that we computed, through
$M_6$, has the sign of Kerr's and a smaller magnitude, so the field is oblate, like Kerr's, but less so. At low spin
the quadrupole is given exactly by the relation between quadrupole and tide~\eqref{eq:M2tau} at $\tau=0$,
\begin{equation}
  \frac{M_2}{M_2^\Kerr}\Big|_{\chi\to0}=\frac{696195\ln3-688348}{1215\,(573\ln3-548)}=0.7725 ,
  \label{eq:pure-M2closed}
\end{equation}
and the ratio rises to $0.957$ at $\chi=0.9$ and to $1$ in the extremal limit. The higher moments fall further short of
Kerr's at low spin, $M_4/M_4^\Kerr\to0.42$, and rise toward $1$ in the same way. The shell in equilibrium has $1.166$
instead of $0.7725$, and the same relation shows why the two lie on opposite sides of Kerr: the quadrupole grows linearly
with the mass-type tide of the AdS interior (Sec.~\ref{sec:multipoles}).

The second consequence concerns the shape of the shell. By the induced metric~\eqref{eq:pure-einstein} the spatial geometry of the shell is a round sphere
scaled by the local factor $R(\Theta)=N/\tA$, so where clocks run slower, near the equator, lengths are shorter too, and
the equator is short. The pure-AdS shell is therefore
intrinsically prolate, with its circumference through the poles longer than its circumference around the equator, whereas
a Kerr horizon, a rotating star and the shell in equilibrium (Sec.~\ref{sec:shape}) are oblate. Above $\chi\approx0.65$ its
equatorial circumference even falls below that of the Kerr horizon, $4\pi M$, although in the equatorial radius $r_{\rm BL}$~\eqref{eq:rbl} the shell still lies outside the would-be horizon. Near its equator the shell is thus more compact than a
Kerr black hole of the same mass and spin, while far away its field is less oblate, and we will see that both affect the orbits.

In other respects the spacetime resembles that of the main text. The lapse is positive everywhere outside the shell, so
there are no closed timelike curves, and the curvature is finite down to the shell at every spin we computed. The
ergoregion reaches the shell at $\chi=0.606$, and as the lapse on the shell falls to zero the exterior tends to extremal Kerr at
every fixed point outside the shell.

\subsection{The orbits meet the surface}
\label{sec:pure-orbits}

\begin{figure}[t]
  \includegraphics[width=\columnwidth]{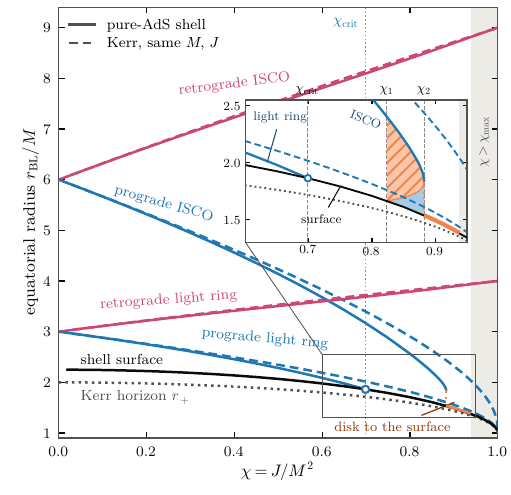}
  \caption{As Fig.~\ref{fig:lightrings}, for the pure-AdS shell. Open circle: the light ring meets the surface ($\chi_{\rm crit}$). Orange: the surface as the inner edge of a disk. Shaded: $\chi>\chi_{\max}=0.938$, where the matter has no rest frame (Sec.~\ref{sec:pure-why}). Inset: the framed region, with the unstable (hatched) and inner stable (light blue) bands of orbits.}
  \label{fig:pure-lightrings}
\end{figure}

The prograde equatorial light ring lies inside Kerr's at every spin,
moves further in as the spin grows, and meets the surface at
\begin{equation}
  \chi_{\rm crit}=0.6987
  \label{eq:pure-chicrit}
\end{equation}
(Fig.~\ref{fig:pure-lightrings}). Above $\chi_{\rm crit}$ there is no prograde equatorial light ring outside the shell,
while the retrograde ring follows Kerr's to within $1\%$. The size of the shell alone does not explain why the prograde ring
sinks in, since Kerr's prograde ring for the same $M$ and $J$ would lie outside the surface at every spin. The ring
sinks in because the field of the shell draws it inward, which at low spin is the effect of Appendix~\ref{app:ht}: a
quadrupole below Kerr's moves the light ring inward, here by about $0.25\,\chi^2M$. At higher spin the short equator of the
shell (Sec.~\ref{sec:pure-setup}) adds to this. Near the equator the geometry is then more compact than Kerr's, and the prograde ring, which lies close to it, is drawn further in until it meets the surface at
$\chi_{\rm crit}$.

The light ring reaches the surface, the total stress begins to violate the null energy condition (NEC) and the apparent
edge of the surface becomes visible, all at $\chi_{\rm crit}$. The link is the relation~\eqref{eq:nec-ray} between the
null energy of the stress and the extrinsic curvature, by which the NEC holds along a null direction $\ell$ tangent to the
shell exactly when a light ray launched along $\ell$ does not initially move away from the shell. A light ring on the
surface is a ray that runs along the shell, so the NEC first fails at $\chi_{\rm crit}$, on the equator and in the
prograde direction. A ray from outside that grazes the shell and leaves again needs a direction of this kind. Below $\chi_{\rm crit}$ no such direction exists, so no ray grazes the shell and escapes,
whereas above it rays can, and the apparent edge of the surface appears in the image, first for an observer in the equatorial plane.
The converse does not hold: the total stress of the shell in equilibrium violates the NEC from $\chi=0.924$,
but its photon orbits lie outside the surface and the surface does not reach the edge of the image (Sec.~\ref{sec:limb}).

Below $\chi_{\max}$ the part of the stress that violates the NEC is the finite correction $S_{\rm ref}$ of the brane, which does so at every
spin, already for the static shell. Since $S_{\rm ref}$ is part of the geometry (Sec.~\ref{sec:matter}), the energy
conditions apply to the matter alone. If instead
the whole finite stress had to obey the NEC, the pure-AdS shell could not spin faster than $\chi_{\rm crit}$.

\begin{figure}[t]
  \includegraphics[width=\columnwidth]{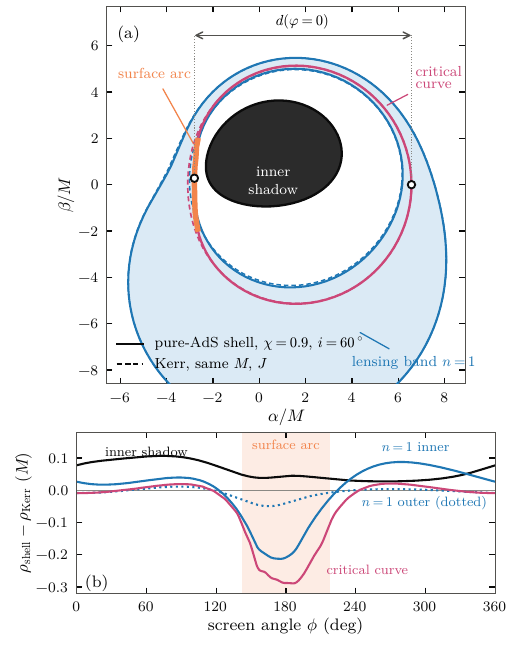}
  \caption{As Fig.~\ref{fig:image}, for the pure-AdS shell at $\chi=0.9$, $i=60^\circ$. Orange: the surface arc.}
  \label{fig:pure-image}
\end{figure}

In the image the apparent edge of the surface takes the place of photon orbits (Fig.~\ref{fig:pure-image}). Above $\chi_{\rm crit}$ the photon
orbits that would lie inside the shell do not exist, and the part of the critical curve that they would have formed is
instead the image of the apparent edge of the surface. We call this part the surface arc, since it is an arc of the critical
curve traced by rays that graze the surface. Toward a critical curve made of photon orbits the number of times a ray crosses the equatorial plane
grows without bound, which is why photon rings pile up there, whereas toward the surface arc it stays finite and only a
finite number of rings form. The surface arc lies on the prograde side of the curve (Fig.~\ref{fig:pure-image}), and only observers above an onset
inclination see it, which falls steeply with spin (to $41^\circ$ at the maximum spin). The prograde side of the critical
curve is formed by spherical photon orbits that reach latitudes of at least $90^\circ-i$, and those closest to the equator
are the first to lie inside the shell. An observer within $40^\circ$ of the axis, as we are for
M87$^*$~\cite{EventHorizonTelescope:2019dse}, therefore sees a critical curve made entirely of photon orbits at every spin.
Away from the surface arc the critical curve stays within $1\%$ of Kerr's, because it is formed by photon orbits well
outside the surface, where the field is already close to Kerr's.

The surface also changes where a thin disk ends, and above $\chi_2=0.8822$ the inner edge of every thin disk is the surface
itself (Fig.~\ref{fig:pure-lightrings}, inset). Below that spin the prograde ISCO lies inside Kerr's, like the light ring
and for the same reason (by $4\%$ at $\chi=0.6$ and by more at higher spin). Once the light ring has sunk
into the shell, two effects compete along the circular orbits. Near a light ring the orbits become null and their energy
$E$ grows without bound, whereas deep in the potential well the lapse is small and orbits there have little energy at
infinity. Around Kerr the light ring lies outside the horizon, so the deep-well effect never shows, but around the pure-AdS
shell it wins in a layer at the surface from $\chi=0.8233$ on. A maximum of $E$ appears next to the
surface, and the orbits between the surface and that maximum are stable, so a band of stable orbits at the surface is
separated from the ordinary ones by a band of unstable orbits. From $\chi=0.8658$ gas that leaves the ISCO is reflected
just outside the surface instead of plunging onto it, and with dissipation, which we do not model, it can settle in the inner
band. At $\chi_2$ the maximum of $E$ and the ISCO meet and annihilate, after which every circular orbit is stable
down to the surface and the surface is the inner edge of any thin disk. For a disk whose inner band was empty, the inner edge jumps at
$\chi_2$ from the ISCO to the surface, and the binding energy at the inner edge jumps with it (from $17.4\%$ to $27.9\%$).
At the maximum spin it exceeds that of extremal Kerr ($47\%$ against $42\%$~\cite{Bardeen:1972fi}). We tested this structure by
integrating timelike geodesics in the full metric: orbits started in the stable zones, the narrow inner band included,
oscillate at the predicted epicyclic frequency after a small kick, and orbits in the unstable band run away at the
predicted rate.

\subsection{What a Kerr analysis sees}
\label{sec:pure-kerr}

\begin{figure}[t]
  \includegraphics[width=\columnwidth]{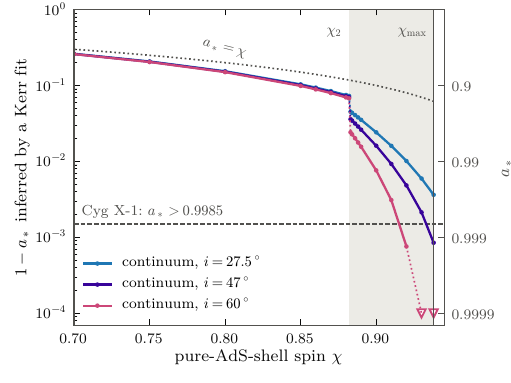}
  \caption{The Kerr spin fitted to a thin disk around the pure-AdS shell, as $1-a_*$, from the continuum at three inclinations; right axis: $a_*$. Dotted: $a_*=\chi$. Shaded: disk on the surface. Triangles: $a_*>0.9999$. Dashed horizontal: the bound for Cyg~X-1~\cite{Zhao:2021bhj}.}
  \label{fig:pure-fit27}
\end{figure}

To find the spin that a Kerr analysis assigns to a disk around the pure-AdS shell, we repeated the exercise of
Sec.~\ref{sec:spectra} for the pure-AdS shell, with two assumptions specific to a disk that reaches the surface: the
matter of the shell absorbs the energy that the gas still carries when it arrives, as the darkness of the shell
requires, and the inner band of stable orbits stays empty up to $\chi_2$. Every fit returns a spin higher than that of
the shell (Fig.~\ref{fig:pure-fit27}), as the Hartle--Thorne estimate of the fitted spin~\eqref{eq:ht-spin} predicts for a quadrupole below Kerr's. Below $\chi_2$
the excess is $0.01$--$0.05$, but at $\chi_2$ the disk gains hotter and more strongly bound gas in one step, and the
fitted spin jumps with it. Pure-AdS shells with an empty inner band therefore produce no Kerr spins inside the jump (from about $0.93$ to $0.95$
at low inclination), so a
population of them would show a gap in measured spins, and those above the jump would pile up toward $a_*=1$. At low
inclination the best Kerr spectrum matches that of the shell to $0.3\%$ or better on both sides of the jump, so only the
gap distinguishes the shell. At high inclination a disk on the surface is hotter and faster at its inner edge than any
Kerr disk, and at $60^\circ$ every Kerr fit leaves a residual of a few percent.

\begin{figure}[t]
  \includegraphics[width=\columnwidth]{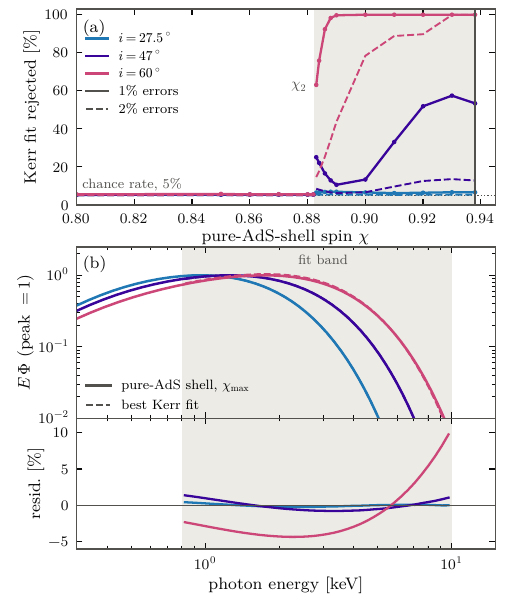}
  \caption{Mock spectra of the pure-AdS shell fitted with Kerr disks, for Cyg~X-1. (a) Fraction of observations rejecting the Kerr fit at $95\%$, for $1\%$ (solid) and $2\%$ (dashed) errors per bin; dotted: chance rate. (b) Spectrum at $\chi_{\max}$ (solid), best Kerr fit (dashed) and residuals; shaded: fit band.}
  \label{fig:pure-kev}
\end{figure}

\begin{figure}[t]
  \includegraphics[width=\columnwidth]{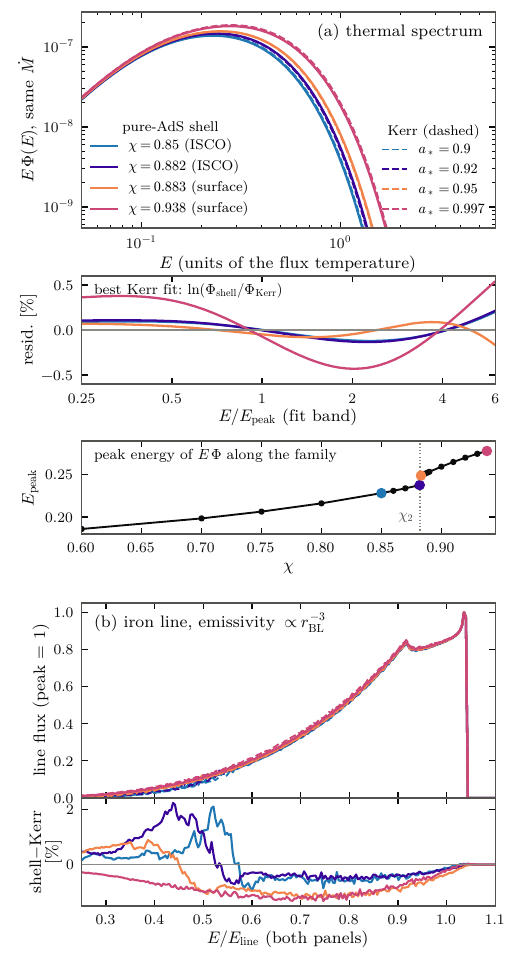}
  \caption{Disk spectra of the pure-AdS shell at $i=27.5^\circ$. (a) $E\,\Phi(E)$ for disks ending at the ISCO and at the surface, with Kerr disks (dashed); below, the residual of the best Kerr fit and the peak energy along the family. (b) Iron lines and their difference from the best Kerr line.}
  \label{fig:pure-spectra}
\end{figure}

Mock observations in the units of Cyg~X-1 confirm that only a high inclination separates the two
(Fig.~\ref{fig:pure-kev}): with $1\%$ errors per bin, most of them reject the Kerr fit above $\chi_2$ at $60^\circ$, whereas at $27.5^\circ$ they reject it only at the chance rate
and $47^\circ$ is marginal. The iron line gives a second spin, which differs from the first by up to $0.03$, because
once the disk reaches the surface its inner edge is far more redshifted than that of a Kerr disk
(Fig.~\ref{fig:pure-spectra}).

For the image we tested, as in Sec.~\ref{sec:vlbi}, whether a Kerr black hole of some mass and spin can reproduce the
projected diameter of the critical curve to the $4\times10^{-4}$ that a space-VLBI experiment is forecast to reach~\cite{Gralla:2020srx}. Within $30^\circ$ of the axis it can, to better than a tenth of that precision, with a spin
above the shell's and a mass that is too high ($a_*=0.72$ for $\chi=0.6$ and $0.953$ at the maximum spin, and a mass high
by $0.4$--$1.5\%$). Both signs are opposite to those of the shell in equilibrium, and Appendix~\ref{app:ht} gives the
reason: a quadrupole below Kerr's draws the prograde orbits inward, which a Kerr black hole imitates by spinning faster, and
makes the ring look larger along the axis, which it imitates by being heavier. Only the surface arc leaves a residual that no Kerr black hole removes. At high inclination and spin the best Kerr curve misses by more than the forecast precision,
by about seven times at $60^\circ$ and the maximum spin if the inclination is known, and by one to two and a half times
for $i\ge50^\circ$ and $\chi\ge0.85$ if it is not.

\begin{table*}[t]
  \footnotesize\setlength{\tabcolsep}{2pt}
  \caption{Kerr and pure-AdS-shell disks fitted to three X-ray binaries: nominal fit and, in brackets, the range when one binary parameter at a time is moved to an end of its $1\sigma$ range. Disk edge: where the disk of the best shell ends (``both'': it changes between fits). $\dgof$: $\gof$ of the shell minus that of Kerr, positive when Kerr fits better; in parentheses, divided by $\gof$ per degree of freedom. $^\dagger$Finer spin profile: $+1.1$. Full data: Ref.~\cite{Danielsson:2026code}.}
  \label{tab:pure-data}
  \begin{ruledtabular}
    \begin{tabular}{llllllll}
      source                              & data (channels)                                        & $M$ ($M_\odot$)                & $D$ (kpc)                                 & $i$                                      & Kerr $a_*$ & shell $\chi$, disk edge & $\dgof$         \\
      \hline
      LMC~X-1~\cite{Orosz:2008kk}         & NICER+NuSTAR (652)                                     & $10.91\pm1.41$                 & $48.1\pm2.2$                              & \stk{$36.4^\circ\pm2.0^\circ$,}{orbit}
      & \stk{0.858}{[0.78--0.915]}                             & \stk{0.810 ISCO}{[ISCO]}       & \stk{$-0.1$}{[$-0.2$, $+1.1$]$^\dagger$}                                                                                                   \\
      Cyg~X-1~\cite{Miller-Jones:2021plh} & \stk{NICER+NuSTAR,}{3 ep.\ (6892)}                     & $21.2\pm2.2$                   & $2.22^{+0.18}_{-0.17}$
      & \stk{$27.5^\circ{}^{+0.8^\circ}_{-0.6^\circ}$,}{orbit} & \stk{0.959}{[0.922--0.987]}    & \stk{0.886 surface}{[both]}               & \stk{$+5.7$ ($+4.5$)}{[$-7.0$, $+12.0$]}                                                       \\
      GRS~1915+105~\cite{Reid:2014ywa}    & RXTE, 3 obs.\ (154)                                    & $12.4^{+2.0}_{-1.8}$           & $8.6^{+2.0}_{-1.6}$                       & \stk{$60^\circ\pm5^\circ$,}{jet}
      & \stk{0.9999}{[0.9945--0.9999]}                         & \stk{0.938 surface}{[surface]} & \stk{$-28.5$ ($-71.9$)}{[$-0.9$, $+2.0$]}                                                                                                  \\
    \end{tabular}
  \end{ruledtabular}
\end{table*}

\begin{figure}[t]
  \includegraphics[width=\columnwidth]{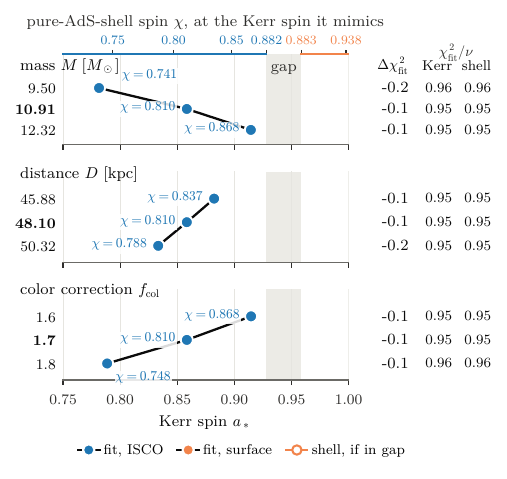}
  \caption{LMC~X-1 fitted with Kerr and the pure-AdS shell, with mass, distance and color correction each moved over its $1\sigma$ range (central values bold). Bottom axis: Kerr spin; top: the shell spin that mimics it, broken at the gap (gray). Dots: disk of the best shell at the ISCO (blue) or the surface (orange). Right: $\dgof$ and $\gof$ per degree of freedom.}
  \label{fig:pure-lmcedges}
\end{figure}

\begin{figure}[t]
  \includegraphics[width=\columnwidth]{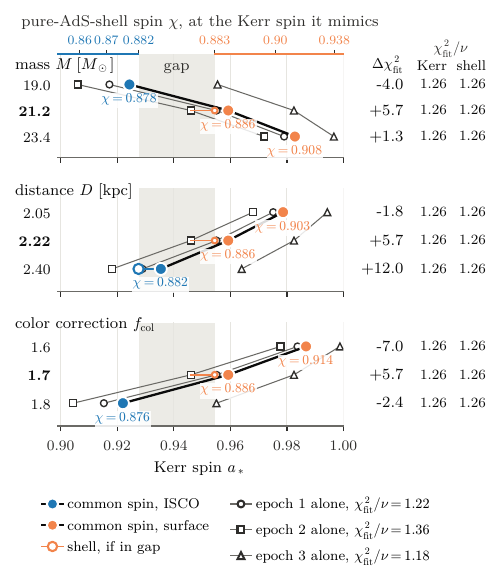}
  \caption{As Fig.~\ref{fig:pure-lmcedges}, for Cyg~X-1. Bold: the same spin for all three epochs; thin: each epoch. Ring: best shell where the Kerr spin is in the gap.}
  \label{fig:pure-cygedges}
\end{figure}

\begin{figure}[t]
  \includegraphics[width=\columnwidth]{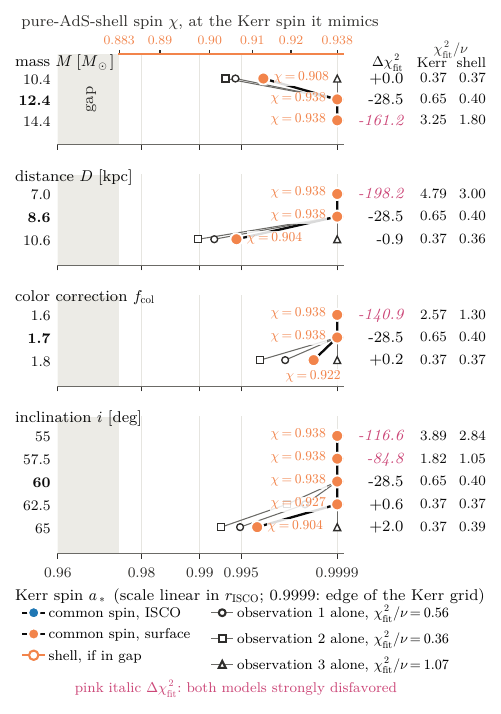}
  \caption{As Fig.~\ref{fig:pure-cygedges}, for GRS~1915+105, with a panel for the inclination. Pink: both models strongly disfavored.}
  \label{fig:pure-grsedges}
\end{figure}

Because the pure-AdS shell differs from Kerr more than the shell in equilibrium does, we also fitted it to data, and none
of three X-ray binaries distinguishes it from Kerr (Table~\ref{tab:pure-data} and
Figs.~\ref{fig:pure-lmcedges}--\ref{fig:pure-grsedges}). We used the soft-state spectra of three X-ray binaries: LMC~X-1 (NICER~\cite{Gendreau:2016} with simultaneous
NuSTAR~\cite{Harrison:2013md}), Cyg~X-1 (three such epochs of its 2023 soft state~\cite{Steiner:2024cygx1}) and
GRS~1915+105 (three RXTE observations from the set on which its spin measurement rests~\cite{McClintock:2006xd}). Each
spectrum was fitted with a thin disk around Kerr and around the pure-AdS shell, with the same model for absorption,
corona and reflection, and again with each of the mass, the distance, the inclination and the color correction moved to
an end of its $1\sigma$ range. Ten further fits moved two or three of these quantities together, chosen to push the Kerr
spin into or near the gap.

The data cannot decide because the shell mimics every Kerr spin outside the gap, so $\dgof$, the $\gof$ of the shell minus
that of Kerr, can depart from zero only where the Kerr spin falls into the
gap or where no Kerr disk is compact enough to match the data. Both are controlled by the inner radius of the disk, which
the spectrum fixes only through the combination $Df_{\rm col}^2/M$ of distance, color correction and mass, For Cyg~X-1
this combination is uncertain by about $18\%$, more than twice the $8\%$ that the whole gap spans, so the uncertainties of
the binary parameters, rather than the spectra, decide the outcome.

LMC~X-1 lies below the gap, and the shell fits it as well as Kerr at the central values and at every combination of ends
($|\dgof|\le0.8$). Cyg~X-1 lies just above the gap at its orbital inclination, where Kerr fits better
by $\dgof=5.7$, but the sign of $\dgof$ changes at four of the six variations, and at $47^\circ$, the inclination of the
inner disk that reflection fits prefer~\cite{Draghis:2024nustar}, the Kerr
spin drops to $0.713$ and the shell fits equally well. Where one spin is forced on all three epochs and the Kerr spin falls
in the gap, the shell fits worse (by up to $31$ in $\gof$), but each epoch alone fits about as well with either model. For
GRS~1915+105 the Kerr fit runs to the edge of its range, and the shell at its maximum spin fits much better at the central
values and at every combination of ends. An inclination larger by half its uncertainty, or a shift of the mass, distance or
color correction, nevertheless brings the inner radius within reach of a Kerr disk. A direct test would be the gap: a Kerr spin measured to about $0.01$ inside
$0.93$--$0.95$ at low inclination would exclude the pure-AdS shell with an empty inner band.

\subsection{Why we do not adopt the pure-AdS shell}
\label{sec:pure-why}

\begin{table}[t]
  \caption{The pure-AdS shell and the black shell of this paper compared.}
  \label{tab:pure}
  \begin{ruledtabular}
    \begin{tabular}{p{2.5cm}p{2.7cm}p{2.7cm}}
      & \raggedright pure AdS & \raggedright this paper \tabularnewline
      \hline
      \raggedright AdS interior & \raggedright $T=W=0$ & \raggedright tides fixed by equilibrium \tabularnewline
      \raggedright matter & \raggedright anisotropic, shearing, not in equilibrium & \raggedright perfect fluid of radiation, rigid \tabularnewline
      \raggedright frames on the shell & \raggedright rotate rigidly & \raggedright rotate differentially \tabularnewline
      \raggedright entropy & \raggedright not stationary & \raggedright local maximum \tabularnewline
      \raggedright $M_2/M_2^\Kerr$ at $\chi\to0$; $0.9$ & \raggedright $0.7725$; $0.957$ & \raggedright $1.166$; $1.016$ \tabularnewline
      \raggedright shape & \raggedright prolate & \raggedright oblate \tabularnewline
      \raggedright ergoregion from & \raggedright $\chi=0.606$ & \raggedright $\chi=0.585$ \tabularnewline
      \raggedright prograde light ring & \raggedright enters the shell at $\chi=0.699$ & \raggedright outside at all spins \tabularnewline
      \raggedright inner edge of a disk & \raggedright jumps to the surface at $\chi=0.882$ & \raggedright ISCO at all spins \tabularnewline
      \raggedright maximum spin & \raggedright $0.938$ (matter loses its rest frame) & \raggedright none found \tabularnewline
      \raggedright Kerr fit of a disk spectrum & \raggedright spin higher by $0.01$--$0.05$; a gap & \raggedright spin lower by up to $0.016$ \tabularnewline
      \raggedright photon ring & \raggedright surface at the edge at high spin and inclination & \raggedright surface not at the edge \tabularnewline
    \end{tabular}
  \end{ruledtabular}
\end{table}

The pure-AdS shell is a consistent solution of the junction conditions, and it would be the easier object to test
observationally: its surface is visible at the edge of the image, and it has a disk that reaches its surface, a gap in the
spins that a Kerr analysis returns and a maximum spin. We nevertheless do not regard it as the rotating black shell.

The most important reason concerns the entropy. By the first law (Secs.~\ref{sec:firstlaw} and~\ref{sec:maximum}), a shell is a
stationary point of the entropy of its matter at fixed $M$ and $J$ only if it obeys Tolman's law, and the pure-AdS shell
violates it at every nonzero spin. Its entropy can therefore be raised at fixed mass and angular momentum, by letting the
AdS interior carry tides. When we start from the pure-AdS shell and find numerically its configuration of maximum entropy at
fixed $M$ and $J$, we arrive at the black shell of this paper (Sec.~\ref{sec:maximum}; orange circles in
Fig.~\ref{fig:ridge}a), and so does a shell whose AdS interior we first deform arbitrarily (triangles). The entropy
gained in this way grows with the spin. Because entropy drives the
formation of a black shell, we do not expect that process to end in a configuration whose entropy can still grow.

The same failure shows in the matter itself, which is not in equilibrium: tracelessness is the only condition we impose on it, and its rest
frame, pressures and temperature, defined as in the main text, are outputs. The matter rotates faster than the shell, at
$5\Omega/4$ at small spin, and beyond first order its angular velocity depends on latitude, so it shears. Its pressure
is anisotropic, with the meridional pressure above the azimuthal one by $0.93\,\varepsilon$ on the equator at $\chi=0.9$,
and it violates Tolman's law, with a redshifted temperature $\mathcal TN_{\rm m}$ that varies by about $50\%$ over the
shell at $\chi=0.9$. These failures are tied together: at second order in the spin the anisotropy is proportional to the second
derivative of $\ln(\mathcal TN_{\rm m})$ along the shell,
\begin{equation}
  p_y-p_\phi=\tfrac34R_0^2\,\varepsilon\,(e_y^ae_y^b-e_\phi^ae_\phi^b)\,D_aD_b\ln(\mathcal TN_{\rm m}),
  \label{eq:pure-tolman}
\end{equation}
with $R_0=9M/4$, $D_a$ the derivative on the shell, and $e_y$ and $e_\phi$ the unit vectors along the meridian and the
azimuth [compare the slow-rotation relation~\eqref{eq:thm-aniso} for the shell in equilibrium]. This relation says that the anisotropy is set by how
$\ln(\mathcal TN_{\rm m})$ curves along the shell, so a violation of Tolman's law generally makes the matter
anisotropic. The redshift on the shell varies with latitude by an amount that the rigid relations~\eqref{eq:pure-rigid} fix, and
because the matter cannot follow it with its temperature, the difference appears as anisotropic stress. A viscous fluid
in stationary differential rotation would carry a shear stress that the symmetries of the shell forbid, and a gas with a
temperature gradient conducts heat. The pure-AdS shell is therefore stationary only if its matter has neither viscosity
nor heat conduction. A black shell is dark, however, because its matter, a hot gas, thermalizes whatever falls onto it,
and we do not see how a gas could thermalize infalling matter and yet never relax its own temperature gradient.

The same failure of equilibrium has a consequence at high spin, where the matter becomes unphysical. On the equator its azimuthal pressure falls with spin, passes through zero at
$\chi\approx0.905$ and becomes a tension, so that from there on the matter alone violates the dominant energy condition.
Its momentum density grows until, at $\chi_{\max}=0.938$, no boost along the azimuth removes it: the matter has no rest frame on the equator, its stress tensor is of type~IV in
the classification of Ref.~\cite{Hawking:1973uf}, which no classical matter has, and it violates the NEC in the azimuthal
directions. The pure-AdS shell therefore has no physical matter above $\chi_{\max}$, which lies below the Kerr limit, whereas
the matter in equilibrium is isotropic radiation that obeys the null, weak and dominant energy conditions at every spin
(Sec.~\ref{sec:matter}).

Finally, pure AdS is not required: Assumption \As{3} in its weaker form, a regular AdS interior that may carry tides, is all that the argument from formation requires, and we show in Sec.~\ref{sec:bubble} that such AdS interiors exist. Pure AdS is one point in
this family, distinguished by its simplicity, and we know of no physical reason to prefer it.

The features that make the pure-AdS shell easier to test observationally all come from the two rigid
relations~\eqref{eq:pure-rigid}, and mostly from the relation between the lapse and the radius of the shell. This relation keeps the
quadrupole below Kerr's, which draws the prograde orbits inward, and it makes the equator short, so that the orbits
reach the surface. It requires the matter to have a stress that grows with spin until no rest frame exists. The tide $T$
of the shell in equilibrium redistributes the lapse so that the matter is at rest in a uniform redshifted temperature,
and with that the short equator, the light ring inside the shell, the visible surface, the jump of the disk and the maximum spin all
disappear (Table~\ref{tab:pure}), which is why the shell in equilibrium is much harder to tell from a Kerr black
hole.

\FloatBarrier
\bibliography{../refs,../../../maxent/maxent_refs,prd_thermal_refs}

\end{document}